\documentclass[aps,prx,reprint,preprintnumbers,superscriptaddress,nofootinbib,longbibliography,floatfix]{revtex4-2}
\pdfoutput=1
\usepackage{amsmath,amssymb,bm}
\usepackage{booktabs,graphicx}
\RequirePackage{fix-cm}
\usepackage{bold-extra}
\usepackage[pdftex,table,dvipsnames]{xcolor}
\usepackage{tikz}
\usetikzlibrary{arrows.meta,calc,decorations.pathmorphing}
\usepackage{hyperref}
\hypersetup{colorlinks=true,linkcolor=blue,citecolor=blue,urlcolor=blue,pdftitle={Full Phase Space Unfolding with Reweighting Adversarial Networks},pdfauthor={Umar Sohail Qureshi, Benjamin Nachman, Jesse Thaler}}
\newcommand{\omniran}{\textsc{OmniRAN}}
\newcommand{\omnifold}{\textsc{OmniFold}}
\newcommand{\aussie}{AUSSIE}
\newcommand{\ran}{\textsc{RAN}}

\newcommand{\ibu}{\textsc{IBU}}
\newcommand{\pfn}{\textsc{PFN}}
\newcommand{\gan}{\textsc{GAN}}

\newcommand{\adam}{\textsc{Adam}}

\newcommand{\relu}{\textsc{ReLU}}

\newcommand{\pythia}{\textsc{Pythia}}
\newcommand{\herwig}{\textsc{Herwig}}
\newcommand{\delphes}{\textsc{Delphes}}
\newcommand{\fastjet}{\textsc{FastJet}}

\newcommand{\pytorch}{\textsc{PyTorch}}

\newcommand{\qt}{\widetilde{q}}
\newcommand{\E}{\mathbb{E}}
\newcommand{\dd}{\mathrm{d}}
\newcommand{\pt}{p_{\mathrm T}}

\newcommand{\vlc}{D_{\mathrm{VLC}}}

\usepackage{etoolbox}
\patchcmd{\section}{\bfseries}{\bfseries\boldmath}{}{}
\patchcmd{\subsection}{\bfseries}{\bfseries\boldmath}{}{}

\makeatletter
\@booleanfalse\force@deferlist@sw
\makeatother
\usepackage{placeins}
\begin{document}

\preprint{MIT-CTP/6197}

\title{Full Phase Space Unfolding with Reweighting Adversarial Networks}
\author{Umar Sohail Qureshi}
\email{uqureshi@cern.ch}
\affiliation{Department of Physics, Stanford University, Stanford, CA 94305, USA}
\affiliation{Fundamental Physics Directorate, SLAC National Accelerator Laboratory, Menlo Park, CA 94025, USA}
\affiliation{Department of Particle Physics and Astrophysics, Stanford University, Stanford, CA 94305, USA}

\author{Benjamin Nachman}
\email{nachman@stanford.edu}
\affiliation{Fundamental Physics Directorate, SLAC National Accelerator Laboratory, Menlo Park, CA 94025, USA}
\affiliation{Department of Particle Physics and Astrophysics, Stanford University, Stanford, CA 94305, USA}

\author{Jesse Thaler}
\email{jthaler@mit.edu}
\affiliation{Center for Theoretical Physics---a Leinweber Institute, Massachusetts Institute of Technology, Cambridge, MA 02139, USA}
\affiliation{The NSF Institute for Artificial Intelligence and Fundamental Interactions}

\begin{abstract}
Traditional histogram-based cross-section measurements in particle physics can unfold only a small number of observables at a time. Machine learning has recently made unbinned, highly differential measurements possible, with state-of-the-art methods operating on the full measurable phase space of outgoing particles. Unfolding in full phase space allows a measurement to exploit all correlations that characterize the detector response, and yields a reusable unfolded sample from which new observables can be constructed a posteriori. In this paper, we introduce \omniran{}, which extends the Reweighting Adversarial Network (RAN) method to full phase space. A generator network assigns weights to simulated particle-level events, and a discriminator network compares the corresponding reweighted detector-level events with data, so that the unfolding is obtained in a single adversarial training rather than through a sequence of iterations. Processing high-dimensional, variable-length sets of particles requires new network architectures, regularization, and training protocols, which we develop and study. Across a diverse set of benchmarks, we demonstrate that \omniran{} matches or exceeds the accuracy of state-of-the-art methods while reducing computational overhead. We also compare the cross-section residuals between \omniran{} and related methods and find that \omniran{}'s errors are systematically less correlated with those of classifier-based methods. Our results suggest that \omniran{} can provide a crucial complement to existing tools in order to bring full-phase space measurements into the mainstream.

\end{abstract}
\maketitle

\tableofcontents

\clearpage

\section{Introduction and Motivation}
\label{sec:introduction}

Measurements of differential cross sections are central to particle physics, providing a valuable tool to test the Standard Model, constrain its parameters, and probe for physics beyond it. The utility and impact of such measurements can extend for decades as new theoretical and experimental results become available.  The central task in most cross-section measurements is to correct for distortions introduced by the detector; finite resolution, limited acceptance, and reconstruction inefficiencies smear and shift the measured distributions of observables. This correction procedure is known as unfolding~\cite{Cowan:2002in,Blobel:2011fih}.

A real detector is a stochastic map that takes a particle-level event to one of many possible detector-level outcomes. The observed data are thus the true spectrum folded with the detector response. Unfolding seeks to invert this relation, inferring the particle-level distribution that produced the observations. As such, unfolding is an ill-posed inverse problem. The detector response is often singular, small statistical fluctuations in the data can produce large changes in the inferred distribution, and regularization is needed to control this instability~\cite{Tikhonov:1963,Hocker:1995kb}.

Traditionally, unfolding has been performed by discretizing the observable quantities and representing their spectra as histograms and the detector response as matrices~\cite{Tikhonov:1963,Hocker:1995kb,DAgostini:1994fjx,Schmitt:2012kp}. This approach has enabled a wide range of precision measurements, but it requires the observables and their binning to be chosen before the measurement, and the number of bins grows exponentially with the number of observables unfolded simultaneously. In practice, a measurement is therefore restricted to a few observables, which discards correlation information that could help disentangle the physics distribution from the effects of the detector and improve the accuracy of the result. Even for a single reported observable, the detector response can depend on other properties of the event; averaging over these properties introduces a dependence on their distribution in the simulation that typically results in reduced accuracy.

Machine learning has removed many of these limitations by enabling unbinned
and high-dimensional
unfolding~\cite{Butter:2022rso,Huetsch:2024quz,Canelli:2025ybb}.  One such strategy, and the only one so far to be applied to real data, is to learn a reweighting function that morphs a set of simulated events into the unfolded distribution.  
In this approach, the result is a set of simulated particle-level events
carrying data-dependent weights. Full phase-space unfolding takes this idea to
its natural limit by learning the weights from the complete set of constituent
particles in each event. The unfolding can then exploit all correlations and
leverage information beyond the observables that are ultimately published to (implicitly) learn a more accurate detector response.  Additionally, the
unfolded events themselves then become a reusable result since arbitrary observables can be
constructed after the measurement is published, including those not yet
conceived when the unfolding was
performed. A new observable can thus be
computed directly from the unfolded events and compared with a theoretical
prediction without performing a new measurement. Such event-level results
complement the binned distributions traditionally published through resources
such as \textsc{HepData}~\cite{Maguire:2017ypu}.

All unbinned measurements so far have used the \omnifold\ method~\cite{Andreassen:2019cjw,Andreassen:2021zzk}, which extends Iterative
Bayesian Unfolding (\ibu)~\cite{DAgostini:1994fjx} to unbinned, full phase-space
measurements by training classifiers at detector and particle level. In recent years, \omnifold\ has found widespread adoption in measurements with data from \textsc{H1}~\cite{H1:2021wkz,H1:2023fzk,H1:2024mox}, {LHCb}~\cite{LHCb:2022rky}, \textsc{CMS}~\cite{CMS:2025sws}, \textsc{ATLAS}~\cite{ATLAS:2024xxl,ATLAS:2025qtv}, \textsc{STAR}~\cite{Song:2023sxb,Pani:2024mgy}, and \textsc{ALEPH}~\cite{Electron-PositronAlliance:2025hze}, including recent full phase-space measurements from H1~\cite{h1_full_phase_space} and ATLAS~\cite{ATLAS:2026gtb}.

Though \omnifold\ has enabled measurements with previously unattainable
precision and utility, its iterative structure carries a substantial
computational cost. As an expectation-maximization (EM)
algorithm~\cite{Dempster_1977}, it trains two classifiers in every iteration,
so the cost grows linearly with the number of iterations, which must itself
be chosen heuristically to balance residual dependence on the simulation
against statistical fluctuations. This overhead is multiplied in a real
measurement, where the full procedure is repeated many times to evaluate
statistical and systematic uncertainties, and it grows with the size of the
networks needed to process complete particle sets.

These costs have motivated unfolding methods that dispense with the outer EM
loop altogether. Reweighting Adversarial Networks (\ran s)~\cite{Qureshi:2026oiv}
learn the particle-level weights in a single adversarial optimization that
builds on the Moment Unfolding protocol~\cite{Desai:2024yft}. A generator
assigns weights to simulated particle-level events, and a detector-level
critic compares their reweighted reconstructed counterparts with Data.
Because each simulated event is available at both levels, the pairing
implicitly defines the detector response and connects the two networks. The
generator can therefore be trained through the event weights, without a
differentiable detector simulation or an outer sequence of unfolding
iterations. Adversary-free Unfolding SanS Iteration or Emulation~(\aussie)~\cite{Ore:2026qgp} reaches the same goal by a different
route, determining the weights through a consistency condition involving a
fixed detector-level classifier.
While \aussie\ has been extended to the full phase space, \ran s have so far been applied to a
fixed set of high-level observables~\cite{Qureshi:2026oiv,ProfileRAN2026}, rather than to the
variable-length particle point clouds that define the full phase space. 

Extending \ran s to full phase space is non-trivial. The networks must
accommodate unordered sets with a variable number of particles and learn
correlations across many degrees of freedom. The increase in dimensionality
is particularly challenging for the Wasserstein objective of the original
\ran\ formulation, whose interpretation requires a 1-Lipschitz critic. This
constraint can be imposed only approximately, through gradient penalties or
spectral normalization~\cite{Arjovsky:2017fjr,Gulrajani:2017kpy,Miyato:2018tgo}, and is
difficult to maintain for high-dimensional, variable-length inputs. More
generally, the simultaneous optimization of the generator and discriminator
can oscillate or amplify statistical
fluctuations~\cite{pmlr-v80-mescheder18a,ExtraAdam2019}, and large event weights
reduce the statistical power of the simulated sample. Finally, a more
expressive generator does not by itself remove the ambiguity of the inverse
problem. In particular, changes along directions to which the detector is insensitive remain
weakly constrained, so adequate particle-level support and an accurate
detector response are still required. A useful full phase-space method must
therefore combine sufficient expressivity with a training procedure that
controls these instabilities.

In this work, we introduce \omniran, an extension of \ran s to full phase
space.  Both the generator and the detector-level discriminator are
parameterized by neural networks that can process
variable-length particle sets while respecting permutation invariance. In place of the Wasserstein critic, we use a
non-saturating binary cross-entropy objective~\cite{Goodfellow:2014upx}, which requires
no Lipschitz constraint. Differentiable normalization of the positive event
weights removes the freedom to lower the loss by rescaling all weights
together, exponential moving averages (EMAs) of the generator
parameters~\cite{GANEMA2019} help suppress oscillations of the adversarial
fit, and a detector-level sliced Wasserstein
distance (SWD)~\cite{Bonneel_2014} provides an independent criterion for
checkpoint selection. These choices emerged from a broader study of
architectural, regularization, and optimization strategies, which we
summarize alongside our nominal prescription. The original \ran\ construction
already permits multidimensional inputs; the extension here develops the
particle-set representation and training procedure needed to use it in full
phase space.

We compare \omniran\ with \omnifold\ and \aussie\ using the particle flow network (\pfn)~\cite{Komiske:2018cqr,Zaheer:2017wmg}
backbone, so that differences in performance reflect the unfolding objectives
and training procedures rather than the network architecture.  While no longer state of the art in terms of accuracy, PFNs are still very effective and facilitate this comparison with modest computational resources. Two
complementary benchmarks form the core of this comparison. The public
$Z$+jets benchmark of the original \omnifold\
study~\cite{Andreassen:2019cjw,https://doi.org/10.5281/zenodo.3548091} tests the unfolding of a leading
jet, whose radiation pattern encodes correlations among kinematics,
multiplicity, and particle composition. Associated single-top and Higgs
production, $pp\to tHj$, on the other hand, tests unfolding reconstructed objects to the
hard-scattering momenta\footnote{In this case, the parton shower is treated as part of the ``detector'' and so the measurement is less universal than particle-level measurements.} in the presence of decays and additional
radiation~\cite{Butter:2022vkj,Heimel:2023mvw}. A third study, presented
in Appendix~\ref{app:h1}, unfolds complete deep-inelastic-scattering events
simulated for the \textsc{H1} experiment. For each benchmark, we compare the
unfolded distributions, their variation across independent trainings, and
the end-to-end computational cost. Since the unfolded events are meant to be reused for observables chosen
after the measurement, we also test closure in the full phase space using classifier two-sample tests. In all benchmarks, \omniran\ gives
the closest agreement with Truth for most of the observables studied, with a
training time comparable to that of \aussie\ and roughly one quarter to one
half of that of \omnifold.  Moreover, we study correlations of the weights assigned by each baseline with a direct reweighting of Generation to Truth. Our results suggest that adversarial reweighting provides information complementary to classifier-based methods, which a combination of the methods could exploit.

The remainder of this paper is organized as follows.
Section~\ref{sec:background} reviews the unfolding methods relevant to our
study, from \ibu\ and \omnifold\ to \ran\ and \aussie.
Section~\ref{sec:method} introduces \omniran, including its objective,
network architecture, and training procedure. The numerical experiments are
presented in Sec.~\ref{sec:experiments}, and Sec.~\ref{sec:conclusions}
summarizes our findings and outlines directions for future work. Additional
$Z$+jets distributions and the \textsc{H1} study are collected in
Appendices~\ref{app:plots} and~\ref{app:h1}, respectively.

\section{Background and Existing Work}
\label{sec:background}

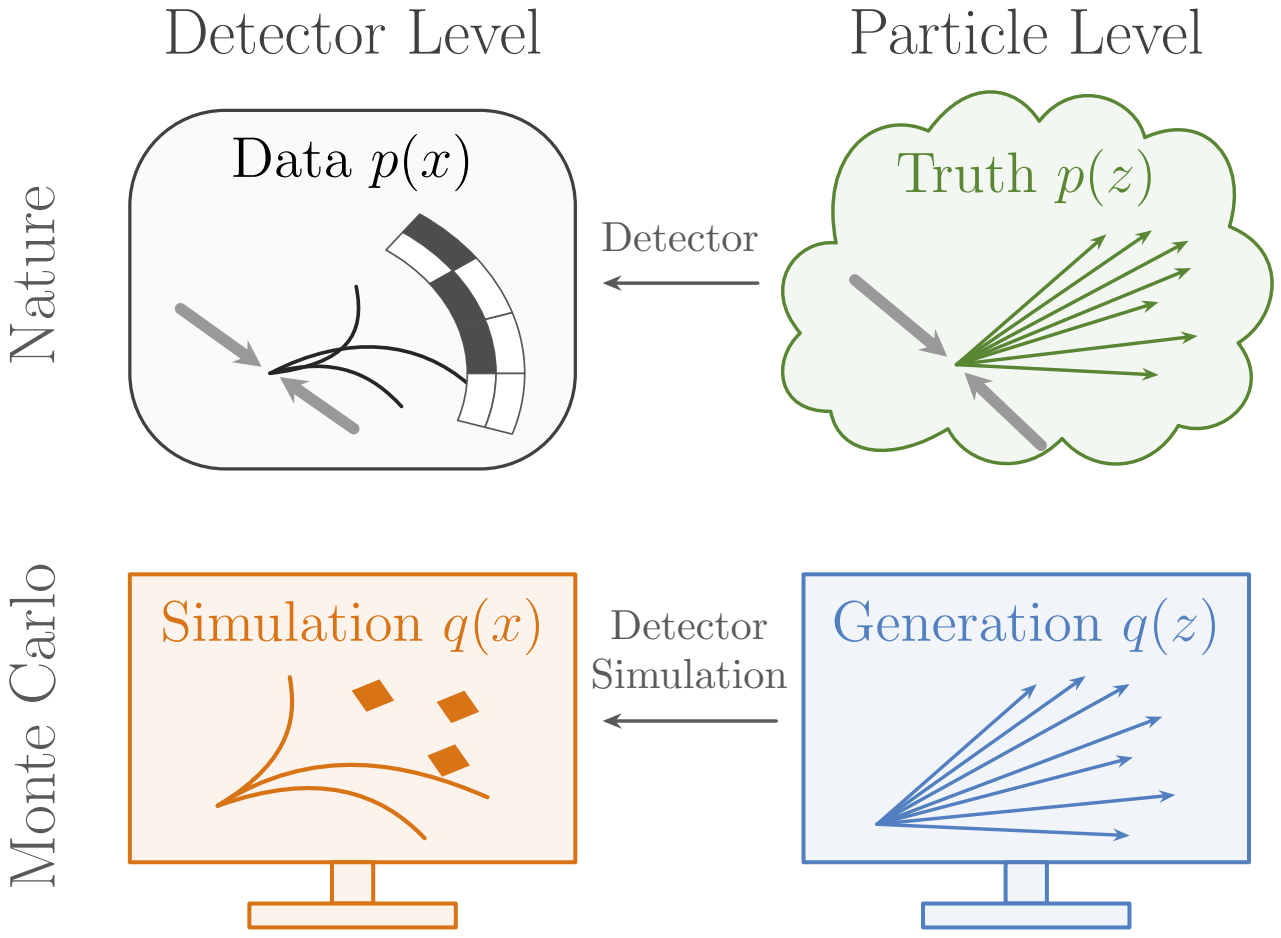
\begin{figure}
\centering
\resizebox{\columnwidth}{!}{%
\begin{tikzpicture}[font=\rmfamily\fontsize{12}{14}\selectfont,
  line cap=round,line join=round,>=Stealth]
\definecolor{ofblue}{HTML}{527FC0}
\definecolor{oforange}{HTML}{D97416}
\definecolor{ofgreen}{HTML}{588633}
\tikzset{
  response/.style={-{Stealth[length=5pt,width=4pt]},line width=0.9pt,black!65},
  beam/.style={-{Stealth[length=7pt,width=7pt]},line width=3pt,black!40},
  particle/.style={-{Stealth[length=4.3pt,width=3.3pt]},line width=0.9pt},
  samplelabel/.style={font=\rmfamily\fontsize{15}{17}\selectfont,align=center},
  level/.style={font=\rmfamily\fontsize{17}{19}\selectfont,text=black!75},
  row/.style={level,rotate=90,text=black!65}
}

\node[level] at (2.8,8.15) {Detector Level};
\node[level] at (9.0,8.15) {Particle Level};
\node[row] at (-0.15,5.9) {Nature};
\node[row] at (-0.15,1.75) {Monte Carlo};
\draw[black!75,line width=0.85pt,fill=black!2,rounded corners=25pt]
  (0.75,4.12) rectangle (4.85,7.42);
\node[samplelabel] at (2.8,6.94) {Data $p(x)$};
\begin{scope}[shift={(2.041,5.00)},xscale=1.10,yscale=0.85]
  \draw[beam] (-0.75,0.70) -- (-0.07,0.07);
  \draw[beam] (0.70,-0.60) -- (0.08,-0.04);
  \draw[black!85,line width=0.95pt] (0,0) .. controls (0.65,0.10) and (0.80,0.42) .. (0.72,0.94);
  \draw[black!85,line width=0.95pt] (0,0) .. controls (0.65,0.44) and (1.25,0.35) .. (1.66,-0.12);
  \draw[black!85,line width=0.95pt] (0,0) .. controls (0.55,0.20) and (0.86,-0.02) .. (1.10,-0.36);
  \foreach \a in {-18,0,18,36}{
    \foreach \r in {1.65,1.89}{
      \draw[black!65,line width=0.45pt,fill=white]
        (\a:\r) arc[start angle=\a,end angle=\a+18,radius=\r]
        -- (\a+18:\r+0.24) arc[start angle=\a+18,end angle=\a,radius=\r+0.24] -- cycle;
    }
  }
  \foreach \a/\r in {0/1.65,36/1.89,18/1.65}{
    \fill[black!70] (\a:\r) arc[start angle=\a,end angle=\a+18,radius=\r]
      -- (\a+18:\r+0.24) arc[start angle=\a+18,end angle=\a,radius=\r+0.24] -- cycle;
  }
\end{scope}

\path[draw=ofgreen,line width=0.9pt,fill=ofgreen!7]
  (7.20,4.65) .. controls (6.70,4.64) and (6.65,5.12) .. (6.92,5.37)
  .. controls (6.55,5.80) and (6.88,6.24) .. (7.25,6.20)
  .. controls (7.09,7.00) and (7.60,7.45) .. (8.10,7.23)
  .. controls (8.47,7.74) and (8.91,7.65) .. (9.12,7.32)
  .. controls (9.46,7.76) and (10.02,7.51) .. (10.09,7.17)
  .. controls (10.68,7.43) and (11.05,6.94) .. (10.87,6.35)
  .. controls (11.44,6.12) and (11.32,5.50) .. (10.95,5.28)
  .. controls (11.30,4.83) and (10.82,4.37) .. (10.40,4.52)
  .. controls (10.15,4.08) and (9.62,4.06) .. (9.33,4.40)
  .. controls (8.97,4.02) and (8.45,4.15) .. (8.28,4.49)
  .. controls (7.78,4.18) and (7.28,4.23) .. cycle;
\node[samplelabel,text=ofgreen] at (9.0,6.80) {Truth $p(z)$};
\begin{scope}[shift={(8.358,5.08)},scale=1.20]
  \draw[beam] (-0.78,0.65) -- (-0.07,0.06);
  \draw[beam] (0.65,-0.62) -- (0.06,-0.06);
  \foreach \x/\y in {1.15/1.0,1.50/1.03,1.78/0.95,1.80/0.74,1.55/0.48,1.85/0.22,1.55/-0.08}{
    \draw[particle,ofgreen] (0,0) -- (\x,\y);
  }
\end{scope}

\draw[response] (6.53,5.83) -- node[above=5pt,font=\rmfamily\fontsize{11}{13}\selectfont]{Detector} (5.10,5.83);

\draw[oforange,line width=1.05pt,fill=oforange!8] (0.75,0.50) rectangle (4.85,3.15);
\draw[oforange,line width=1.05pt,fill=oforange!8] (2.61,0.50) rectangle (2.99,0.12);
\draw[oforange,line width=1.05pt,fill=oforange!8] (1.85,-0.10) rectangle (3.75,0.12);
\node[samplelabel,text=oforange] at (2.80,2.67) {Simulation $q(x)$};
\begin{scope}[shift={(1.559,1.02)},xscale=1.70,yscale=1.30]
  \draw[oforange,line width=1.1pt] (0,0) .. controls (0.43,0.34) and (0.42,0.67) .. (0.39,0.91);
  \draw[oforange,line width=1.1pt] (0,0) .. controls (0.54,0.25) and (0.88,0.10) .. (1.12,-0.23);
  \draw[oforange,line width=1.1pt] (0,0) .. controls (0.52,0.44) and (1.02,0.31) .. (1.46,0.06);
  \foreach \x/\y in {0.84/0.78,1.30/0.70,1.25/0.32}{
    \fill[oforange,rotate around={28:(\x,\y)}] (\x-0.085,\y-0.085) rectangle (\x+0.085,\y+0.085);
  }
\end{scope}
\draw[ofblue,line width=1.05pt,fill=ofblue!8] (6.95,0.50) rectangle (11.05,3.15);
\draw[ofblue,line width=1.05pt,fill=ofblue!8] (8.81,0.50) rectangle (9.19,0.12);
\draw[ofblue,line width=1.05pt,fill=ofblue!8] (8.05,-0.10) rectangle (9.95,0.12);
\node[samplelabel,text=ofblue] at (9.0,2.67) {Generation $q(z)$};
\begin{scope}[shift={(7.6275,0.85)},scale=1.50]
  \foreach \x/\y in {0.98/0.86,1.28/0.91,1.55/0.86,1.75/0.66,1.57/0.41,1.83/0.18,1.55/-0.07}{
    \draw[particle,ofblue] (0,0) -- (\x,\y);
  }
\end{scope}
\draw[response] (6.70,1.80) -- node[above=5pt,align=center,font=\rmfamily\fontsize{11}{13}\selectfont]{Detector\\Simulation} (5.10,1.80);
\end{tikzpicture}
}
\caption{The four datasets characterizing the unfolding problem. Generation and
Simulation are paired Monte Carlo events before and after detector
simulation. Data is the measured detector-level sample; Truth denotes
the underlying particle-level distribution and is accessible only in
simulated closure tests. Illustration inspired by Refs.~\cite{Andreassen:2019cjw, Qureshi:2026oiv}.   }
\label{fig:datasets}
\end{figure}

We first establish notation for the unfolding problem and review
its binned and unbinned formulations. Following
Refs.~\cite{Andreassen:2019cjw,Qureshi:2026oiv}, we define four datasets.
Nature provides Truth at particle level and Data at detector
level; Monte Carlo simulation provides Generation and its
reconstructed counterpart, Simulation. In our numerical studies,
an alternative simulation plays the role of (pseudo-)nature, making
Truth available for evaluating closure. Figure~\ref{fig:datasets}
illustrates these four samples.

We follow the notation of Ref.~\cite{Qureshi:2026oiv}, where $z$ denotes
particle-level information and $x$ denotes the corresponding detector-level
information. The natural distributions are thus $p(z)$ and $p(x)$,
and the simulated distributions are $q(z)$ and $q(x)$.
The simulated pairs provide the response $r(x|z)=q(x|z)$.
Assuming this detector response adequately describes the data, the folding equation can be written as
\begin{equation}
 p(x)=\int p(z)\,r(x|z)\,\dd z .
 \label{eq:forward}
\end{equation}
Equation~\eqref{eq:forward} is a Fredholm integral equation
of the first kind, with the detector response $r(x|z)$
as its kernel~\cite{Blobel:2011fih}.
Unfolding seeks to infer $p(z)$ from $p(x)$ using the
simulated response. A reweighting method approaches this
problem by assigning weights to Generation, producing
an unfolded distribution $\qt(z)$ whose detector-level
prediction is compared with Data. This requires Generation
to have overlapping support with the true particle-level distribution in a fiducial volume.

\subsection{Iterative Bayesian Unfolding}

For binned measurements, Eq.~\eqref{eq:forward} becomes
$\mathbf{x}=\mathbf{R}\mathbf{z}$, where $\mathbf{z}$
and $\mathbf{x}$ contain the particle- and detector-level
histogram counts. The response matrix element $R_{ij}$
is the probability that an event in particle-level bin
$j$ is reconstructed in detector bin $i$. Direct matrix inversion is typically not tractable since \textbf{R} is generally non-invertible. Where it is possible, inversion
can amplify fluctuations and need not yield a non-negative
result. Iterative Bayesian unfolding
(\ibu)~\cite{DAgostini:1994fjx} (also known as Lucy-Richardson deconvolution~\cite{Richardson:1972hli,Lucy:1974yx}) instead updates an initial
estimate $z_j^{(0)}$ according to
\begin{equation}
 z_j^{(k+1)}=\frac{z_j^{(k)}}{\epsilon_j}
 \sum_i R_{ij}\frac{x_i}{\sum_\ell R_{i\ell}z_\ell^{(k)}} ,
 \label{eq:ibu}
\end{equation}
where $\epsilon_j=\sum_iR_{ij}$ is the reconstruction
efficiency and $x_i$ is the background-subtracted data count.
For nonnegative input counts and prior, the update preserves
nonnegativity. IBU corrects the current particle-level estimate using discrepancies between the measured and predicted detector spectra, and can be derived as the EM algorithm for a Poisson likelihood~\cite{Dempster_1977, Shepp_1982}. The iteration count controls
the balance between residual prior dependence (bias) and
statistical fluctuations (variance). Although we do not use \ibu\
as a numerical baseline, its update provides the
conceptual starting point for \omnifold.

\subsection{OmniFold}

\omnifold~\cite{Andreassen:2019cjw}, for which public software is now
available~\cite{Milton:2025mug}, replaces the histogram
ratios in \ibu\ with likelihood ratios learned by neural network classifiers.
A classifier's final network output probability is $f(x)=\sigma(c(x))$,
where $c(x)$ is its raw score and $\sigma(c)$ is a function that maps onto $[0,1]$, such as the widely-used sigmoid activation $\sigma(c)=1/(1+e^{-c})$.
We write the particle-level weight function after iteration
$n$ as $g_n(z)$, with $g_0(z)=1$. Applying $g_{n-1}(z)$ to the
paired Simulation events gives the normalized detector-level density
$\qt_{n-1}(x)$. With equal effective class priors (balanced classes), the classifier
trained with binary cross entropy at iteration $n$ estimates
\begin{equation}
 \frac{f_n(x)}{1-f_n(x)}
 \simeq\frac{p(x)}{\qt_{n-1}(x)} ,
 \label{eq:classifier_ratio}
\end{equation}
where $f_n(x)$ is its predicted probability of belonging to
Data~\cite{Cranmer:2015bka,Sugiyama_2012}.
The input can contain the full particle information
in an event, making the resulting reweighting unbinned
and high-dimensional~\cite{Andreassen:2021zzk}. Earlier neural
unfolding methods also used classification to infer the underlying
spectrum~\cite{Andreassen:2019cjw, Andreassen:2021zzk, Gagunashvili:2010zw,Glazov:2017vni}.

Each iteration has two steps. First, Data is compared with
Simulation carrying the previous particle-level weights.
For a simulated pair $(z_i,x_i)$, the learned detector ratio
updates its weight to $g_{n-1}(z_i)f_n(x_i)/[1-f_n(x_i)]$.
These weights are transferred back to the paired Generation events.
Second, a particle-level classifier compares this reweighted
Generation with Generation carrying its nominal weights. Because the reference sample carries no learned correction, the likelihood ratio estimated by this classifier is itself the updated weight $g_n(z)$, with no further multiplication by $g_{n-1}(z)$. These weights are transferred to Simulation for the
next iteration.
The particle-level fit is needed because the intermediate weight
depends on the particular detector realization $x_i$, whereas
$g_n(z)$ must be a function of the particle-level configuration alone.

After $n$ iterations, the unfolded distribution is
\begin{equation}
 \qt_n(z)=\frac{g_n(z)\,q(z)}{\widehat P_n},
 \label{eq:weighted_distributions}
\end{equation}
where $\widehat P_n$ is the sample mean of $g_n(z)$ over
Generation, normalizing the weights for the shape comparisons
considered here. Distributions of different observables
can then be constructed from the same weighted sample.
Our comparison uses five iterations, with the network
at each level initialized from its previous fit.
The remaining training choices are provided in
Sec.~\ref{sec:training_details}.

\begin{figure}[t]
\centering
\resizebox{\columnwidth}{!}{%
\begin{tikzpicture}[
 font=\rmfamily\fontsize{12}{14}\selectfont,>=Stealth,
 flow/.style={-{Stealth[length=5.2pt,width=4pt]},line width=1.0pt},
 net/.style={draw,rounded corners=7pt,line width=1.2pt,minimum width=2.90cm,minimum height=1.50cm,
   align=center,inner sep=6pt,font=\rmfamily\fontsize{14}{16}\selectfont},
 reweighted/.style={draw,rounded corners=7pt,line width=0.9pt,minimum width=3.80cm,minimum height=1.6cm,
   align=center,inner sep=6pt,font=\rmfamily\fontsize{14}{16}\selectfont},
 note/.style={font=\rmfamily\fontsize{12}{14}\selectfont,align=center}
]
\definecolor{omblue}{HTML}{527FC0}
\definecolor{omorange}{HTML}{D97416}
\definecolor{omgreen}{HTML}{588633}
\definecolor{omgray}{HTML}{646464}
\definecolor{omburgundy}{HTML}{800020}
\newcommand{\OMmonitor}[4]{%
  \begin{scope}[shift={#1},scale=1.5,transform shape]
    \path[draw=#2,line width=1.1pt,fill=#2!10,rounded corners=10pt]
      (-1.85,-1.10) rectangle (1.85,1.10);
    \path[draw=#2,line width=1.0pt,fill=#2!10]
      (-0.13,-1.10) rectangle (0.13,-1.48);
    \path[draw=#2,line width=1.0pt,fill=#2!10]
      (-0.82,-1.48) rectangle (0.82,-1.68);
    \node[text=#2,font=\rmfamily\fontsize{15}{17}\selectfont]
      at (0,0.65) {#3};
    #4
  \end{scope}}

\OMmonitor{(15.0,9.6)}{omorange}{Simulation}{%
 \begin{scope}[shift={(-0.57,-0.66)},draw=omorange,line width=1.1pt]
  \draw (0,0) .. controls (0.48,0.17) and (0.58,0.63) .. (0.38,1.01);
  \draw (0,0) .. controls (0.55,0.20) and (0.84,0.07) .. (1.09,-0.18);
  \draw (0,0) .. controls (0.43,0.11) and (0.67,0.01) .. (0.83,-0.23);
  \foreach \x/\y in {1.10/0.58,0.67/0.72,0.90/0.35}{
   \path[fill=omorange,draw=none,rotate around={25:(\x,\y)}]
     (\x,\y) rectangle ++(0.16,0.16);
  }
 \end{scope}}
\OMmonitor{(3.0,9.6)}{omblue}{Generation}{%
 \begin{scope}[shift={(-0.75,-0.58)}]
  \foreach \x/\y in {1.10/0.05,1.36/-0.06,1.56/0.30,1.78/0.50,1.50/0.77,1.12/0.91,0.74/0.86}{
   \draw[-{Stealth[length=4.3pt,width=3.5pt]},draw=omblue,line width=1.0pt]
     (0,0) -- (\x,\y);
  }
 \end{scope}}

\begin{scope}[shift={(13.0,-2.6)},scale=1.5,transform shape]
 \path[draw=black!85,fill=black!2,line width=1pt,rounded corners=20pt]
   (-1.85,-1.18) rectangle (1.85,1.18);
 \node[font=\rmfamily\fontsize{16}{18}\selectfont] at (0,0.847) {Data};
 \begin{scope}[shift={(-0.355,-0.555)},scale=0.68]
  \draw[black!85,line width=0.85pt] (0,0) .. controls (0.50,0.22) and (0.55,0.64) .. (0.37,1.00);
  \draw[black!85,line width=0.85pt] (0,0) .. controls (0.55,0.18) and (0.83,0.06) .. (1.12,-0.22);
  \draw[black!85,line width=0.85pt] (0,0) .. controls (0.42,0.09) and (0.72,-0.04) .. (0.83,-0.30);
  \draw[-{Stealth[length=5pt,width=4pt]},black!45,line width=3.2pt]
   (-0.72,0.64) -- (-0.12,0.10);
  \draw[-{Stealth[length=5pt,width=4pt]},black!45,line width=3.2pt]
   (0.56,-0.68) -- (0.06,-0.12);
  \foreach \r in {1.18,1.39,1.60}{
   \foreach \ang in {0,15,30,45}{
    \pgfmathsetmacro{\outerr}{\r+0.21}
    \pgfmathsetmacro{\outera}{\ang+15}
    \path[draw=black!80,line width=0.35pt,fill=white]
      (\ang:\r) arc[start angle=\ang,end angle=\outera,radius=\r]
      -- (\outera:\outerr) arc[start angle=\outera,end angle=\ang,radius=\outerr] -- cycle;
   }
  }
  \foreach \r/\ang in {1.18/30,1.39/15,1.60/45}{
   \pgfmathsetmacro{\outerr}{\r+0.21}
   \pgfmathsetmacro{\outera}{\ang+15}
   \path[fill=black!85,draw=black!85,line width=0.25pt]
    (\ang:\r) arc[start angle=\ang,end angle=\outera,radius=\r]
    -- (\outera:\outerr) arc[start angle=\outera,end angle=\ang,radius=\outerr] -- cycle;
  }
 \end{scope}
\end{scope}

\begin{scope}[shift={(-6.3,-9.56)},scale=1.20,transform shape]
\path[draw=omgreen,line width=0.9pt,fill=omgreen!7]
 (7.20,4.65) .. controls (6.70,4.64) and (6.65,5.12) .. (6.92,5.37)
 .. controls (6.55,5.80) and (6.88,6.24) .. (7.25,6.20)
 .. controls (7.09,7.00) and (7.60,7.45) .. (8.10,7.23)
 .. controls (8.47,7.74) and (8.91,7.65) .. (9.12,7.32)
 .. controls (9.46,7.76) and (10.02,7.51) .. (10.09,7.17)
 .. controls (10.68,7.43) and (11.05,6.94) .. (10.87,6.35)
 .. controls (11.44,6.12) and (11.32,5.50) .. (10.95,5.28)
 .. controls (11.30,4.83) and (10.82,4.37) .. (10.40,4.52)
 .. controls (10.15,4.08) and (9.62,4.06) .. (9.33,4.40)
 .. controls (8.97,4.02) and (8.45,4.15) .. (8.28,4.49)
 .. controls (7.78,4.18) and (7.28,4.23) .. cycle;
\node[text=omgreen,font=\rmfamily\fontsize{20}{22.5}\selectfont] at (9.0,6.76) {Truth};
\begin{scope}[shift={(8.25,5.10)}]
 \draw[-{Stealth[length=6pt,width=5pt]},black!45,line width=3pt] (-0.78,0.65)--(-0.07,0.06);
 \draw[-{Stealth[length=6pt,width=5pt]},black!45,line width=3pt] (0.65,-0.62)--(0.06,-0.06);
 \foreach \x/\y in {1.15/1.0,1.50/1.03,1.78/0.95,1.80/0.74,1.55/0.48,1.85/0.22,1.55/-0.08}{
  \draw[-{Stealth[length=4.3pt,width=3.3pt]},omgreen,line width=0.9pt] (0,0)--(\x,\y);
 }
\end{scope}
\end{scope}

\node[net,draw=omburgundy,fill=omblue!5] (gen) at (4.5,5.3) {Generator\\[3pt]$g(z)$};
\node[net,minimum width=3.4cm,draw=omburgundy,fill=omorange!5] (disc) at (13.0,5.3) {Discriminator\\[3pt]$f(x)$};
\node[reweighted,draw=omblue,fill=omblue!7] (rgen) at (4.5,1.5) {Reweighted\\Generation};
\node[reweighted,draw=omorange,fill=omorange!7] (rsim) at (13.0,1.5) {Reweighted\\Simulation};

\draw[flow,omblue] (1.10,7.86) -- (1.10,5.3) -- (gen.west);
\draw[flow,omblue] (gen.south) -- (rgen.north);
\draw[flow,omorange] (16.90,7.86) -- (16.90,1.5) -- (rsim.east);
\draw[flow,omorange] (rsim.north) -- (disc.south);

\draw[flow,black] (rgen.east) -- (rsim.west);
\node[note,text=black,font=\rmfamily\fontsize{14}{16}\selectfont,anchor=south] at (8.75,1.88) {Induced Weights};
\draw[flow,omburgundy,line width=1.25pt,dashed,dash pattern=on 4pt off 3pt] (disc.west) -- (gen.east);
\node[note,text=omburgundy,font=\rmfamily\bfseries\fontsize{14}{16}\selectfont,anchor=south] at (8.75,5.68) {Gradient Update};

\draw[flow,black!65,preaction={draw=white,line width=3.6pt,-}]
  (15.865,-2.6) -- (18.0,-2.6) -- (18.0,5.3) -- (disc.east);

\node[rotate=90,font=\rmfamily\fontsize{22}{24}\selectfont] at (4.5,-0.06) {$\approx$};
\node[rotate=90,font=\rmfamily\fontsize{22}{24}\selectfont] at (13.0,-0.06) {$\approx$};
\end{tikzpicture}
}
\caption{The \omniran\ training procedure. The generator reweights
Generation, and the same normalized event weights are transferred to paired
Simulation events. The discriminator compares reweighted Simulation with
Data and provides the gradient update of the generator. The $\approx$ symbols
indicate the intended agreement of reweighted Simulation with Data and
reweighted Generation with Truth upon convergence. Illustration inspired by Refs.~\cite{Andreassen:2019cjw, Qureshi:2026oiv}.}
\label{fig:omniran_schematic}
\end{figure}
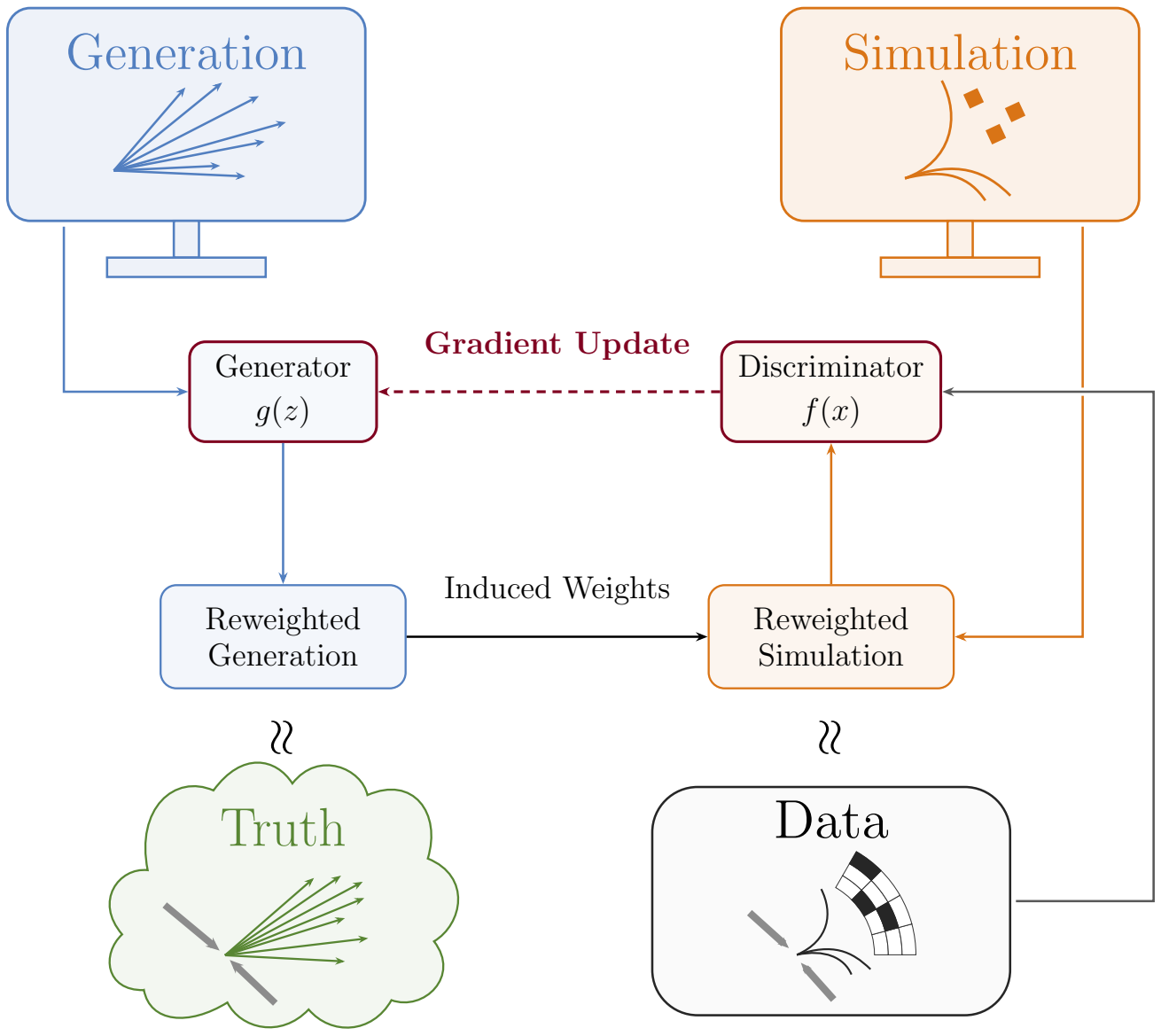

\subsection{Reweighting Adversarial Networks}

\ran s~\cite{Qureshi:2026oiv} learn a particle-level weight function $g(z)$
directly through an adversarial detector-level constraint. In the
original formulation, this constraint is the Wasserstein-1 distance
between reweighted Simulation and Data. Rather than solving the
optimal-transport problem directly, \ran s estimate the distance through
its Kantorovich--Rubinstein dual form~\cite{Villani_2009},
\begin{equation}
 W_1(\qt,p)=\sup_{\|c\|_{\rm Lip}\leq1}
 \left\{\E_{x\sim\qt}[c(x)]-\E_{x\sim p}[c(x)]\right\},
 \label{eq:wasserstein_game}
\end{equation}
where the supremum runs over all 1-Lipschitz functions of the detector-level features. A critic network $c(x)$ parameterizes this function and is trained to maximize the bracketed objective, so that its value approximates $W_1$, while the generator $g$ is trained to reduce it. The dual interpretation holds only for Lipschitz critics, a constraint that is imposed approximately in practice, for example through a gradient penalty~\cite{Arjovsky:2017fjr,Gulrajani:2017kpy}.

The simulated pairing is central to this construction. A weight computed from $z_i$ also multiplies the contribution of its reconstructed partner $x_i$ to the critic objective. Derivatives can therefore propagate from the detector-level objective to the generator through $g(z_i)$, while the simulated events remain fixed. The procedure requires neither a network that generates new events nor derivatives of the detector simulation. Related approaches use adversarial reweighting to extract moments~\cite{Desai:2024yft} or minimize optimal-transport discrepancies~\cite{Pan:2024rfh,Craig:2026caw}.

We retain this reweighting construction in \omniran, using constituent networks for the generator $g(z)$ and discriminator $f(x)$. We change the adversarial loss to non-saturating binary cross entropy, with $f(x)$ giving the probability of belonging to Data. The \omniran{} loss therefore does not carry the Wasserstein interpretation of the standard RAN.

\subsection{AUSSIE}

\aussie~\cite{Ore:2026qgp} provides another way to determine particle-level weights without an outer unfolding iteration. A detector classifier is first trained to distinguish Data from the original Simulation. Its parameters are then held fixed while a generator learns weights from a stationarity condition on the classifier objective. The condition is imposed by minimizing a norm of the objective's derivatives with respect to the classifier parameters.

This approach separates classifier training from unfolder training. In \omniran, the two networks continue to evolve together throughout the adversarial fit. We implement the automatic differentiation formulation of \aussie\ with its $L_1$ parameter-gradient penalty, using the same \pfn\ body as the other methods. The explicit objective and optimizer settings are given in Sec.~\ref{sec:training_details}. The common architecture lets us compare these different ways of learning weights with the same constituent information.

\subsection{Generative and Profile Unfolding}

An alternative to reweighting is to fully generate the unfolded events. Early applications used generative adversarial networks (GANs) to correct detector distortions~\cite{Datta:2018mwd,Bellagente:2019uyp}; conditional invertible networks and likelihood-based constructions subsequently provided models of the relation between the two levels~\cite{Bellagente:2020piv,Vandegar:2020yvw,Howard:2021pos,Backes:2022sph,Ackerschott:2023nax}. Closest in spirit to \ran, a generator of particle-level events can be trained adversarially against detector-level data, with the detector replaced by a learned forward-model surrogate~\cite{Alanazi:2020jod,Alghamdi:2023emm}. More recent approaches use diffusion, Schr\"odinger bridges, or direct distribution mapping~\cite{Diefenbacher:2023wec,Butter:2023ira,Butter:2024vbx}, including latent representations of variable-length particle sets~\cite{Shmakov:2023kjj,Shmakov:2024gkd}. Prior dependence, closure, and the use of generated samples in subsequent analyses remain active areas of research~\cite{Butter:2025via,Butter:2025mek,Petitjean:2025tgk,Pazos:2024nfe}. Reweighting by contrast preserves the original events and their kinematic constraints, but requires sufficient support in that sample.

All of these methods rely on a well-specified model of the detector response. Uncertainties in this model can be represented by nuisance parameters and constrained together with the unfolded distribution, as studied in profiled unbinned unfolding and multidimensional deconvolution~\cite{Chan:2023tbf,Zhu:2024drd,Zhu:2025uyn}. Profile RAN~\cite{ProfileRAN2026} extends adversarial reweighting in this direction. For this study, we hold the nominal response fixed to isolate the behavior of the full phase-space unfolding formulations.

\section{Full Phase Space Reweighting with OmniRAN}
\label{sec:method}
The core idea of \ran{} is to determine a particle-level reweighting function by comparing its detector-level prediction with Data. Extending this construction to full phase space requires a network that can describe events with different numbers and types of particles, together with an objective that remains practical in this high-dimensional setting. We address these requirements with PFNs and a non-saturating adversarial loss. The resulting method, \omniran, determines one weight per simulated event, which can subsequently be used to measure many observables simultaneously. Figure~\ref{fig:omniran_schematic} shows the training procedure.

\subsection{Adversarial Reweighting Objective}

Let a Generation event $z$ and its paired Simulation event $x$ be distributed according to $q(z,x)=q(z)r(x|z)$. Following the \ran{} notation, we parameterize a positive reweighting function $g(z)$ by a neural network with parameters $\bm\beta$. Reweighting the simulated sample gives the particle-level and detector-level distributions as
\begin{align}
 \widetilde q(z)&=\frac{g(z)q(z)}{\widehat P(\bm\beta)},
 \label{eq:weighted-truth}\\
 \widetilde q(x)&=\int \widetilde q(z)r(x|z)\,\mathrm{d}z.
 \label{eq:weighted-response}
\end{align}
The empirical normalization $\widehat P(\bm\beta)$ is the sample mean of $g(z)$, so that the reweighted sample describes a probability distribution. Because $z_i$ and $x_i$ belong to the same simulated event, the weight assigned to $z_i$ also determines the weight of $x_i$. The detector response in Eq.~\eqref{eq:weighted-response} is therefore supplied by the paired sample itself. This is the essential feature that allows a generator to be trained using detector-level constraints without a differentiable detector model.

The discriminator distinguishes Data, with density $p(x)$, from reweighted Simulation, with density $\widetilde q(x)$. In particular, the discriminator output $f(x)$ estimates the probability that an event belongs to Data. With the generator weights held fixed and balanced (equally weighted) classes, the optimal discriminator satisfies $f^*(x)=p(x)/[p(x)+\widetilde q(x)]$. Any deviations of $f^*(x)$ from $1/2$ thus identify discrepancies for the generator to correct.

For source and data minibatches of sizes $N_{\rm sim}$ and $N_{\rm data}$, respectively, we estimate the normalization as
\begin{equation}
 \widehat P(\bm\beta)=\frac{1}{N_{\rm sim}}\sum_{i=1}^{N_{\rm sim}}g(z_i).
 \label{eq:batch-normalization}
\end{equation}
The discriminator minimizes the balanced binary cross entropy,
\begin{align}
 \mathcal{L}_f[g,f]={}&-\frac{1}{2N_{\rm data}}\sum_{j=1}^{N_{\rm data}}
       \log f(x_j^{\rm data})\nonumber\\
 &-\frac12\frac{\sum_{i=1}^{N_{\rm sim}}g(z_i)
       \log\!\left[1-f(x_i)\right]}{\sum_{i=1}^{N_{\rm sim}}g(z_i)}.
 \label{eq:discriminator-loss}
\end{align}
Holding the discriminator fixed, the generator
minimizes the non-saturating objective~\cite{Goodfellow:2014upx},
\begin{equation}
 \mathcal{L}_g[g,f]=-\frac12
 \frac{\sum_{i=1}^{N_{\rm sim}}g(z_i)\log f(x_i)}
      {\sum_{i=1}^{N_{\rm sim}}g(z_i)}.
 \label{eq:generator-loss}
\end{equation}
In the original \gan{} formulation, the minimax generator loss can provide weak gradients when the discriminator confidently rejects generated events, assigning them $f(x)\simeq0$. Replacing $\log[1-f(x)]$ by $-\log f(x)$ provides stronger gradients early in training while preserving the same distribution-matching equilibrium~\cite{Goodfellow:2014upx}. Here, for small discriminator scores, the minimax loss $\log[1-f(x)]\simeq-f(x)$ compresses differences between events, whereas $-\log f(x)$ retains differences between their relative scores. These loss differences drive the redistribution of normalized weights, as made explicit below.

The two networks are trained alternately. The discriminator learns where Simulation and Data differ, while the weight network redistributes the Generation probability mass so that its detector-level counterpart becomes more data-like. Although we refer to the weight network as the generator, its output moves event probabilities, rather than generating or moving features.

The normalization in Eq.~\eqref{eq:batch-normalization} has an important role in this optimization. With $\ell_i=-\log f(x_i)$ and $\bar\ell_g=\sum_i g(z_i)\ell_i/\sum_i g(z_i)$, differentiating the complete normalized objective gives
\begin{equation}
 \frac{\partial\mathcal{L}_g[g,f]}{\partial g(z_i)}
       =\frac{\ell_i-\bar\ell_g}{2\sum_k g(z_k)}.
 \label{eq:normalized-gradient}
\end{equation}
Each event is compared with the current weighted average: the gradient favors larger weights for events with smaller discriminator loss and smaller weights for those with larger loss. Differentiating the normalization denominator is therefore essential. It removes the unphysical freedom to lower the loss by changing only the overall weight scale. During training we estimate this denominator within each minibatch while the test-set unfolded distributions use normalization over the entire evaluated sample.

This objective differs from the Wasserstein construction of \ran~\cite{Qureshi:2026oiv}. In particular, Eqs.~\eqref{eq:discriminator-loss} and~\eqref{eq:generator-loss} use a probabilistic discriminator and require no unit Lipschitz constraint. We explored Wasserstein objectives~\cite{Arjovsky:2017fjr} with gradient penalties~\cite{Gulrajani:2017kpy} and spectral normalization~\cite{Miyato:2018tgo}, which have been proposed to stabilize critic training but found them to perform poorly. We attribute this, at least in part, to the difficulty of maintaining a 1-Lipschitz critic on variable-length particle sets. The gradient penalty only softly penalizes the gradient norm at points interpolated between Data and Simulation events, which for padded particle sets depend on the ordering and padding of the constituents. These interpolates are generally unphysical, so the penalty constrains inputs that resemble neither Data nor Simulation. Spectral normalization bounds each layer separately, which typically yields a loose bound that can over-constrain the critic, as in the case of RAN \cite{Qureshi:2026oiv}. 

Within the binary-cross-entropy formulation, we compared minimax and non-saturating losses~\cite{Goodfellow:2014upx}, and also explored zero-centered input-gradient penalties~\cite{pmlr-v80-mescheder18a}, and relativistic discrimination~\cite{Relativistic2018,Huang_2024}; the latter two did not provide any meaningful improvement in accuracy. Feature matching \cite{Salimans:2016kpc} improved fidelity in some configurations, but its benefit depended on fine-tuning the loss and penalty strength parameters. We thus opted for the simplicity of the vanilla non-saturating objective without further additions for our nominal \omniran{} formulation.

\subsection{Particle Flow Network Backbone}

An event's (or equivalently jet's) constituent multiplicity fluctuates, and the order in which its
particles are stored has no physical significance. PFNs~\cite{Zaheer:2017wmg,Komiske:2018cqr} naturally accommodate both properties. For
constituents $p_k$, a \pfn{} has the form
\begin{equation}
 \mathrm{PFN}(\{p_k\})=F\!\left(\sum_k\Phi(p_k)\right).
 \label{eq:pfn}
\end{equation}
The same map $\Phi$ acts on every particle. Summing its outputs produces a fixed-dimensional, permutation-invariant representation, which is passed to the event network $F$. Both maps are parameterized by learned neural networks: $\Phi$ embeds each particle's kinematics and identity in a latent space, and $F$ combines the summed features to describe the event (or jet). Nonlinear functions of these features can encode correlations among particles, even though $\Phi$ acts on each constituent separately~\cite{Zaheer:2017wmg,Komiske:2018cqr}. The sum also retains multiplicity information. A single network can therefore process events with different particle counts, with padded entries excluded from the sum.

We use independent \pfn s for the generator and discriminator, acting on particle-level and detector-level constituents, respectively. Both networks have scalar outputs, with a sigmoid for the discriminator probability $f(x)$ in Eq.~\eqref{eq:discriminator-loss}. For the generator, positivity is enforced by the softplus activation 
\begin{equation} g(z)=\operatorname{softplus}[\mathrm{NN}(z;\bm\beta)] =\log\!\left[1+e^{\mathrm{NN}(z;\bm\beta)}\right]. \label{eq:positive-head} \end{equation} 
This activation is smooth, spans all positive weights, and grows linearly for large positive inputs. Its asymptotic behavior moderates large weights relative to an exponential, while allowing weights to grow more rapidly than the log-softplus activation studied in the original \ran{} architecture~\cite{Qureshi:2026oiv}.

We varied generator and discriminator capacity and compared sum and mean pooling, as well as additional pooling statistics, within the permutation-invariant construction~\cite{Zaheer:2017wmg,Komiske:2018cqr}. We also explored batch normalization~\cite{Ioffe:2015ovl}, layer normalization~\cite{Ba:2016jcy}, and dropout~\cite{Srivastava:2014kpo}, motivated by their use in improving optimization or reducing overfitting. We retain sum pooling without normalization layers or dropout for the comparison presented here. The architecture and training settings shared by the benchmarks are specified in Sec.~\ref{sec:training_details}; the constituent inputs are defined separately for each experiment.

It is worth noting that this formulation also admits other backbones that act on sets of particles. Transformers~\cite{Vaswani:2017lxt,pmlr-v97-lee19d}, for example, are a particularly attractive alternative since attention layers can effectively capture intricate correlations among constituent particles. Sans positional encodings, Transformers are also permutation equivariant, so the pooled representation is unchanged under any reordering of the particles. Applications in particle physics have used point-cloud transformers~\cite{Mikuni:2021pou}, Particle Transformers~\cite{Qu:2022mxj}, and the Lorentz-equivariant Geometric Algebra Transformer ({L-GATr})~\cite{Spinner:2024hjm}. Learned representations from large-scale pretraining have also found success in unfolding within the \textsc{OmniLearn}~\cite{Mikuni:2024qsr} and \textsc{OmniLearned}~\cite{Bhimji:2025isp} frameworks. Lorentz-equivariant architectures such as {L-GATr}~\cite{Spinner:2024hjm} have recently been shown to achieve state-of-the-art performance in reweighting-based unfolding~\cite{Breso-Pla:2026tlz}. With that said, we use \pfn s throughout this study because they are computationally efficient and because a common backbone separates the effect of the unfolding formulation from that of the network. We leave a systematic study of different backbone architectures, both for \omniran{} and for unfolding methods more generally, to future work.

The networks learn from the particle set rather than a prescribed list of observables. The same fitted weights can therefore be used for any observable $O(z)$ defined on the stored Generation events through \begin{equation} \langle O\rangle_{\widetilde q} =\frac{\sum_i g(z_i)O(z_i)}{\sum_i g(z_i)}. \end{equation} No separate fit is needed when the observable or its histogram binning is changed.

\subsection{Regularization, Optimization, and Training}

Increasing the dimensionality of the reweighting function makes
regularization especially important. There are two sources of
instability: the inverse problem can amplify small detector-level
fluctuations, and the generator and discriminator continuously change each
other's training objective. We address the latter by giving the
discriminator more updates than the generator, and reduce fluctuations in
the inferred weights by averaging the generator parameters.

We use alternating \textsc{Adam} updates~\cite{Kingma:2014vow} and maintain
EMAs of the generator parameters $\bm\beta$~\cite{GANEMA2019},
\begin{equation}
 \overline{\bm\beta}_t^{(h)}=2^{-1/h}\overline{\bm\beta}_{t-1}^{(h)}
                  +(1-2^{-1/h})\bm\beta_t,
 \label{eq:ema}
\end{equation}
where $t$ counts generator updates and $h$ is the averaging half-life.
After $h$ updates, the contribution of an earlier parameter value is
reduced by one half. Each average defines a separate generator whose
parameters follow the recent training trajectory more slowly than the
parameters being optimized. Averaging can suppress rapid oscillations
in adversarial training, as studied in Ref.~\cite{GANEMA2019}.

These averaged generators are used to evaluate candidate event weights
on detector-level validation data. If an average is selected, its
parameters are used to predict the final unfolded weights. The averages
do not replace the parameters being optimized since the discriminator
continues to train against the current generator, and gradient updates
act on the current parameters. Their validation scores do enter the
early-stopping and checkpoint-selection decisions, however. Parameter averaging
thus changes the candidate weight
function used for validation and prediction without changing the
adversarial objective. It also differs from averaging the predictions
of several saved generators, since a nonlinear network evaluated at
averaged parameters need not give the average of its outputs.

For hyperparameter optimization, we varied learning rates, update ratios, and batch sizes to test the
balance between the generator and discriminator. The importance of
their relative optimization time scales has also been studied using
separate learning rates~\cite{NIPS2017_8a1d6947}.
We compared alternating and simultaneous updates with \textsc{RMSprop}~\cite{Tieleman:2012},
as used in Ref.~\cite{Arjovsky:2017fjr}, \textsc{Adam}~\cite{Kingma:2014vow}, and
\textsc{ExtraAdam}~\cite{ExtraAdam2019}. The latter uses an extrapolation
step to account for the changing adversarial objective. Related work
has also studied optimizers that stabilize neural likelihood-ratio
estimation~\cite{DeLuca:2025ruv}.
We also examined penalties on weight variance, motivated by the relation
between importance-weight fluctuations and effective sample
size~\cite{Sanz_Alonso_2020}, and averages of checkpoint
predictions, an ensemble construction related to
Ref.~\cite{SnapshotEnsembles2017}. Their benefits showed sensitivity to the loss
and update schedule;
the nominal formulation uses alternating \textsc{Adam} with parameter
averaging and no explicit weight penalty.

Training losses alone provide an ambiguous measure of unfolding quality,
since a change can reflect either improved agreement or a stronger
discriminator. We instead monitor a joint SWD~\cite{Bonneel_2014}
between Data and weighted Simulation. We standardize the detector
observables specified for each benchmark and project them onto 256 fixed
unit directions. For each direction $k$, we compute the one-dimensional
weighted Wasserstein distance $W_1^{(k)}$ between the projected samples.
Their average defines the validation score,
\begin{equation}
 \operatorname{SWD}[g]=\frac{1}{256}\sum_{k=1}^{256}
 W_1^{(k)}[\widetilde q(x),p(x)].
 \label{eq:validation-swd}
\end{equation}
The projections include correlations among the observables while keeping
the validation calculation tractable. The observable scales and projection
directions are fixed throughout training.

We use one validation sample to monitor training and a disjoint sample to
choose among the best raw and averaged generators. This separates the
stopping decision from the final comparison of candidate weight functions.
Training stops after ten epochs without an improved
monitoring score. Target particle-level i.e.~Truth information is reserved for closure
evaluation and enters neither training nor checkpoint selection.
Section~\ref{sec:training_details} gives the full optimization and
validation settings, together with the \omnifold{} and \aussie{}
implementations used for comparison.

\section{Numerical Experiments}
\label{sec:experiments}

We now compare \omniran\ with \omnifold\ and \aussie\ on benchmarks of
various scope. The $Z$+jets benchmark of Sec.~\ref{sec:jets} unfolds the
constituents of a single jet, and the $tHj$ benchmark of
Sec.~\ref{sec:yukawa} unfolds reconstructed objects to the momenta of the
hard scattering. A full-event study of deep-inelastic scattering with
\textsc{H1} simulation is presented in Appendix~\ref{app:h1}. In each case,
an alternative simulation plays the role of nature, so that Truth is
available to evaluate closure. We first describe the network implementation
shared by the three methods (Sec.~\ref{sec:training_details}) and the
protocol used to evaluate them (Sec.~\ref{sec:evaluation}), and we close
with a discussion of their complementarity (Sec.~\ref{sec:complementarity}) and comparison of their computational cost (Sec.~\ref{sec:timing}).

\subsection{Network Implementation}
\label{sec:training_details}

All three methods share a common PFN
backbone~\cite{Komiske:2018cqr,Andreassen:2019cjw}. Within each benchmark, they receive the
same inputs and use the same hidden widths, pooling, event partitions, and
evaluation samples, so that the comparison controls for the input
representation and network capacity. Only the output heads, objectives, and
optimization procedures are specific to each method. This choice requires
one departure from the original \aussie\ study, which uses L-GATr~\cite{Ore:2026qgp,Spinner:2024hjm}. Here,
both its detector classifier and its unfolder are \pfn s, so our results
assess the \aussie\ stationarity objective with the common architecture. The
settings below apply to all benchmarks; the input representations,
validation observables, and any experiment-specific optimization settings
are given with each benchmark.

\subsubsection{Common Implementation}

All three methods are implemented in \pytorch~\cite{Paszke:2019xhz}. Each
network has the permutation-invariant form of Eq.~\eqref{eq:pfn}, with
constituent-map widths $\Phi=(100,100,256)$, event-map hidden widths
$F=(100,100,100)$, \relu\ activations~\cite{pmlr-v15-glorot11a}, and masked
sum pooling. Networks in different roles have independent parameters: the
particle-level generator and detector-level discriminator in \omniran, the
classifiers at the two levels in \omnifold, and the detector-level
classifier and particle-level unfolder in \aussie. The hidden layers use
He-uniform initialization~\cite{He:2015dtg}, the output layer uses
Glorot-uniform initialization~\cite{pmlr-v9-glorot10a}, and all biases begin at
zero. There is no dropout, batch normalization, layer normalization, or
global-feature branch.

Only the input width changes between benchmarks; the hidden layers and
pooling are shared. The constituent map receives four features per particle
for $Z$+jets and five features per object or particle for $tHj$ and
\textsc{H1}, as defined in Secs.~\ref{sec:jets} and~\ref{sec:yukawa} and
Appendix~\ref{app:h1}. Padding is masked after the constituent network so
that its bias terms cannot enter the sum.

With four input features, each \omniran\ generator and discriminator has
82,457 trainable parameters, including biases, and each \omnifold\
classifier and \aussie\ classifier or unfolder has 82,558. With five input
features, the first layer gains 100 weights, giving 82,557 and 82,658
parameters, respectively. The difference between methods comes entirely
from the output layer. \omniran\ has a single scalar output, passed through
the softplus of Eq.~\eqref{eq:positive-head} for the generator and through a
sigmoid for the discriminator probability $f(x)$. \omnifold\ and \aussie\
instead retain the original two-output \pfn\ head, whose output difference
gives the classifier log probabilities or the \aussie\ log weight.

\subsubsection{\textup{\omniran}}

The generator and discriminator are trained with \adam~\cite{Kingma:2014vow},
using learning rates of $10^{-4}$ and first- and second-moment coefficients
of 0.9 and 0.999. Each discriminator update uses 128 simulated (source)
events and 128 Data (target) events. The generator is updated once every
five discriminator steps, using the same source batch and the updated
discriminator. One epoch traverses all complete source batches in a
shuffled order. Training runs for at most 100 epochs and stops early after
ten source-epoch equivalents without an improvement in the monitoring score.
No identity pretraining, gradient clipping, weight decay, spectral
normalization, score clipping, weight-mean penalty, weight-variance penalty,
or feature-matching penalty is applied.

Network parameters and forward computations use single precision, while the
generator's softplus activation, the normalized weights, and the objective
arithmetic use double precision. For numerical stability, the losses in
Eqs.~\eqref{eq:discriminator-loss} and~\eqref{eq:generator-loss} are
evaluated directly from the discriminator logits, using
$-\log f(x)=\operatorname{softplus}[-c(x)]$ and
$-\log[1-f(x)]=\operatorname{softplus}[c(x)]$. The source weights are
detached during discriminator updates, and the discriminator scores are held
fixed during generator updates. The gradient through the full
weight-normalization denominator is retained.

The validation split is partitioned deterministically into disjoint
monitoring and ranking pools, each with at most 32,768 events per domain;
the same events are used for all independent trainings. Within each pool,
the detector-level validation observables are centered on the target median
and divided by the target interquartile range. The 256 projection directions of
Eq.~\eqref{eq:validation-swd} are fixed across trainings, and the validation
coordinates are specified with each benchmark.

Three parameter averages, defined by Eq.~\eqref{eq:ema}, have half-lives of
100, 500, and 2000 generator updates. Each starts as a copy of the
initialized generator and is updated after every generator step, while the
live generator continues to supply the weights for adversarial training.
Every 250,000 source events and at each epoch boundary, we evaluate the raw
generator and the three averages. We retain the four best checkpoints
overall and the best checkpoint of each variant. A further candidate
averages the event-weight predictions of the last five raw monitoring
snapshots, with their relative scales fixed on validation events. The
candidate with the smallest joint SWD on the independent ranking pool
provides the reported weights, with exact ties resolved in favor of the
larger effective sample size.

\subsubsection{\textup{\omnifold}}

The \omnifold{} baseline follows the \pfn{} training recipe of
Ref.~\cite{Andreassen:2019cjw}. We perform five iterations, each comprising a
detector-level and a particle-level classifier fit. Both fits use balanced,
shape-normalized domain weights and \adam~\cite{Kingma:2014vow} with a learning
rate of $10^{-3}$, with batches of 500 randomly mixed events. Each fit
allows 100 epochs, with early stopping on the validation binary cross
entropy and a patience of ten epochs. The network for each step is carried
over between iterations, while its optimizer state is reset. Classifier probabilities
are obtained by exponentiating the raw log-probabilities scores, without logit or
weight clipping.

In the detector-level step, the new density ratio multiplies the
particle-level weights from the previous iteration, carried to Simulation.
The particle-level step then compares this pulled-back, weighted Generation
with Generation carrying its nominal weights but no learned correction, so
its probabilities directly give the complete updated correction. This convention
implements the two-step update of Sec.~\ref{sec:background} without an
additional multiplication in the second step.

\subsubsection{\textup{\aussie}}

The \aussie{} baseline uses the stationarity construction of
Ref.~\cite{Ore:2026qgp} with a \pfn{} classifier and unfolder. After the
detector-level classifier is trained, its parameter values are fixed while
their derivatives remain available. Denoting these parameters by
$\bm\alpha$, the classifier score $c(x)=\log[f(x)/(1-f(x))]$ is the learned
detector-level log ratio. The unfolder uses exponential weights,
$g(z)=\exp[\mathrm{NN}(z;\bm\beta)]$, and minimizes
\begin{align}
 \mathcal{L}_{\mathrm{MLC}}[g,c]&=\frac12\mathbb{E}_{q(z,x)}
 \left[-g(z)c(x)+e^{c(x)}-1\right],\\
 \mathcal{L}_{\mathrm{A}}[g,c]&=\frac{1000}{N_{\rm par}}
   \left\|\nabla_{\bm\alpha}\mathcal{L}_{\mathrm{MLC}}[g,c]\right\|_1,
 \label{eq:aussie-objective}
\end{align}
where $N_{\rm par}$ counts all classifier parameters, including both output rows.
The two-output \pfn{} head is retained because this gradient objective
depends on the classifier parameterization. The unfolder weights are not
normalized within this objective; the reported distributions are
normalized for shape comparisons.

Both networks are trained using the schedule-free \textsc{AdamW}~\cite{Defazio_2024} optimizer, with zero weight decay and 5000 warmup steps.
The nominal classifier and unfolder learning rates are $10^{-3}$ and
$5\times10^{-3}$, respectively; their first-moment coefficients are 0.9 and
0.98, and both use a second-moment coefficient of 0.999. Batches contain 256
mixed-domain events, of which the unfolder uses only the source events.
There is one classifier stage and one unfolder stage, each capped at 100
epochs with a patience of ten. The classifier is selected by its validation
cross entropy, and five shortlisted unfolder checkpoints are compared using
the independent detector-level SWD pool. These parameters were arrived at after mild hyperparameter optimization following grid scans.

\subsection{Evaluation Protocol}
\label{sec:evaluation}

All benchmarks are evaluated with a common protocol. The paired events of
each sample are divided into fixed training, validation, and test
partitions in the proportions 75\%, 10\%, and 15\%, with particle- and
detector-level partners always assigned to the same partition. Each method
is trained four times on these fixed partitions, so that the spread of the
results reflects the variation of the training procedure on a common event
sample. The unfolding models learn from Generation, its paired Simulation,
and Data; Truth enters neither training nor checkpoint selection and is used
only to evaluate closure.

Because the same particle-level weights are applied to Generation and to its
paired Simulation, each method also provides a forward-folded prediction at
detector level, which tests how well the reweighted Simulation reproduces
Data. Figures show the mean of the four separately normalized predictions,
with error bars that combine their sample standard deviation and the finite
Monte Carlo uncertainty. Data, Truth, and the unweighted predictions carry
finite-sample errors.

Beyond visual comparisons, we quantify the agreement between two distributions $p$ and $q$ with two
complementary distance measures. For normalized histogram probabilities $p_b$ and
$q_b$, the Vincze--Le Cam (VLC) divergence \cite{Vincze_1981,Cam_1986} is~
\begin{equation}
 \vlc(p,q)=\frac12\sum_{b:p_b+q_b>0}
                  \frac{(p_b-q_b)^2}{p_b+q_b}.
 \label{eq:vlc}
\end{equation}
We also calculate the unbinned one-dimensional Wasserstein
distance~\cite{Villani_2009},
\begin{equation}
 W_1(p,q)=\int_{-\infty}^{+\infty}
                 |F_p(t)-F_q(t)|\,\dd t ,
 \label{eq:w1}
\end{equation}
where $F_p$ and $F_q$ are the cumulative distributions. The two measures are
sensitive to different features of a distribution. In particular, the VLC compares the
probability in fixed bins and is dimensionless, whereas $W_1$ measures the
distance through which probability must be transported along the
observable, in the units of that observable. Smaller values indicate better
agreement in both cases. The tables report the mean and sample standard
deviation of each distance over the four trainings, together with the value
for the unweighted Generation as a reference.

\subsection{\texorpdfstring{$Z$}{Z}+Jets Leading-Jet Benchmark}
\label{sec:jets}

Our first benchmark is the unfolding of hadronic jets in proton--proton
collisions, the setting of the original \omnifold\
study~\cite{Andreassen:2019cjw}. Jet substructure provides a natural test of full
phase-space unfolding: the same constituent distribution determines
observables sensitive to the jet mass, angular structure, particle
multiplicity, and fragmentation~\cite{Kogler:2018hem,Larkoski:2017jix}.
These observables have different detector responses, yet none of them needs
to be specified when training the unfolding model. As in
Ref.~\cite{Andreassen:2019cjw}, Generation and Truth are produced by two event
generators with different parton-shower and hadronization models, and we ask
whether a single set of learned weights can recover all of their
differences simultaneously.

\subsubsection{Samples and Inputs}

We use the public $Z$+jets samples of
Refs.~\cite{Andreassen:2019cjw,https://doi.org/10.5281/zenodo.3548091}, generated at
$\sqrt{s}=14$ TeV with \pythia\ (v8.243) using Tune 26 ATLAS A14 variation
$-2$~\cite{Sjostrand:2014zea,TheATLAScollaboration:2014rfk}, and with the default tune of
\herwig\ (v7.1.5)~\cite{Bahr:2008pv,Bellm:2017bvx}. Both samples are passed through
\delphes\ (v3.4.2) with the CMS detector configuration~\cite{deFavereau:2013fsa}.
Jets are clustered using the anti-$k_t$ algorithm~\cite{Cacciari:2008gp} with
radius parameter $R=0.4$, implemented in \fastjet~\cite{Cacciari:2011ma,Cacciari:2005hq}.
Particle-level jets are clustered from stable particles, excluding neutrinos
and the undecayed $Z$ boson, while detector-level jets are clustered from
reconstructed particle-flow objects. The samples use a minimum hard-process
transverse-momentum scale of 150 GeV and a final-state selection
$p_T^Z\geq200$ GeV, which reduces sensitivity to jet acceptance effects.
Jets above 10 GeV are retained, and we study the hardest jet at each level.
Particle- and detector-level jets are paired by event, without an additional
geometric matching requirement.

The \pythia\ sample provides Generation and Simulation, and the \herwig\
sample provides Truth and Data. After selection, there are 1,632,442
\pythia\ pairs and 1,686,956 \herwig\ pairs, which are partitioned and used
as described in Sec.~\ref{sec:evaluation}.

All three methods receive the same constituent inputs,
\begin{equation}
 p_k=\left(\frac{p_{T,k}}{100\,\mathrm{GeV}},\,
 y_k-y_{\mathrm{jet}},\,\phi_k-\phi_{\mathrm{jet}},\,f_{\mathrm{PID},k}\right),
 \label{eq:jet-inputs}
\end{equation}
where the azimuthal difference is wrapped to $[-\pi,\pi)$ and
$f_{\mathrm{PID},k}$ is the scalar particle-identity encoding of the
dataset. The fixed species codes $0,\ldots,13$, divided by ten before
entering the network, label photons, charged and neutral hadrons, and
charged leptons; at detector level, they retain only the
particle-identification information available for reconstructed
particle-flow objects~\cite{Andreassen:2019cjw,https://doi.org/10.5281/zenodo.3548091}. Every
positive-$p_T$ constituent is retained. The transverse momentum is expressed in
units of $100\,\mathrm{GeV}$ rather than as a fraction of the constituent
$p_T$ sum, and no jet-level features are supplied. Following standard practice in jet substructure studies, we center the angular coordinates of the constituents on the jet axis, thereby removing the absolute jet rapidity and azimuth from the network inputs. While this facilitates comparisons with previous studies, we note that the detector response depends nontrivially on the rapidity. As such, discarding this information can limit the accuracy of the unfolding.

\subsubsection{Observables}

We evaluate the unfolding with 15 observables, each computed at particle and
detector level from the same reweighted events. Six are the observables of
the original \omnifold\ comparison~\cite{Andreassen:2019cjw} i.e.~the jet mass $m$,
constituent multiplicity $M$, jet width $w$, groomed mass
$\ln\rho=\ln(m_{\rm SD}^2/(\pt^{\rm jet})^2)$, $N$-subjettiness ratio
$\tau_{21}$, and groomed momentum fraction $z_g$. Multiplicity counts the
constituents with non-zero $\pt$, and width is the
transverse-momentum-weighted angularity with
$\beta=1$~\cite{Larkoski:2014pca}, equivalent to $\tau_1^{(\beta=1)}$ in
this sample. We use
$\tau_{21}=\tau_2^{(\beta=1)}/\tau_1^{(\beta=1)}$~\cite{Thaler:2010tr,Thaler:2011gf}.
Grooming uses the Soft Drop procedure with $z_{\rm cut}=0.1$ and
$\beta=0$~\cite{Larkoski:2014wba,Dasgupta:2013ihk}; $m_{\rm SD}$ is the groomed
jet mass, and $z_g$ is the momentum fraction of the softer selected
branch~\cite{Larkoski:2015lea}. Together, these observables probe the mass,
radiation pattern, and splitting structure of the jet. Multiplicity is
especially sensitive to soft particles and detector reconstruction, while
grooming suppresses soft, wide-angle radiation.

The remaining nine observables extend the comparison to jet kinematics,
additional angular structure, and particle composition. They are the
leading-jet transverse momentum $\pt$ and rapidity $y$, the Les Houches
angularity with $\beta=1/2$, the angularity $\lambda_2$ with
$\beta=2$~\cite{Larkoski:2014pca}, the 2-subjettiness
$\tau_2^{(\beta=1)}$~\cite{Thaler:2010tr}, the groomed mass
$m_{\rm SD}$ itself, the photon and charged $\pt$ fractions,
$\sum_{i\in\gamma}p_{\mathrm{T},i}/\sum_i p_{\mathrm{T},i}$ and
$\sum_{i\in{\rm charged}}p_{\mathrm{T},i}/\sum_i p_{\mathrm{T},i}$, and the
transverse-momentum dispersion
$\pt^D=\sqrt{\sum_i p_{\mathrm{T},i}^2}/\sum_i p_{\mathrm{T},i}$. The jet
kinematics and substructure observables are supplied with the public
sample, whereas the composition fractions and $\pt^D$ are calculated from
the constituent lists, with both charged hadrons and leptons contributing
to the charged fraction.

The detector-level observables also define the joint SWD used for \omniran\
checkpoint selection. As previously mentioned, the particle-level
observables enter only the closure evaluation.

\begin{figure*}[tp]
\centering
\includegraphics[width=\textwidth]{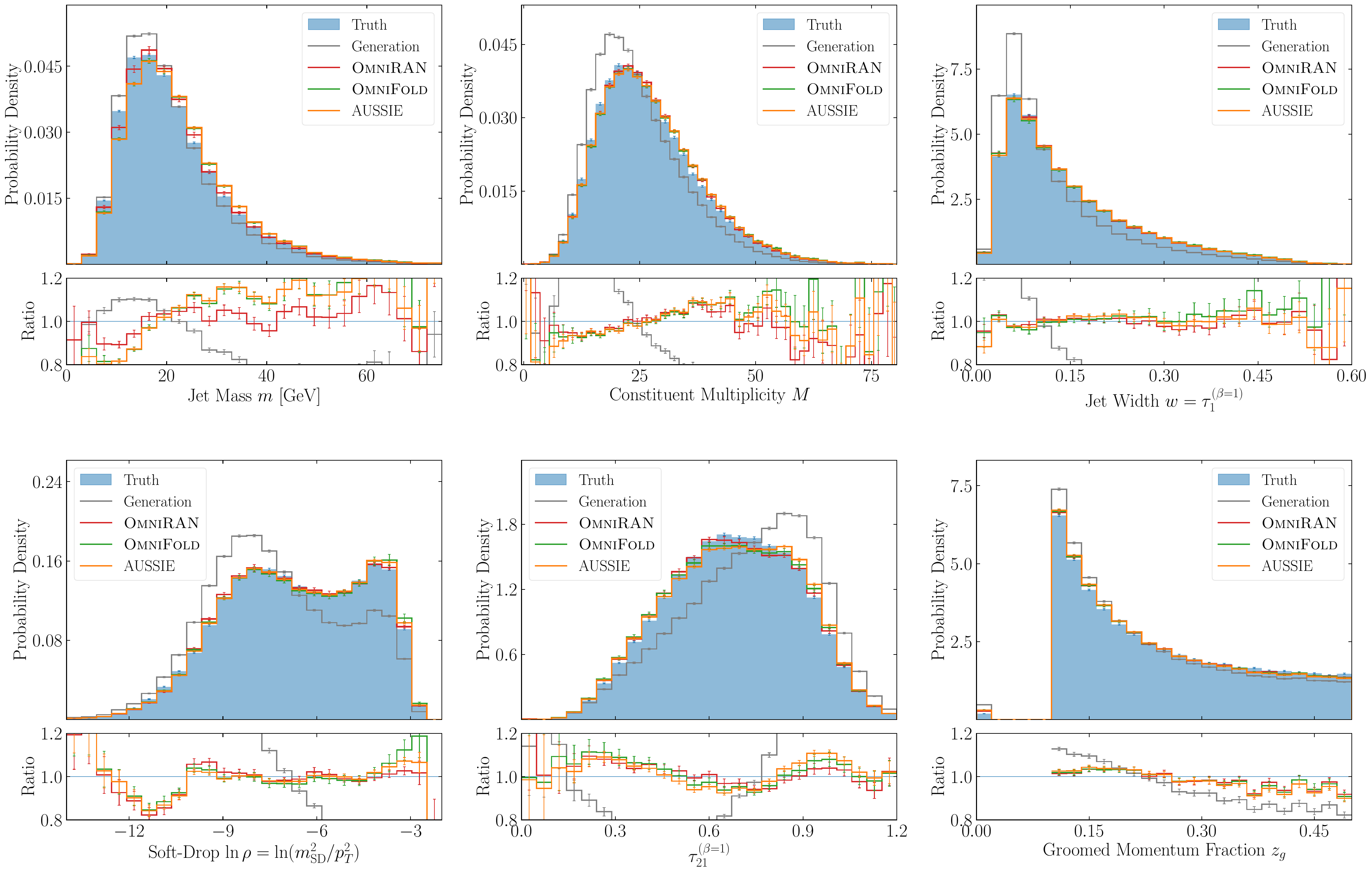}
\caption{Particle-level distributions for the six observables of the original \omnifold\ study \cite{Andreassen:2019cjw}: jet mass, multiplicity, width, $\ln\rho$, $\tau_{21}$, and $z_g$. Curves show the mean of four separately normalized predictions from \omniran, \omnifold, and \aussie. Error bars combine the sample standard deviation across seeds and finite Monte Carlo uncertainty. Generation and Truth have finite-sample errors. Lower panels show ratios to Truth, including its statistical uncertainty.}
\label{fig:truth_core_1}

\par\vspace{12pt}
\begingroup
\makeatletter
\renewenvironment{table*}[1][]{\def\@captype{table}}{}
\makeatother

\begin{table*}[t]
\centering
\begin{tabular*}{\linewidth}{@{\extracolsep{\fill}}lcrr@{\extracolsep{0pt}\,$\pm$\,}r@{\extracolsep{\fill}\quad}r@{\extracolsep{0pt}\,$\pm$\,}r@{\extracolsep{\fill}\quad}r@{\extracolsep{0pt}\,$\pm$\,}r@{}}
\toprule
\textbf{Observable} & \textbf{Scale} & \textbf{Generation} & \multicolumn{2}{c}{\textbf{\textsc{OmniFold}}} & \multicolumn{2}{c}{\textbf{\textsc{OmniRAN}}} & \multicolumn{2}{c}{\textbf{AUSSIE}} \\
\midrule
Jet Mass [GeV] & $10^{-1}$ & $3.510$ & $3.599$ & $0.489$ & $\boldsymbol{0.936}$ & $0.214$ & $3.634$ & $0.091$ \\
Multiplicity & $10^{-1}$ & $14.881$ & $0.804$ & $0.239$ & $\boldsymbol{0.601}$ & $0.104$ & $0.723$ & $0.059$ \\
Jet Width & $10^{-1}$ & $21.990$ & $0.341$ & $0.264$ & $\boldsymbol{0.125}$ & $0.054$ & $\boldsymbol{0.157}$ & $0.016$ \\
$\ln\rho$ & $10^{-1}$ & $19.398$ & $0.661$ & $0.301$ & $0.438$ & $0.051$ & $\boldsymbol{0.406}$ & $0.011$ \\
$\tau_{21}$ & $10^{-1}$ & $20.827$ & $0.776$ & $0.180$ & $\boldsymbol{0.432}$ & $0.179$ & $0.907$ & $0.075$ \\
$z_g$ & $10^{-1}$ & $3.930$ & $0.614$ & $0.184$ & $\boldsymbol{0.455}$ & $0.054$ & $0.717$ & $0.058$ \\
Jet $p_T$ [GeV] & $10^{-1}$ & $0.412$ & $\boldsymbol{0.331}$ & $0.047$ & $\boldsymbol{0.285}$ & $0.061$ & $\boldsymbol{0.333}$ & $0.040$ \\
Jet Rapidity & $10^{-2}$ & $1.811$ & $\boldsymbol{1.630}$ & $0.134$ & $1.798$ & $0.127$ & $\boldsymbol{1.729}$ & $0.074$ \\
Les Houches Angularity & $10^{-1}$ & $23.891$ & $0.392$ & $0.197$ & $\boldsymbol{0.201}$ & $0.086$ & $\boldsymbol{0.211}$ & $0.032$ \\
Angularity $\lambda_2$ & $10^{-2}$ & $170.491$ & $2.742$ & $2.460$ & $\boldsymbol{0.594}$ & $0.081$ & $1.807$ & $0.127$ \\
$\tau_2$ & $10^{-1}$ & $14.598$ & $\boldsymbol{0.386}$ & $0.128$ & $\boldsymbol{0.392}$ & $0.136$ & $0.765$ & $0.048$ \\
Soft-Drop Mass [GeV] & $10^{-1}$ & $20.016$ & $0.804$ & $0.377$ & $\boldsymbol{0.253}$ & $0.131$ & $0.622$ & $0.038$ \\
Photon $p_T$ Fraction & $10^{-1}$ & $2.191$ & $0.211$ & $0.041$ & $\boldsymbol{0.101}$ & $0.014$ & $0.297$ & $0.032$ \\
Charged $p_T$ Fraction & $10^{-1}$ & $1.762$ & $\boldsymbol{0.237}$ & $0.065$ & $\boldsymbol{0.236}$ & $0.025$ & $0.366$ & $0.071$ \\
$p_T$ Dispersion & $10^{-1}$ & $15.771$ & $0.704$ & $0.159$ & $\boldsymbol{0.351}$ & $0.060$ & $0.619$ & $0.079$ \\
\bottomrule
\end{tabular*}
\caption{Particle-level binned VLC divergence, $100D_{\mathrm{VLC}}$, to truth. Trained-method entries are means with sample standard deviations over four training seeds. Among the trained methods, the smallest means (within one standard deviation of each other) are shown in \textbf{boldface}. The scale factor multiplies all numerical entries in its row.}
\label{tab:vlc_truth}
\end{table*}
\endgroup
\end{figure*}

\begin{figure*}[tp]
\centering
\includegraphics[width=\textwidth]{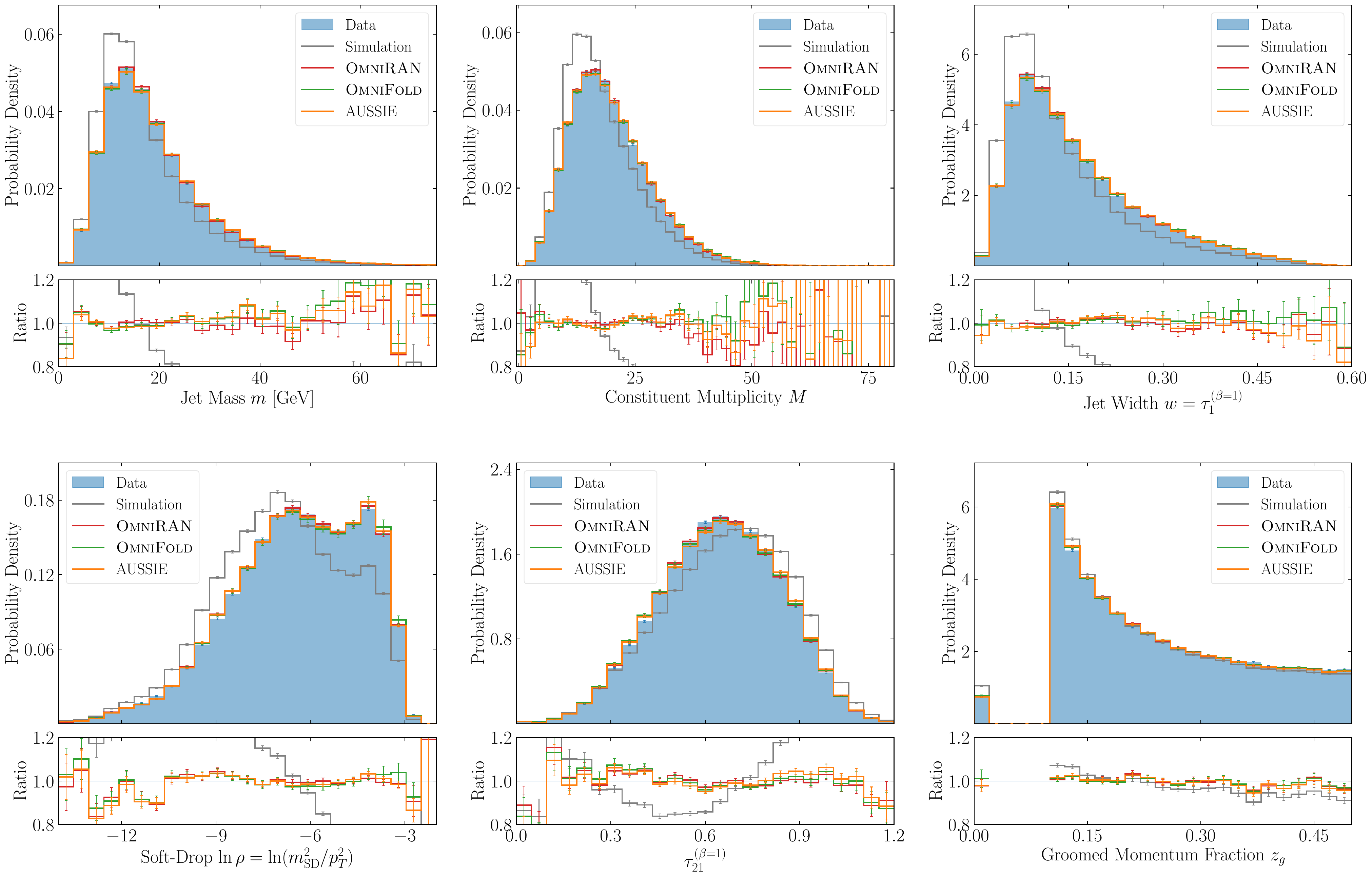}
\caption{Detector-level distributions for the six observables of the original \omnifold\ study: jet mass, multiplicity, width, $\ln\rho$, $\tau_{21}$, and $z_g$. Curves show the mean of four separately normalized predictions from \omniran, \omnifold, and \aussie. Error bars combine the sample standard deviation across seeds and finite Monte Carlo uncertainty. Simulation and Data have finite-sample errors. Lower panels show ratios to Data, including its statistical uncertainty.}
\label{fig:reco_core_1}

\par\vspace{12pt}
\begingroup
\makeatletter
\renewenvironment{table*}[1][]{\def\@captype{table}}{}
\makeatother
\begin{table*}[t]
\centering
\begin{tabular*}{\linewidth}{@{\extracolsep{\fill}}lcrr@{\extracolsep{0pt}\,$\pm$\,}r@{\extracolsep{\fill}\quad}r@{\extracolsep{0pt}\,$\pm$\,}r@{\extracolsep{\fill}\quad}r@{\extracolsep{0pt}\,$\pm$\,}r@{}}
\toprule
\textbf{Observable} & \textbf{Scale} & \textbf{Generation} & \multicolumn{2}{c}{\textbf{\textsc{OmniFold}}} & \multicolumn{2}{c}{\textbf{\textsc{OmniRAN}}} & \multicolumn{2}{c}{\textbf{AUSSIE}} \\
\midrule
Jet Mass [GeV] & $1$ & $1.146$ & $1.113$ & $0.130$ & $\boldsymbol{0.374}$ & $0.062$ & $1.086$ & $0.022$ \\
Multiplicity & $1$ & $2.519$ & $0.501$ & $0.111$ & $\boldsymbol{0.319}$ & $0.028$ & $0.439$ & $0.026$ \\
Jet Width & $10^{-3}$ & $26.951$ & $2.331$ & $1.605$ & $\boldsymbol{0.542}$ & $0.157$ & $1.024$ & $0.067$ \\
$\ln\rho$ & $10^{-1}$ & $6.162$ & $0.568$ & $0.296$ & $\boldsymbol{0.211}$ & $0.029$ & $0.471$ & $0.031$ \\
$\tau_{21}$ & $10^{-2}$ & $5.513$ & $0.603$ & $0.059$ & $\boldsymbol{0.471}$ & $0.073$ & $0.630$ & $0.031$ \\
$z_g$ & $10^{-3}$ & $13.126$ & $4.234$ & $0.905$ & $\boldsymbol{3.732}$ & $0.374$ & $5.070$ & $0.076$ \\
Jet $p_T$ [GeV] & $1$ & $2.512$ & $2.015$ & $0.444$ & $\boldsymbol{1.273}$ & $0.211$ & $1.918$ & $0.315$ \\
Jet Rapidity & $10^{-2}$ & $1.682$ & $\boldsymbol{1.493}$ & $0.083$ & $\boldsymbol{1.494}$ & $0.060$ & $1.602$ & $0.065$ \\
Les Houches Angularity & $10^{-3}$ & $38.281$ & $2.995$ & $1.716$ & $\boldsymbol{0.913}$ & $0.250$ & $1.484$ & $0.117$ \\
Angularity $\lambda_2$ & $10^{-3}$ & $12.231$ & $1.229$ & $1.007$ & $\boldsymbol{0.196}$ & $0.036$ & $0.457$ & $0.019$ \\
$\tau_2$ & $10^{-3}$ & $11.823$ & $\boldsymbol{1.013}$ & $0.190$ & $1.365$ & $0.195$ & $1.505$ & $0.068$ \\
Soft-Drop Mass [GeV] & $1$ & $2.790$ & $0.575$ & $0.226$ & $\boldsymbol{0.121}$ & $0.024$ & $0.484$ & $0.028$ \\
Photon $p_T$ Fraction & $10^{-2}$ & $0.954$ & $0.285$ & $0.028$ & $\boldsymbol{0.129}$ & $0.026$ & $0.365$ & $0.020$ \\
Charged $p_T$ Fraction & $10^{-2}$ & $0.944$ & $\boldsymbol{0.327}$ & $0.047$ & $\boldsymbol{0.299}$ & $0.036$ & $0.374$ & $0.043$ \\
$p_T$ Dispersion & $10^{-2}$ & $2.780$ & $0.276$ & $0.049$ & $\boldsymbol{0.183}$ & $0.038$ & $0.245$ & $0.016$ \\
\bottomrule
\end{tabular*}
\caption{Particle-level unbinned Wasserstein-1 distance, $W_1$, to truth. Trained-method entries are means with sample standard deviations over four training seeds. Among the trained methods, the smallest means (within one standard deviation of each other) are shown in \textbf{boldface}. The scale factor multiplies all numerical entries in its row. Distances have the units of each observable.}
\label{tab:w1_truth}
\end{table*}
\endgroup
\end{figure*}

\subsubsection{Results}

Figure~\ref{fig:truth_core_1} shows the unfolded particle-level
distributions of the six standard substructure observables, and
Fig.~\ref{fig:reco_core_1} shows the corresponding detector-level
predictions; the remaining observables are shown in
Appendix~\ref{app:plots}. With a single set of event weights, all three
methods substantially improve the agreement with Truth. The ratio panels
show that the methods resolve different features of the distributions, with
\omniran\ giving particularly good agreement for the jet mass, width, and
$\tau_{21}$.

Tables~\ref{tab:vlc_truth} and~\ref{tab:w1_truth} quantify the
particle-level closure for 15 observables, together with the unweighted
Generation. \omniran\ has the lowest mean VLC for 12 observables and the
lowest mean $W_1$ for 13. In pairwise comparisons, it improves on \omnifold\
for 13 observables under either metric, and on \aussie\ for 13 observables
in VLC and all 15 in $W_1$. Relative to Generation, \omniran\ reduces both
distances for every observable, with median improvements of 97.3\% in VLC
and 88.5\% in $W_1$. Its median improvements are 44.4\% and 36.8\%
relative to \omnifold, and 36.5\% and 33.6\% relative to \aussie. Each
percentage compares the distances for a single observable before the median
is taken.

The mass observables illustrate the size of these improvements. For the jet
mass, the Wasserstein distance is $0.374\pm0.062$ GeV for \omniran,
compared with $1.113\pm0.130$ GeV for \omnifold\ and $1.086\pm0.022$ GeV
for \aussie. For the Soft Drop mass, the corresponding distances are
$0.121\pm0.024$, $0.575\pm0.226$, and $0.484\pm0.028$ GeV. The improvement
also extends to angular observables: the $\lambda_2$ distance is
$(1.96\pm0.36)\times10^{-4}$ for \omniran, compared with
$(12.29\pm10.07)\times10^{-4}$ for \omnifold\ and
$(4.57\pm0.19)\times10^{-4}$ for \aussie.

The ordering is not uniform across observables. For $\ln\rho$, \aussie\
achieves the smallest VLC while \omniran\ has the smallest $W_1$,
reflecting the different features of the groomed-mass distribution that the
two measures emphasize. \omnifold\ gives the lowest mean distances for
$\tau_2$ and the jet rapidity. The rapidity distributions are already close
before unfolding, and the $W_1$ difference between \omnifold\ and \omniran\
is only about $10^{-5}$, below their seed-to-seed spread. Moreover, the
centered input representation removes the absolute rapidity, so any learned
rapidity correction must arise through correlations with the retained
features.

The detector-level results follow a similar pattern. \omniran\ has the
smallest mean VLC and $W_1$ for 11 of the 15 observables and improves on
Simulation for 14 VLC values and all 15 Wasserstein distances; the
exception is the detector-level rapidity, whose VLC is 0.65\% above that of
the unweighted prediction. Taken together, the particle- and detector-level
results show that constituent-based adversarial reweighting can recover a
wide range of jet properties, with residual differences that depend on
both the observable and unfolding method.

\subsubsection{Classifier Two-Sample Test}
\label{sec:jet_c2st}

The plots and distance measures shown in the previous section test the unfolding performance one observable at a time. A central motivation for full phase-space unfolding, however, is that the unfolded events can be used for observables that are not specified in advance, and agreement in any finite set of observables does not by itself guarantee that the full point cloud has been correctly reweighted. Therefore, the VLC and $W_1$
distances reported above do not constitute a goodness-of-fit test of the full
phase space. A classifier two-sample test~\cite{LopezPaz:2017c2st, Krause:2021ilc}, however, can be used to evaluate closure over the full constituent-level phase space. If two samples are drawn from the same distribution, no
classifier can separate independent events from them better than chance and
the resulting receiver operating characteristic (ROC) curve follows the diagonal, and
the area under the curve (AUC) is 0.5. An AUC above 0.5 shows
that the two distributions differ, and its size
characterizes how distinguishable they are. Because the classifier processes the
complete set of constituents, it can detect differences along directions that none of the 15 observables probes directly.

For each unfolding method, we train an independent \pfn\ to distinguish
Truth from (weighted) Generation carrying that method's event weights, using the
particle-level constituents of Eq.~\eqref{eq:jet-inputs} as inputs. A fourth
classifier compares Truth with unweighted Generation and provides a baseline separation before any unfolding. For each method, the weights of the four
unfolding runs are normalized to unit mean, averaged per-event, and held
fixed throughout the test. The test uses only events held out of the
unfolding training set. They are split into a 60\% train, 20\% validation, and 20\% test, with the same partition used
for all four classifiers. Each \pfn\ is trained with a binary cross entropy loss, using \adam\ with a learning rate of $10^{-3}$ and
batches of 500 events; we retain the epoch with the smallest validation
loss, allowing up to 100 epochs with a patience of ten. No hyperparameters are optimized.

\begin{figure}[tbp]
\centering
\includegraphics[width=\columnwidth]{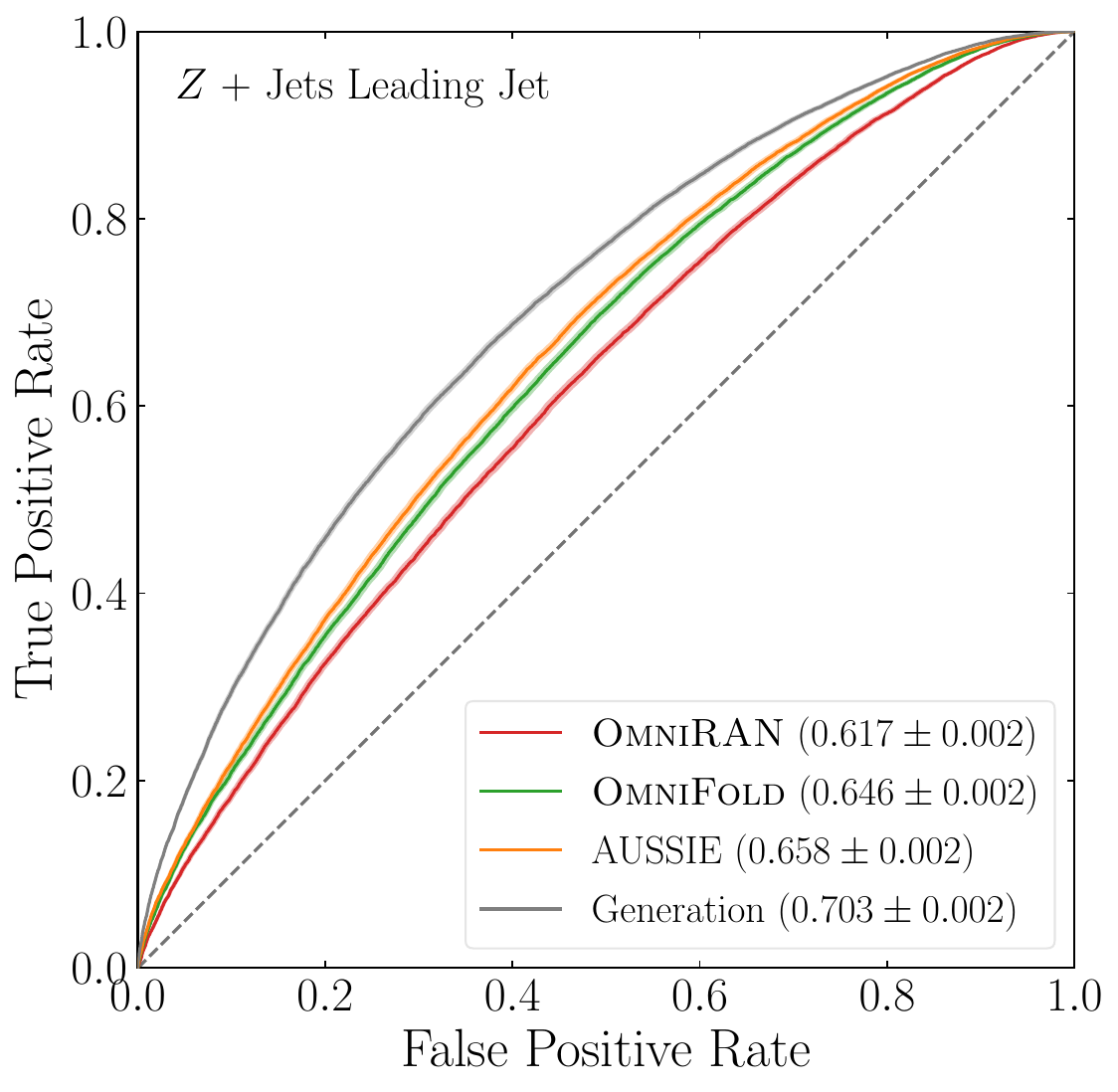}
\caption{Particle-level classifier two-sample tests for the $Z$+jets
benchmark. Each curve is the ROC curve of a \pfn\ trained to distinguish
Truth from Generation reweighted by one unfolding method. Unweighted Generation shows the baseline separation before unfolding. The dashed diagonal corresponds to chance
discrimination, as expected for identically distributed samples. Shaded
bands give a one standard deviation interval from 1000 bootstrap replicas of the
evaluation sample, and the legend gives the mean AUC and its bootstrap
standard deviation.}
\label{fig:jet_c2st}
\end{figure}

Fig.~\ref{fig:jet_c2st} shows the ROC curves i.e.~the true positive rate (the
fraction of Truth jets accepted at a given score threshold) against the false
positive rate (the fraction of Generation jets accepted at the same score threshold). We
estimate the statistical uncertainty with 1000 bootstrap replicas of the
evaluation sample, resampling Generation and Truth separately and using the
same event draws for all methods. 

Before unfolding, the classifier separates Truth from unweighted Generation
with an AUC of $0.703\pm0.002$. After reweighting, the AUC is
$0.617\pm0.002$ for \omniran, compared with $0.646\pm0.002$ for \omnifold\
and $0.658\pm0.002$ for \aussie. The \omniran\ reweighted jets are thus the most
difficult of the three to distinguish from Truth, consistent with its
smaller distances for most of the individual observables and suggesting
that its advantage is not confined to the observables we chose to examine.
All three AUCs nonetheless remain above 0.5 and the classifier still
identifies differences in the constituent distributions for each method,
in line with the residual discrepancies in Tables~\ref{tab:vlc_truth}
and~\ref{tab:w1_truth}. It is worth noting that these residual differences reflect the finite accuracy of each unfolding method rather than a failure mode since no practical unfolding closes exactly. In a measurement with real data, this bias is quantified by unfolding pseudodata with a known particle-level truth, such as an alternative generator or a simulation reweighted to match the data, and the remaining non-closure is assigned as an unfolding-method uncertainty~\cite{H1:2021wkz,H1:2023fzk,ATLAS:2024xxl,ATLAS:2026gtb}. \omniran's smaller residuals would therefore translate into a smaller method uncertainty. These residuals could be reduced further with more expressive backbones, such as the transformer architectures discussed in Sec.~\ref{sec:method}, or with larger training samples.

\subsection{Parton-Level Yukawa \texorpdfstring{$tHj$}{tHj} Benchmark}
\label{sec:yukawa}

Our second benchmark moves from the internal substructure of a jet to the hard
scattering of an event with several distinct objects. We unfold associated
single-top and Higgs production,
\begin{equation}
 pp\longrightarrow tHj\longrightarrow (bjj)(\gamma\gamma)j+\text{jets},
\end{equation}
to parton level. The hadronic top decay and additional radiation introduce
a combinatorial ambiguity, since reconstructed jets cannot in general be
assigned uniquely to the hard-scattering partons. The inverse problem
therefore involves not just detector effects but also includes information lost through parton showering, hadronization, decay, and radiation. We use the benchmark developed for the matrix element
method~\cite{Butter:2022vkj,Heimel:2023mvw} and subsequently studied
with \aussie~\cite{Ore:2026qgp}. Because reweighting retains the simulated
events themselves, the unfolded sample preserves their kinematic
constraints, including on-shell masses and correlations among the
hard-scattering momenta.

\begin{figure*}[tp]
\centering
\includegraphics[width=\textwidth]{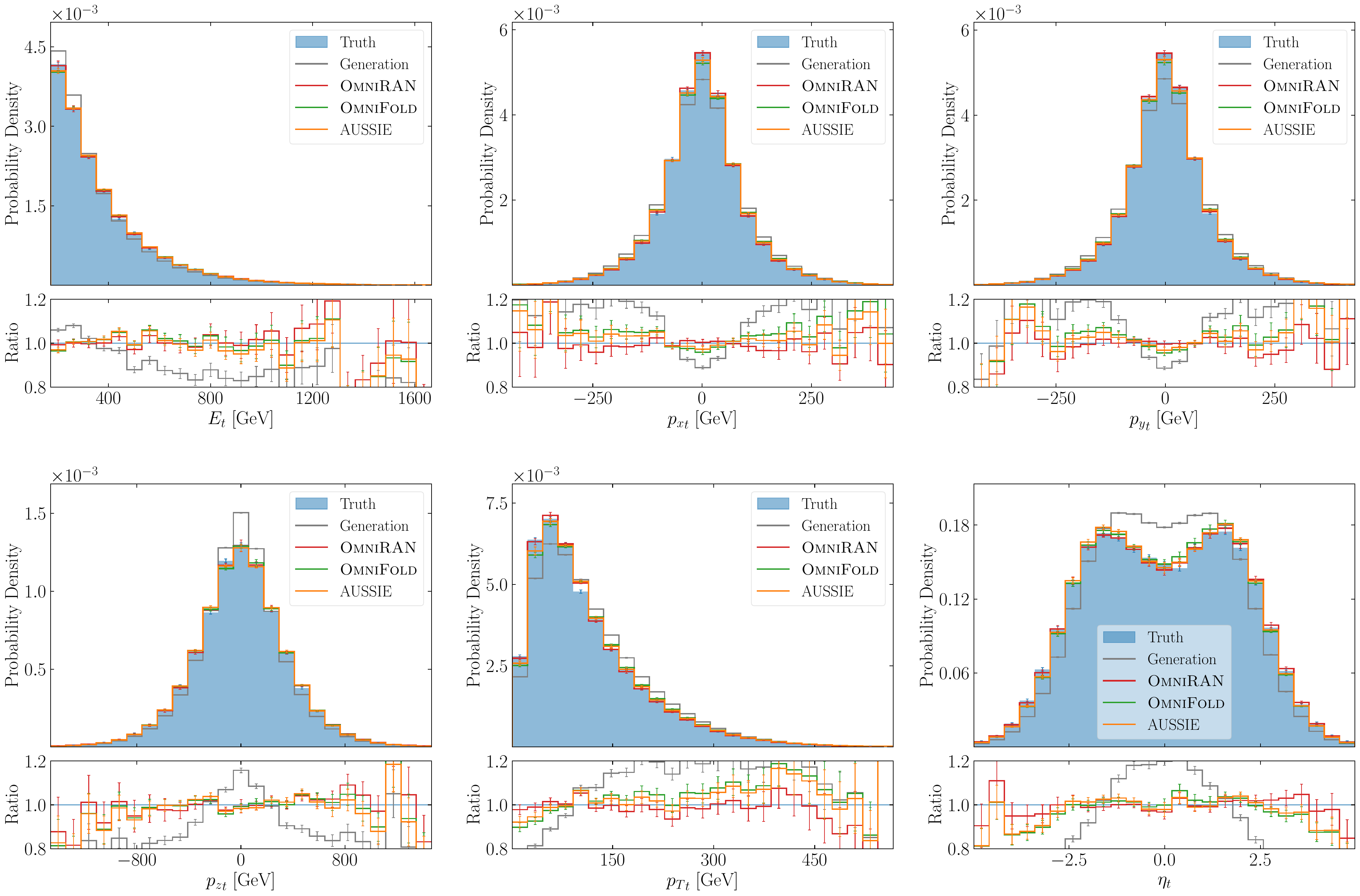}
\caption{Parton-level top-quark energy, Cartesian momentum components, transverse momentum, and pseudorapidity in $tHj$ production for \omniran, \omnifold, and \aussie. Curves show the mean of four separately normalized predictions. Error bars combine the sample standard deviation across runs and finite Monte Carlo uncertainty; Generation and Truth have finite-sample errors. Lower panels give ratios to Truth, including its statistical uncertainty.}
\label{fig:yukawa_parton_1}
\end{figure*}

\begin{figure*}[tp]
\centering
\includegraphics[width=\textwidth]{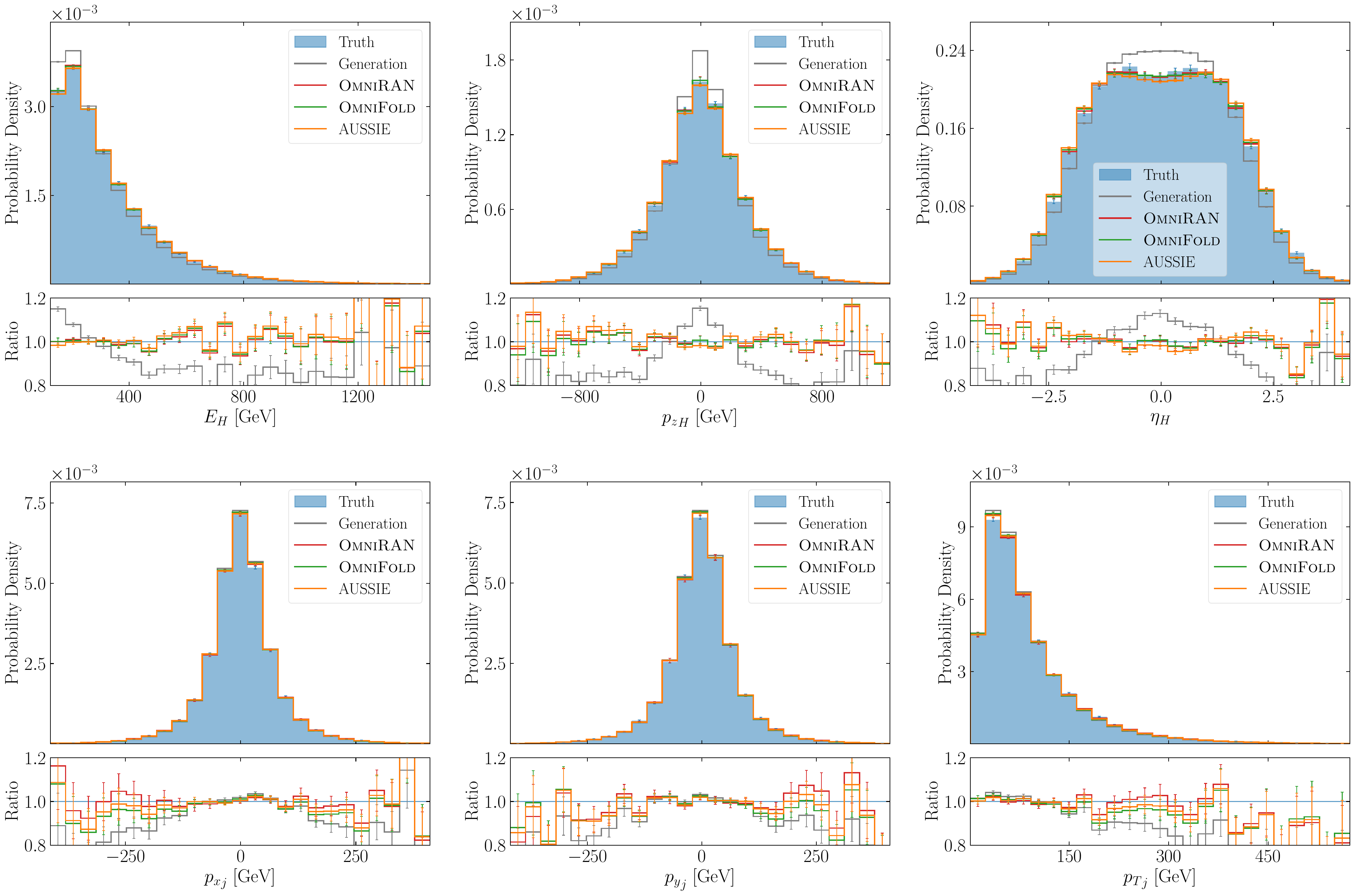}
\caption{Parton-level Higgs-boson energy, longitudinal momentum, and pseudorapidity, and jet transverse-momentum components and magnitude in $tHj$ production for \omniran, \omnifold, and \aussie. Curves and error bars follow the convention of Fig.~\ref{fig:yukawa_parton_1}.}
\label{fig:yukawa_parton_2}
\end{figure*}

\begin{figure*}[tp]
\centering
\includegraphics[width=\textwidth]{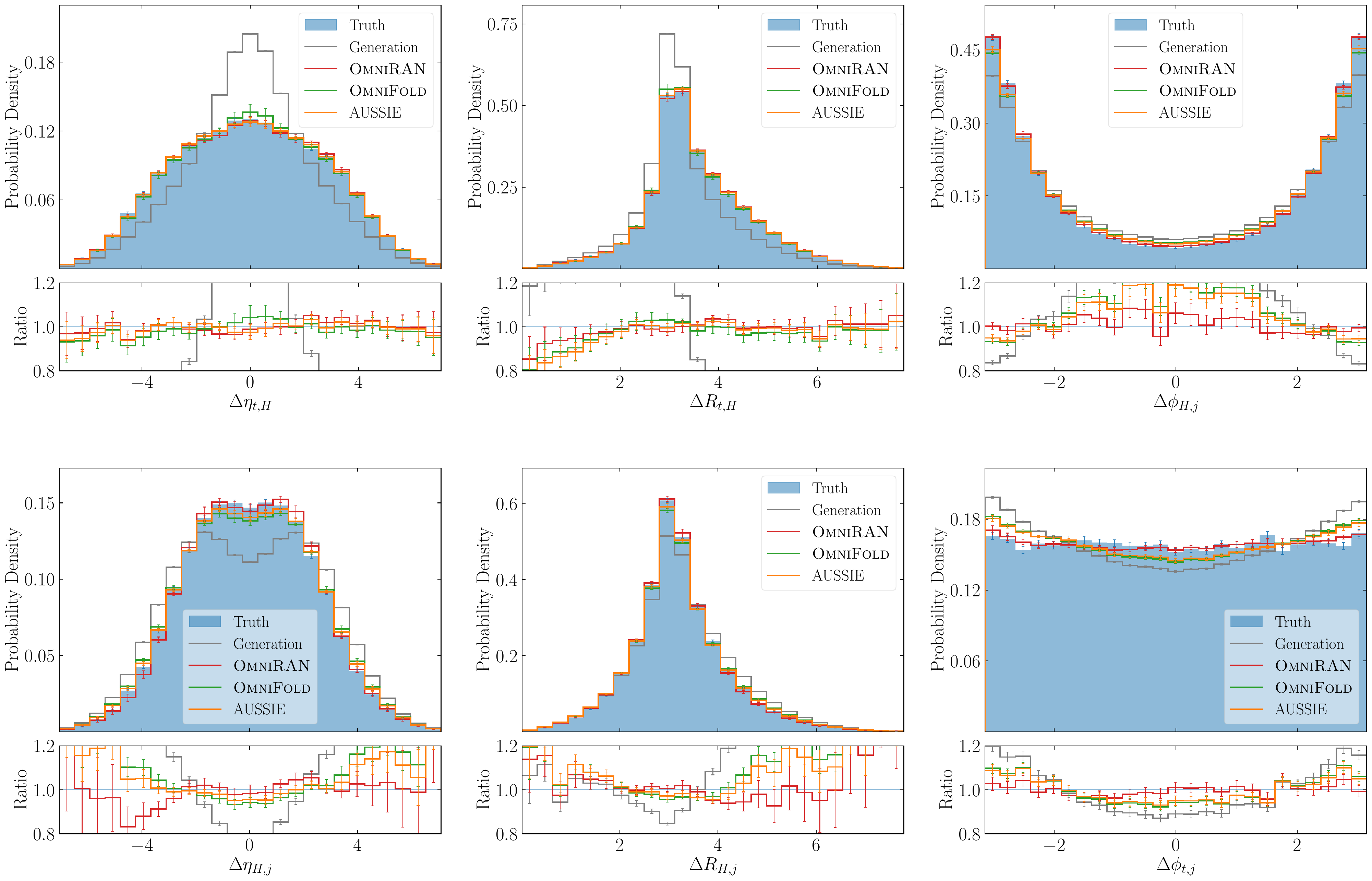}
\caption{Parton-level angular separations of the top quark, Higgs boson, and jet in $tHj$ production for \omniran, \omnifold, and \aussie. Curves and error bars follow the convention of Fig.~\ref{fig:yukawa_parton_1}.}
\label{fig:yukawa_parton_3}

\par\vspace{8pt}
\begingroup
\makeatletter
\renewenvironment{table*}[1][]{\def\@captype{table}}{}
\makeatother
\begin{table*}[t]
\centering
\begin{tabular*}{\linewidth}{@{\extracolsep{\fill}}lcrr@{\extracolsep{0pt}\,$\pm$\,}r@{\extracolsep{\fill}\quad}r@{\extracolsep{0pt}\,$\pm$\,}r@{\extracolsep{\fill}\quad}r@{\extracolsep{0pt}\,$\pm$\,}r@{}}
\toprule
\textbf{Observable} & \textbf{Scale} & \textbf{Generation} & \multicolumn{2}{c}{\textbf{\textsc{OmniFold}}} & \multicolumn{2}{c}{\textbf{\textsc{OmniRAN}}} & \multicolumn{2}{c}{\textbf{AUSSIE}} \\
\midrule
${E}_{t}$ [GeV] & $10^{-1}$ & $1.686$ & $0.282$ & $0.033$ & $\boldsymbol{0.195}$ & $0.022$ & $0.271$ & $0.062$ \\
${p_x}_{t}$ [GeV] & $10^{-1}$ & $2.679$ & $0.396$ & $0.129$ & $\boldsymbol{0.135}$ & $0.033$ & $0.221$ & $0.113$ \\
${p_y}_{t}$ [GeV] & $10^{-1}$ & $2.798$ & $0.467$ & $0.141$ & $\boldsymbol{0.164}$ & $0.022$ & $0.277$ & $0.111$ \\
${p_z}_{t}$ [GeV] & $10^{-1}$ & $3.079$ & $\boldsymbol{0.265}$ & $0.042$ & $\boldsymbol{0.285}$ & $0.096$ & $\boldsymbol{0.281}$ & $0.073$ \\
${p_T}_{t}$ [GeV] & $10^{-1}$ & $5.274$ & $0.843$ & $0.257$ & $\boldsymbol{0.258}$ & $0.069$ & $0.540$ & $0.216$ \\
${\eta}_{t}$ & $10^{-1}$ & $8.218$ & $0.490$ & $0.159$ & $\boldsymbol{0.222}$ & $0.089$ & $0.424$ & $0.060$ \\
${E}_{H}$ [GeV] & $10^{-2}$ & $26.998$ & $1.491$ & $0.187$ & $\boldsymbol{1.371}$ & $0.077$ & $1.483$ & $0.239$ \\
${p_z}_{H}$ [GeV] & $10^{-2}$ & $31.441$ & $1.808$ & $0.479$ & $\boldsymbol{1.546}$ & $0.073$ & $2.306$ & $0.454$ \\
${\eta}_{H}$ & $10^{-1}$ & $2.904$ & $0.299$ & $0.105$ & $\boldsymbol{0.246}$ & $0.029$ & $0.358$ & $0.037$ \\
${p_x}_{j}$ [GeV] & $10^{-1}$ & $0.549$ & $0.218$ & $0.062$ & $\boldsymbol{0.174}$ & $0.035$ & $\boldsymbol{0.163}$ & $0.043$ \\
${p_y}_{j}$ [GeV] & $10^{-1}$ & $0.524$ & $0.231$ & $0.044$ & $0.237$ & $0.079$ & $\boldsymbol{0.181}$ & $0.033$ \\
${p_T}_{j}$ [GeV] & $10^{-1}$ & $0.790$ & $0.273$ & $0.086$ & $\boldsymbol{0.201}$ & $0.045$ & $\boldsymbol{0.188}$ & $0.055$ \\
$\Delta\eta_{t,H}$ & $10^{-1}$ & $28.614$ & $0.415$ & $0.269$ & $0.276$ & $0.118$ & $\boldsymbol{0.175}$ & $0.101$ \\
$\Delta R_{t,H}$ & $10^{-1}$ & $24.452$ & $0.382$ & $0.158$ & $\boldsymbol{0.204}$ & $0.090$ & $\boldsymbol{0.204}$ & $0.047$ \\
$\Delta\phi_{H,j}$ & $10^{-1}$ & $6.837$ & $1.748$ & $0.254$ & $\boldsymbol{0.213}$ & $0.061$ & $1.231$ & $0.405$ \\
$\Delta\eta_{H,j}$ & $10^{-1}$ & $11.564$ & $1.357$ & $0.439$ & $\boldsymbol{0.905}$ & $0.392$ & $\boldsymbol{0.762}$ & $0.368$ \\
$\Delta R_{H,j}$ & $10^{-1}$ & $6.230$ & $1.061$ & $0.148$ & $\boldsymbol{0.561}$ & $0.201$ & $\boldsymbol{0.720}$ & $0.233$ \\
$\Delta\phi_{t,j}$ & $10^{-1}$ & $2.850$ & $0.916$ & $0.138$ & $\boldsymbol{0.192}$ & $0.033$ & $0.759$ & $0.202$ \\
$\Delta\eta_{t,j}$ & $10^{-1}$ & $14.941$ & $0.884$ & $0.534$ & $\boldsymbol{0.418}$ & $0.085$ & $0.531$ & $0.234$ \\
$\Delta R_{t,j}$ & $10^{-1}$ & $11.564$ & $0.555$ & $0.313$ & $\boldsymbol{0.280}$ & $0.089$ & $0.435$ & $0.085$ \\
$x_{2}$ & $10^{-1}$ & $1.591$ & $0.212$ & $0.025$ & $0.623$ & $0.325$ & $\boldsymbol{0.177}$ & $0.029$ \\
\bottomrule
\end{tabular*}
\caption{Parton-level binned VLC divergence, $100D_{\mathrm{VLC}}$, to truth for the $tHj$ observables shown. Trained-method entries are means with sample standard deviations over four runs. Among the trained methods, the smallest means (within one standard deviation of each other) are shown in \textbf{boldface}. The scale factor multiplies all numerical entries in its row.}
\label{tab:yukawa_vlc}
\end{table*}
\endgroup
\end{figure*}

\begin{figure*}[tp]
\centering
\includegraphics[width=\textwidth]{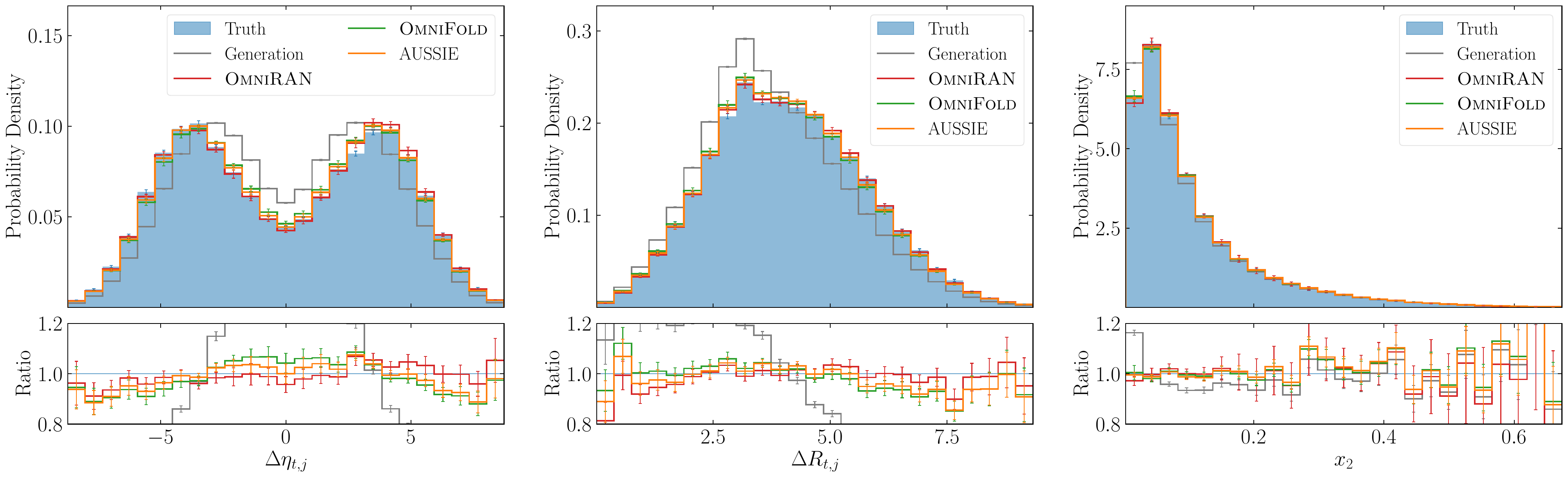}
\caption{Parton-level top--jet pseudorapidity and angular separation, and incoming momentum fraction $x_2$ in $tHj$ production for \omniran, \omnifold, and \aussie. Curves and error bars follow the convention of Fig.~\ref{fig:yukawa_parton_1}.}
\label{fig:yukawa_parton_4}

\par\vspace{12pt}
\begingroup
\makeatletter
\renewenvironment{table*}[1][]{\def\@captype{table}}{}
\makeatother
\begin{table*}[t]
\centering
\begin{tabular*}{\linewidth}{@{\extracolsep{\fill}}lcrr@{\extracolsep{0pt}\,$\pm$\,}r@{\extracolsep{\fill}\quad}r@{\extracolsep{0pt}\,$\pm$\,}r@{\extracolsep{\fill}\quad}r@{\extracolsep{0pt}\,$\pm$\,}r@{}}
\toprule
\textbf{Observable} & \textbf{Scale} & \textbf{Generation} & \multicolumn{2}{c}{\textbf{\textsc{OmniFold}}} & \multicolumn{2}{c}{\textbf{\textsc{OmniRAN}}} & \multicolumn{2}{c}{\textbf{AUSSIE}} \\
\midrule
${E}_{t}$ [GeV] & $1$ & $14.951$ & $\boldsymbol{3.054}$ & $0.158$ & $\boldsymbol{2.690}$ & $1.161$ & $\boldsymbol{2.880}$ & $0.467$ \\
${p_x}_{t}$ [GeV] & $1$ & $6.572$ & $2.405$ & $0.540$ & $\boldsymbol{1.213}$ & $0.475$ & $\boldsymbol{1.565}$ & $0.550$ \\
${p_y}_{t}$ [GeV] & $1$ & $6.516$ & $2.317$ & $0.677$ & $\boldsymbol{1.041}$ & $0.154$ & $1.526$ & $0.561$ \\
${p_z}_{t}$ [GeV] & $1$ & $24.213$ & $\boldsymbol{4.794}$ & $1.269$ & $6.270$ & $3.123$ & $\boldsymbol{4.559}$ & $1.175$ \\
${p_T}_{t}$ [GeV] & $1$ & $10.258$ & $3.600$ & $1.082$ & $\boldsymbol{1.051}$ & $0.524$ & $2.348$ & $0.930$ \\
${\eta}_{t}$ & $10^{-1}$ & $1.774$ & $\boldsymbol{0.365}$ & $0.151$ & $\boldsymbol{0.230}$ & $0.175$ & $\boldsymbol{0.258}$ & $0.084$ \\
${E}_{H}$ [GeV] & $1$ & $16.389$ & $1.466$ & $0.571$ & $\boldsymbol{1.062}$ & $0.272$ & $1.753$ & $0.927$ \\
${p_z}_{H}$ [GeV] & $1$ & $20.706$ & $3.567$ & $1.914$ & $\boldsymbol{2.749}$ & $0.725$ & $3.955$ & $0.620$ \\
${\eta}_{H}$ & $10^{-1}$ & $0.834$ & $\boldsymbol{0.188}$ & $0.102$ & $\boldsymbol{0.162}$ & $0.055$ & $\boldsymbol{0.202}$ & $0.015$ \\
${p_x}_{j}$ [GeV] & $1$ & $2.702$ & $1.476$ & $0.405$ & $\boldsymbol{1.045}$ & $0.285$ & $\boldsymbol{1.130}$ & $0.313$ \\
${p_y}_{j}$ [GeV] & $1$ & $2.474$ & $\boldsymbol{1.285}$ & $0.334$ & $\boldsymbol{1.087}$ & $0.466$ & $\boldsymbol{0.968}$ & $0.324$ \\
${p_T}_{j}$ [GeV] & $1$ & $3.918$ & $1.952$ & $0.636$ & $\boldsymbol{1.138}$ & $0.314$ & $\boldsymbol{1.451}$ & $0.481$ \\
$\Delta\eta_{t,H}$ & $10^{-1}$ & $4.928$ & $0.492$ & $0.227$ & $0.424$ & $0.228$ & $\boldsymbol{0.254}$ & $0.119$ \\
$\Delta R_{t,H}$ & $10^{-1}$ & $2.887$ & $0.268$ & $0.092$ & $\boldsymbol{0.179}$ & $0.103$ & $\boldsymbol{0.154}$ & $0.027$ \\
$\Delta\phi_{H,j}$ & $10^{-1}$ & $1.309$ & $0.640$ & $0.051$ & $\boldsymbol{0.270}$ & $0.086$ & $0.525$ & $0.095$ \\
$\Delta\eta_{H,j}$ & $10^{-1}$ & $2.955$ & $0.941$ & $0.212$ & $\boldsymbol{0.716}$ & $0.200$ & $\boldsymbol{0.639}$ & $0.263$ \\
$\Delta R_{H,j}$ & $10^{-1}$ & $1.195$ & $0.432$ & $0.050$ & $\boldsymbol{0.267}$ & $0.150$ & $\boldsymbol{0.332}$ & $0.066$ \\
$\Delta\phi_{t,j}$ & $10^{-1}$ & $0.936$ & $0.509$ & $0.044$ & $\boldsymbol{0.207}$ & $0.055$ & $0.458$ & $0.065$ \\
$\Delta\eta_{t,j}$ & $10^{-1}$ & $4.361$ & $\boldsymbol{1.040}$ & $0.408$ & $\boldsymbol{0.953}$ & $0.052$ & $\boldsymbol{0.785}$ & $0.292$ \\
$\Delta R_{t,j}$ & $10^{-1}$ & $3.255$ & $0.564$ & $0.260$ & $\boldsymbol{0.254}$ & $0.075$ & $0.433$ & $0.092$ \\
$x_{2}$ & $10^{-2}$ & $0.309$ & $\boldsymbol{0.100}$ & $0.043$ & $0.238$ & $0.105$ & $\boldsymbol{0.116}$ & $0.044$ \\
\bottomrule
\end{tabular*}
\caption{Parton-level unbinned Wasserstein-1 distance, $W_1$, to truth for the $tHj$ observables shown. Trained-method entries are means with sample standard deviations over four runs. Among the trained methods, the smallest means (within one standard deviation of each other) are shown in \textbf{boldface}. The scale factor multiplies all numerical entries in its row. Distances have the units of each observable.}
\label{tab:yukawa_w1}
\end{table*}
\endgroup
\end{figure*}

\subsubsection{Samples and Inputs}

Following Ref.~\cite{Butter:2022vkj}, we consider a CP-mixed top--Higgs
interaction parameterized by
\begin{equation}
 \mathcal{L}_{t\bar tH}
 =-\frac{y_t}{\sqrt{2}}
 \left(\cos\alpha\,\bar t t+
       \frac{2i}{3}\sin\alpha\,\bar t\gamma_5 t\right)H ,
 \label{eq:yukawa_lagrangian}
\end{equation}
where $\alpha$ controls the relative scalar and pseudoscalar couplings and
$\alpha=0$ corresponds to the Standard Model interaction. Generation combines
5381 sampled coupling angles spanning $(-\pi,\pi]$, with 1268 events at each
angle, while Truth is the sample at $\alpha=\pi/4$. The angle defines the two
samples but is not provided to the networks. The paired parton-level and
reconstructed events are produced with the
\textsc{MadGraph5} (v3.1.0)~\cite{Alwall:2014hca}, \pythia{} (v8.303), and \delphes\ (v3.4.2) simulation
chain of Ref.~\cite{Butter:2022vkj}, with reconstructed anti-$k_T$ jets of
radius $R=0.4$. The Generation and Truth samples contain 6,823,108 and
442,506 paired events, respectively, and are partitioned as described in
Sec.~\ref{sec:evaluation}; their test partitions contain 1,023,466 and
66,375 events.

At parton level, each event contains the four-momenta of the top quark, the
Higgs boson, and the associated light parton. At reconstruction level, we
retain two photons, one $b$ jet, and up to five light jets. This eight-object
representation follows the public \aussie\ reader~\cite{AussieCode}, with
additional slots in the supplied files discarded; it differs from the
ten-object representation described in Ref.~\cite{Ore:2026qgp}. Each object
is represented by $(E,p_x,p_y,p_z,c)$, where $c$ denotes its type, and
zero-energy slots are masked. The four-momenta are divided by
$450\,\mathrm{GeV}$ at parton level and $140\,\mathrm{GeV}$ at
reconstruction level, and the type code is divided by ten. The \pfn s
process these features directly, without an event rest-frame transformation
or auxiliary reference vectors.

The networks and training procedures are those of
Sec.~\ref{sec:training_details}, with five object features in place of the
four constituent features. Reconstructed-object observables replace the jet
observables in the joint SWD. For \aussie, the unfolder uses learning rates
of $10^{-3}$, with corresponding effective mixed-domain
batch sizes of 256, while its classifier settings are unchanged.

\subsubsection{Observables}

We evaluate 21 parton-level observables. The single-object observables are
$(E_t,p_{x_t},p_{y_t},p_{z_t},p_{T_t},\eta_t)$ for the top quark,
$(E_H,p_{z_H},\eta_H)$ for the Higgs boson, and $(p_{x_j},p_{y_j},p_{T_j})$
for the associated light parton. To probe the correlations among these
objects, we also examine $\Delta\eta_{t,H}$ and $\Delta R_{t,H}$;
$\Delta\phi$, $\Delta\eta$, and $\Delta R$ for the $H,j$ and $t,j$ pairs; and
the incoming momentum fraction
$x_2=(\sum_{a=t,H,j}E_a-\sum_{a=t,H,j}p_{z_a})/\sqrt{s}$, with
$\sqrt{s}=13\,\mathrm{TeV}$. Here $\eta$ is the pseudorapidity,
$\Delta\eta_{a,b}=\eta_a-\eta_b$, $\Delta\phi_{a,b}$ is the signed azimuthal
difference wrapped into $[-\pi,\pi)$, and
$\Delta R_{a,b}=\sqrt{(\Delta\eta_{a,b})^2+(\Delta\phi_{a,b})^2}$. The
distributions, uncertainties, and distances follow the protocol of
Sec.~\ref{sec:evaluation}.

\subsubsection{Results}

Figures~\ref{fig:yukawa_parton_1}--\ref{fig:yukawa_parton_4} show the
unfolded parton-level distributions, and Tables~\ref{tab:yukawa_vlc}
and~\ref{tab:yukawa_w1} give the corresponding distances. All three methods
improve on Generation for all 21 observables under both metrics. \omniran\
has the smallest mean VLC for 14 observables and the smallest mean $W_1$
for 14. \aussie\ ranks first for six and \omnifold\ for one under either
metric, although the observables on which they lead are not the same for
the two metrics. In pairwise comparisons, \omniran\ improves on \omnifold\
for 18 VLC values and 19 Wasserstein distances, and on \aussie\ for 14
observables under either metric.

The top-quark transverse momentum illustrates the improvement for a
single-object distribution. Its $W_1$ decreases from $10.258$ GeV for
Generation to $1.051\pm0.524$ GeV for \omniran, compared with
$3.600\pm1.082$ GeV for \omnifold\ and $2.348\pm0.930$ GeV for \aussie. The
corresponding values of $100D_{\mathrm{VLC}}$ are $0.02584\pm0.00693$,
$0.08434\pm0.02574$, and $0.05398\pm0.02161$, respectively. 

For
$\Delta\eta_{t,H}$, \aussie\ gives $W_1=0.0254\pm0.0119$, compared with
$0.0424\pm0.0228$ for \omniran\ and $0.0492\pm0.0227$ for \omnifold. For
$x_2$, \omnifold\ has the smallest mean $W_1$ and \aussie\ the smallest mean
VLC, while \omniran\ retains a larger residual discrepancy. Several of these
differences are comparable to the variation across trainings. Overall, the
learned weights correct both the kinematics of individual objects and the
correlations among them, while leaving some observable-dependent residuals.

\subsubsection{Classifier Two-Sample Test}
\label{sec:yukawa_c2st}
We repeat the classifier two-sample test of Sec.~\ref{sec:jet_c2st}. Here the classifier inputs are the four-momenta and identities of the top
quark, Higgs boson, and light parton, and each classifier compares the Truth
sample at fixed coupling angle with the mixture of coupling angles in
Generation, using either unit weights (for unweighted Generation) or the weights assigned by the three
unfolding methods. Training and evaluation otherwise follow Sec.~\ref{sec:jet_c2st}. It is worth noting that, compared with the jet constituents of the previous benchmark, the input space is low-dimensional and contains a fixed number of objects. Each event is described by only three four-momenta, further constrained by the on-shell top-quark and Higgs-boson masses, so the classifier has few independent features in which a residual difference can appear, in contrast to the multiplicity, shape, substructure, and other correlations within a jet. Moreover, Generation already spans the full range of coupling angles, including the one that defines Truth, so even before unfolding the two samples differ only by a smooth reweighting of order unity, as the direct weights in Fig.~\ref{fig:yukawa_direct_weights} confirm. Finally, the Truth test partition contains only 66,375 events, which limits the statistical power with which small differences can be resolved.

\begin{figure}[tbp]
\centering
\includegraphics[width=\columnwidth]{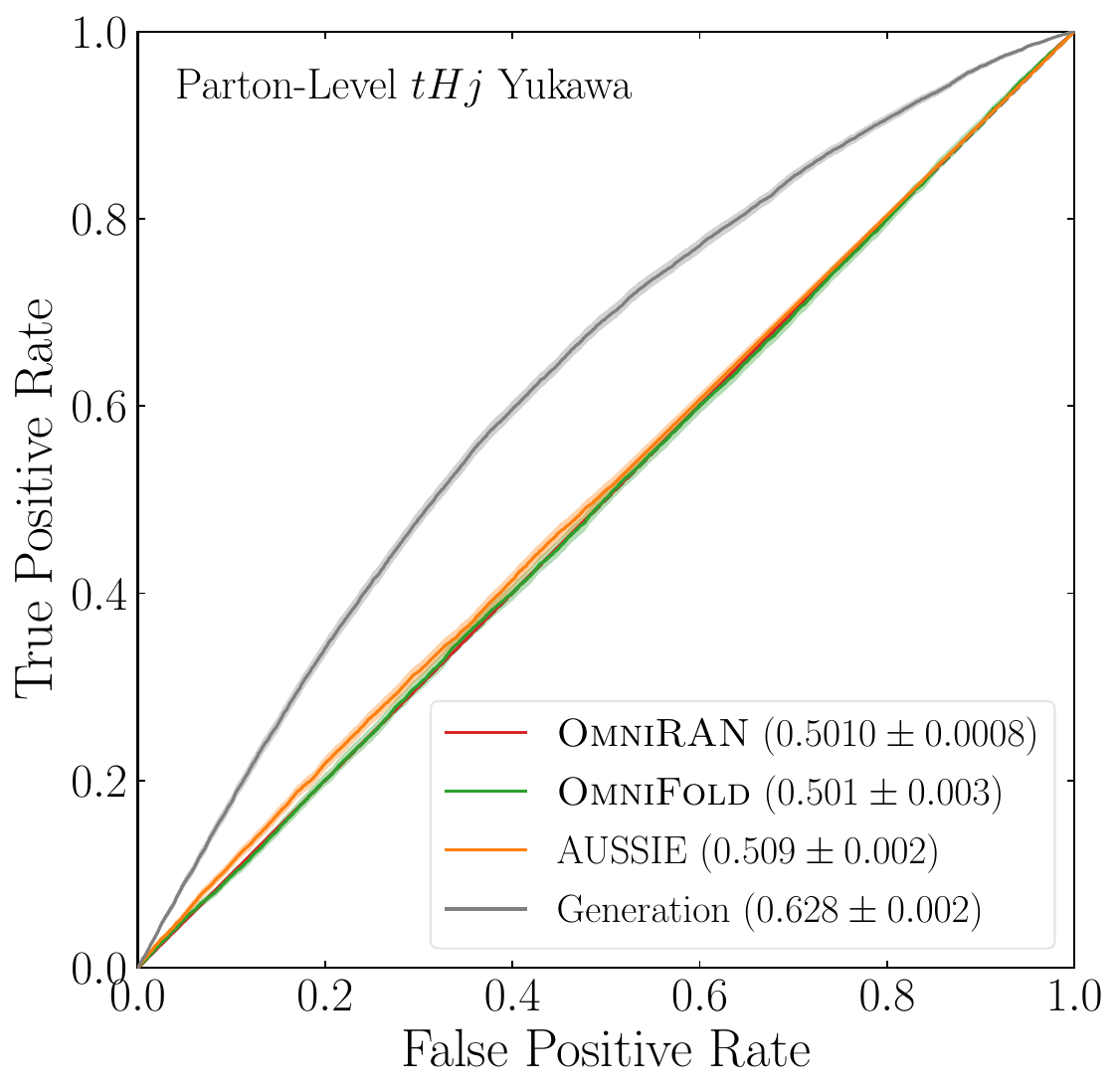}
\caption{Parton-level classifier two-sample tests for the $tHj$ Yukawa
benchmark, with the four-momenta and identities of the top quark, Higgs
boson, and light parton as classifier inputs and Truth as the positive
class. The reweighted and unweighted Generation samples, ROC construction,
error bands, and AUC uncertainties follow
Fig.~\ref{fig:jet_c2st}.}
\label{fig:yukawa_c2st}
\end{figure}

Figure~\ref{fig:yukawa_c2st} shows the parton-level ROC curves. Before
unfolding, the classifier separates the two samples with an AUC of $0.628 \pm 0.002$. After reweighting, the curves for \omniran\ and
\omnifold\ lie on the diagonal within their uncertainties, with AUCs of
$0.5010\pm0.0008$ and $0.501\pm0.003$, respectively. For \aussie, the
classifier retains a small but resolved separation, with an AUC of
$0.509\pm0.002$. By this measure, the \omniran\ and \omnifold\ weights
reproduce the joint distribution of the three hard-scattering objects to
within the sensitivity of the test. The
distances in Tables~\ref{tab:yukawa_vlc} and~\ref{tab:yukawa_w1} still
resolve differences in individual observables, such as the larger residual
discrepancy of \omniran\ in $x_2$, even where the classifier has little
power to distinguish the samples for the aforementioned reasons. So the two-sample test and the per-observable distances provide
complementary checks of closure.

\subsection{Complementarity}
\label{sec:complementarity}

The preceding sections compare each unfolded distribution with Truth.
However, because the inverse problem is ill-posed, methods with similar closure can
nevertheless assign different weights to the same events. Therefore, it is of interest to
compare the event weights directly. In particular, if the deviations of two methods from
the ideal weights are weakly correlated, the methods are complementary, and
a combination of them can improve on either one.

To obtain this ideal reference, we reweight Generation directly to Truth as follows. A \pfn\ is trained to distinguish the two samples using
their particle- or parton-level inputs, with equal total weight for the two
classes. If $f(z)$ is the predicted probability that an event belongs to
Truth, the classifier probabilities estimate the likelihood ratio on the support of
Generation~\cite{Cranmer:2015bka,Sugiyama_2012},
\begin{equation}
 \frac{f(z)}{1-f(z)} \simeq \frac{p(z)}{q(z)} .
 \label{eq:direct_truth_ratio}
\end{equation}
We train four such classifiers with the prescription taken from Sec.~\ref{sec:jet_c2st},
using the training, validation, and test partitions of
Sec.~\ref{sec:evaluation}. On the held-out Generation events, the outputs of
each classifier are normalized to unit mean and averaged event by event to give
$w_{\mathrm{PFN}}(z)$. The weights $w_m(z)$ of each unfolding method $m$ are
normalized and averaged in the same way.

\begin{figure*}[tbp]
\centering
\includegraphics[width=\textwidth]{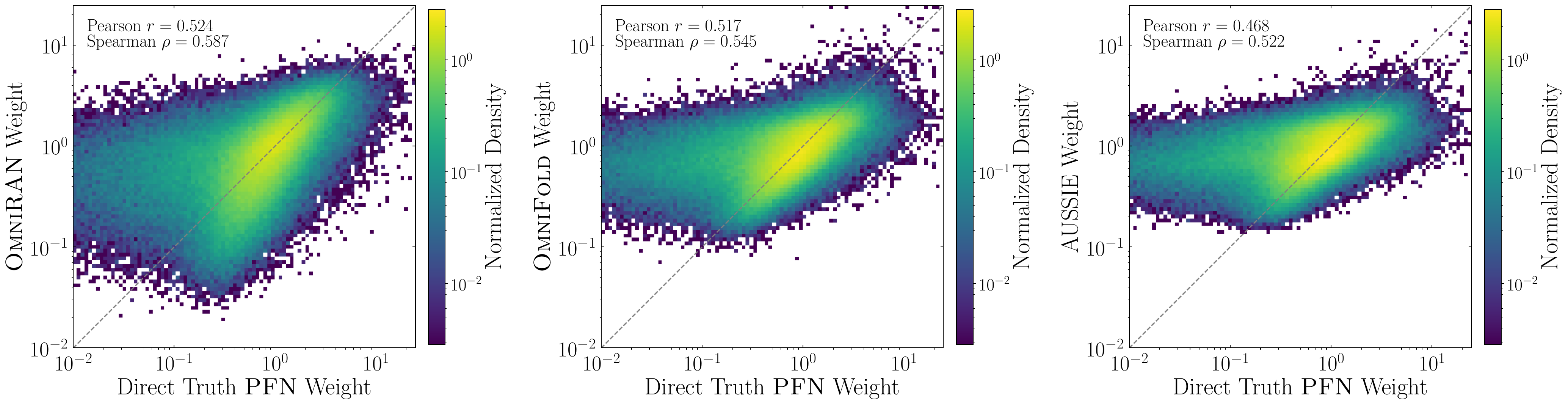}
\caption{Correlation plots showing event-by-event comparisons of particle-level weights for the
$Z$+jets benchmark on held-out Generation jets. Each panel compares the
weight assigned by one unfolding method (vertical axis) with the weight
from the direct \pfn\ reweighting of Generation to Truth (horizontal axis). The $z$-axis gives
the normalized density of Generation jets per unit area, and the dashed diagonal marks equal weights. The Pearson
coefficient $r$ is computed from the weights themselves and the Spearman
coefficient $\rho$ from their ranks, both over the full test sample.}
\label{fig:jet_direct_weights}
\end{figure*}

\begin{figure*}[tbp]
\centering
\includegraphics[width=\textwidth]{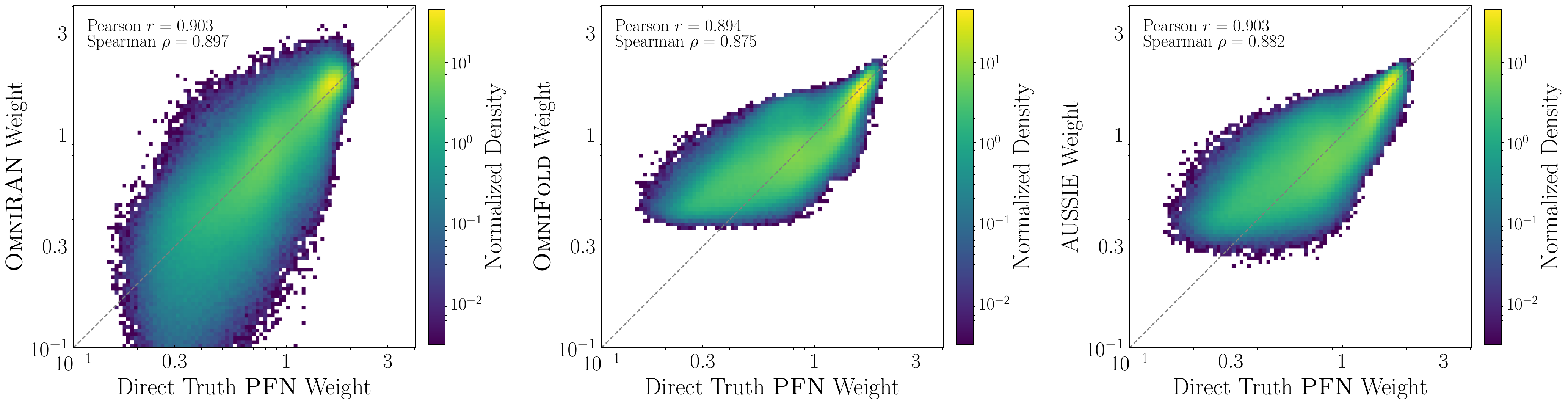}
\caption{Event-by-event comparison of parton-level weights for the $tHj$
Yukawa benchmark with the direct \pfn\ weights. The quantities shown follow
Fig.~\ref{fig:jet_direct_weights}.}
\label{fig:yukawa_direct_weights}
\end{figure*}

Figures~\ref{fig:jet_direct_weights} and~\ref{fig:yukawa_direct_weights}
compare $w_m$ with $w_{\mathrm{PFN}}$ event by event. For $Z$+jets, the
Pearson coefficients lie between 0.47 and 0.52 and the Spearman coefficients
between 0.52 and 0.59. For $tHj$, they lie between 0.89 and 0.90 and between
0.88 and 0.90, respectively. The lower values for $Z$+jets are consistent
with the classifier two-sample tests, which separate the unfolded jets from
Truth but are close to chance for $tHj$. \omniran\ has the largest Spearman
coefficient in both benchmarks. Where the direct fit assigns small weights,
the \omnifold\ and \aussie\ weights level off at about 0.1--0.2 for $Z$+jets
and 0.3--0.4 for $tHj$, whereas the \omniran\ weights continue to smaller
values.

These correlations show that the methods agree on which events require large
corrections, but not whether they make the same errors. Therefore, we compare errors across the full dynamic range of the
weights using the logarithmic residual, defined as
\begin{equation}
 \delta_m(z)=\log_2\!\left[\frac{w_m(z)}{w_{\mathrm{PFN}}(z)}\right],
 \label{eq:weight_log_residual}
\end{equation}
for which an excess (deficit) of a factor of two corresponds to $+1$
($-1$), and agreement gives $0$. Events in the upper-left and lower-right quadrants of a pairwise
comparison are those for which the two methods bracket the reference.

\begin{figure*}[tbp]
\centering
\includegraphics[width=\textwidth]{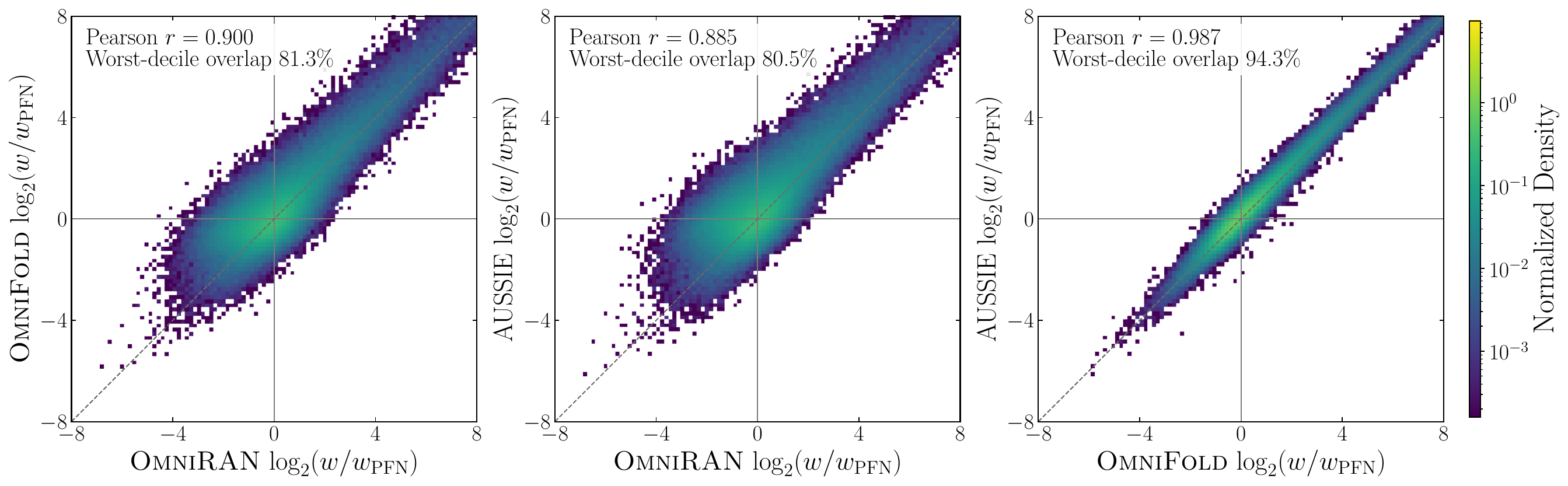}
\caption{Pairwise comparison of the logarithmic weight residuals $\delta_m$
of Eq.~\eqref{eq:weight_log_residual} for the $Z$+jets benchmark, evaluated
on the same Generation jets. The solid horizontal and vertical lines mark
agreement with the direct \pfn\ fit on each axis, and the dashed diagonal
marks equal residuals; events in the upper-left and lower-right quadrants
are those for which the two methods bracket the direct fit. The Pearson
coefficient is computed from the residuals. The worst-decile overlap is the
fraction of one method's 10\% largest absolute residuals that also lie among
the other method's 10\% largest.}
\label{fig:jet_weight_residuals}
\end{figure*}

\begin{figure*}[tbp]
\centering
\includegraphics[width=\textwidth]{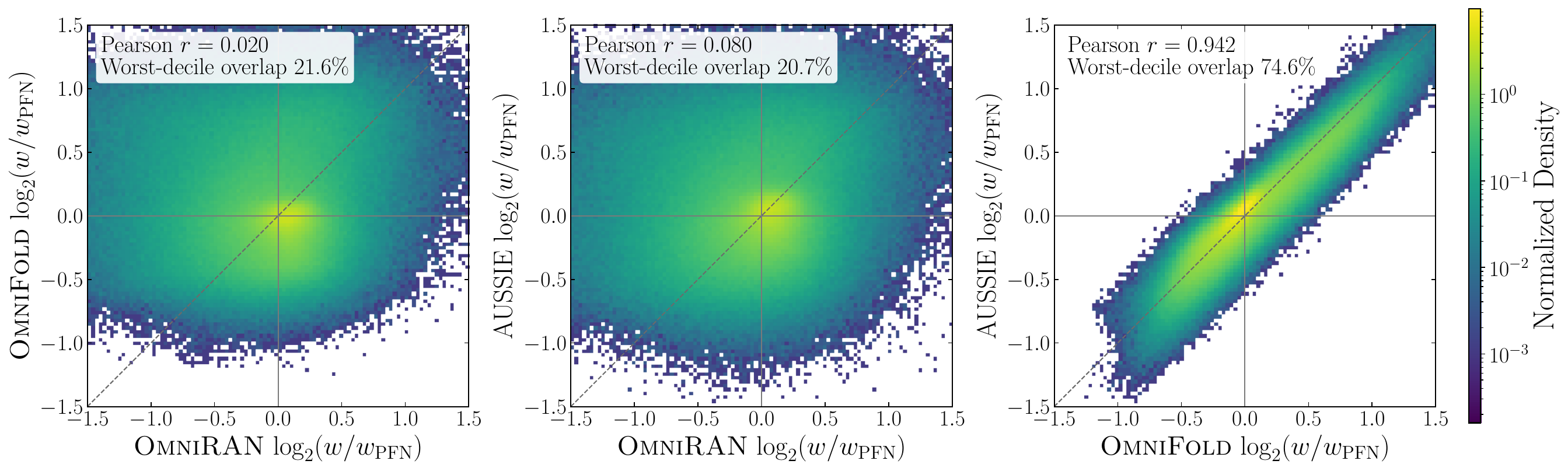}
\caption{Pairwise comparison of the parton-level weight residuals for the
$tHj$ Yukawa benchmark. Reference lines, correlation coefficients, and
worst-decile overlaps follow Fig.~\ref{fig:jet_weight_residuals}; note the
narrower range of residuals.}
\label{fig:yukawa_weight_residuals}
\end{figure*}

For the $Z$+jets experiment (Fig.~\ref{fig:jet_weight_residuals}), the residuals of all
three pairs are fairly strongly correlated. The Pearson coefficient is 0.900 for
\omniran\ and \omnifold, 0.885 for \omniran\ and \aussie, and 0.987 for
\omnifold\ and \aussie. Of the jets in the worst decile for \omnifold, 94\%
are also in the worst decile for \aussie; the corresponding overlap is about
81\% for either pair involving \omniran. The three methods thus largely
share their errors. This is expected if much of the residual lies along
directions to which the detector is insensitive since no unfolding method can
correct Generation along these directions, whereas the direct fit, trained
on Truth, can.

For $tHj$ (Fig.~\ref{fig:yukawa_weight_residuals}), the \omniran\ residuals
are nearly uncorrelated with those of the other methods, with Pearson
coefficients of 0.02 with \omnifold\ and 0.08 with \aussie. The \omnifold\
and \aussie\ residuals, in contrast, remain strongly correlated, with a
coefficient of 0.94 and a worst-decile overlap of 75\%, consistent with both
methods deriving their weights from a classifier estimate of the
detector-level density ratio. The largest \omniran\ residuals are not
entirely independent of the others with approximately 21\% of them coinciding with those
of each of the other methods, roughly twice the 10\% expected for
independent rankings.

These results indicate that \omniran\ provides information complementary to
\omnifold\ and \aussie, most clearly for $tHj$. It is possible to combine this information since any convex combination
$w(z)=\sum_m a_m w_m(z)$, with $a_m\geq0$ and $\sum_m a_m=1$, is a positive,
normalized reweighting of Generation. In a real measurement, these coefficients could be chosen, for example by fitting the corresponding reweighted
Simulation with detector-level Data. We leave the development of
such a procedure to future work.

\subsection{Computational Performance}
\label{sec:timing}

\begin{figure*}[tbp]
\centering
\includegraphics[width=\textwidth]{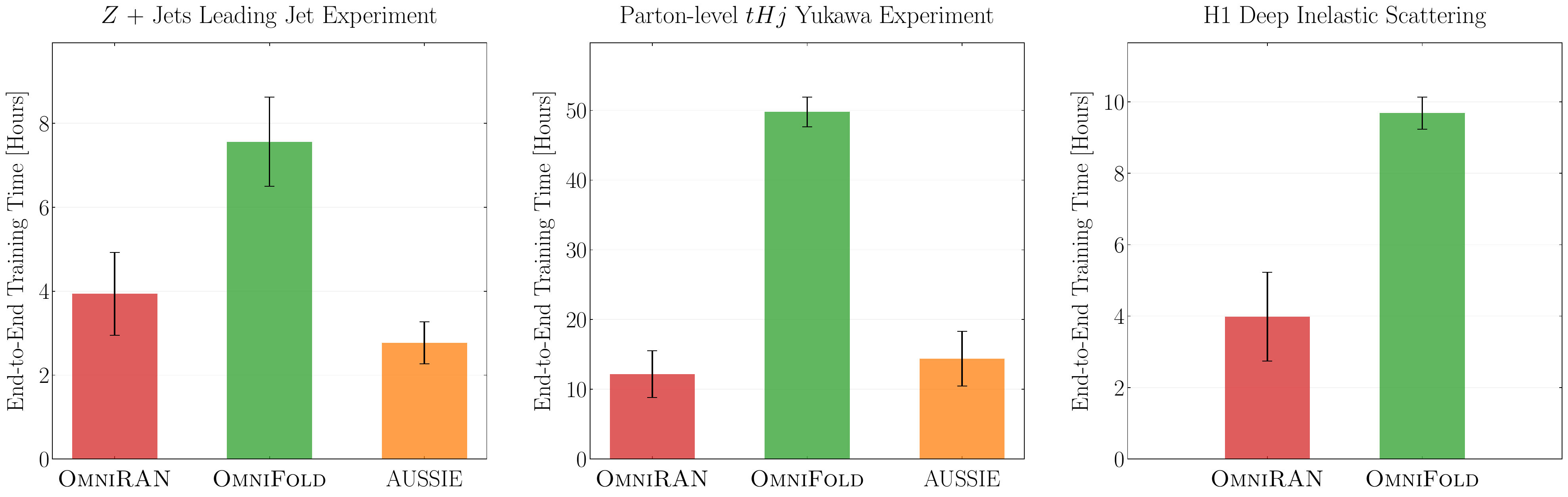}
\caption{End-to-end training wall times for $Z$+jets (left), Yukawa
(center), and H1 (right), including I/O, validation, checkpoint handling,
and weight export. Bars show the mean over all four seeds and error
bars show their sample standard deviation. Each benchmark uses a single
\textsc{Nvidia} A100 GPU.}
\label{fig:timing}
\end{figure*}

Table~\ref{tab:timing} and Fig.~\ref{fig:timing} compare the end-to-end
training wall times for the $Z$+jets, $tHj$, and H1 benchmarks, the last of
which is described in Appendix~\ref{app:h1}. All runs use one
\textsc{Nvidia} A100 GPU and 32 AMD EPYC 7713 (Milan) CPU cores. The times cover the
complete training jobs: data loading and I/O, initialization, optimization,
validation, checkpoint reading and writing, checkpoint selection, final
weight export, and any checks or evaluation performed within the jobs; and therefore represent the end-to-end costs of obtaining the reported predictions
with the chosen training recipes and stopping criteria.

Averaged over the four independent trainings, \omniran\ requires 3.94,
12.17, and 3.98 h for $Z$+jets, $tHj$, and H1, respectively, compared with
7.56, 49.78, and 9.68 h for \omnifold. \omniran\ thus uses approximately
52\%, 24\%, and 41\% of the corresponding \omnifold\ time. \aussie\
requires 2.77 h for $Z$+jets and 14.39 h for $tHj$; its H1 runs are
excluded for the reason provided in Appendix~\ref{app:h1}.

\begin{table*}[t]
\centering
\begin{tabular*}{\linewidth}{@{\extracolsep{\fill}}lr@{\extracolsep{0pt}\,$\pm$\,}r@{\extracolsep{\fill}\quad}r@{\extracolsep{0pt}\,$\pm$\,}r@{\extracolsep{\fill}\quad}r@{\extracolsep{0pt}\,$\pm$\,}r@{}}
\toprule
\textbf{Experiment} & \multicolumn{2}{c}{\textbf{\textsc{OmniRAN}}} & \multicolumn{2}{c}{\textbf{\textsc{OmniFold}}} & \multicolumn{2}{c}{\textbf{AUSSIE}} \\
\midrule
$Z$+Jets & $3.94$ & $0.99$ & $7.56$ & $1.06$ & $2.77$ & $0.50$ \\
Yukawa & $12.17$ & $3.38$ & $49.78$ & $2.11$ & $14.39$ & $3.94$ \\
H1 & $3.98$ & $1.24$ & $9.68$ & $0.45$ & \multicolumn{2}{c}{---} \\
\bottomrule
\end{tabular*}
\caption{End-to-end training wall times in hours on one \textsc{Nvidia} A100 GPU, including I/O, validation, checkpoint handling, and final weight export. Values are means with sample standard deviations over all four independent trainings.}
\label{tab:timing}
\end{table*}

\section{Conclusions and Outlook}
\label{sec:conclusions}

We have introduced \omniran, an extension of reweighting adversarial
networks (RANs) to full phase-space unfolding. PFNs parameterize
both the particle-level weight function and the detector-level
discriminator, and a non-saturating adversarial objective connects the two
through the pairing of simulated events. Differentiable normalization of
the event weights, parameter averaging, and checkpoint selection with a
detector-level SWD together provide a stable training
procedure that can be applied to variable-length sets of particles. As in
\ran, a single adversarial training replaces the outer sequence of
iterations required by \omnifold, and the resulting event weights can be
used to construct any observable defined on the simulated events, including
observables chosen after the unfolding.

Using a common \pfn\ backbone for \omniran, \omnifold, and \aussie, we find
that \omniran\ gives the most accurate unfolding for most of the observables
in the two main benchmarks. In the $Z$+jets benchmark, a single learned
weight function improves the particle-level agreement with Truth for all 15
jet observables, and \omniran\ has the smallest mean distance for 12
observables in VLC and 13 in $W_1$. The improvement is particularly
pronounced for the jet mass, groomed mass, and angularity $\lambda_2$.
Because these observables probe different aspects of the radiation pattern,
their simultaneous improvement indicates that the learned weights constrain
more than a single projection of the phase space. In the $tHj$ benchmark,
which unfolds reconstructed objects to hard-scattering momenta in the
presence of decays, radiation, and combinatorial ambiguity, all three
methods improve on Generation for the 21 observables shown, and \omniran\
has the smallest mean distance for 14 under either metric. In the full-event
\textsc{H1} study, \omniran\ gives the closest
agreement under both metrics for the longitudinal momentum, energy, scalar
transverse momentum, and mean pseudorapidity of the hadronic final state (HFS),
whereas \omnifold\ does so for its transverse-momentum components, angular
widths, charged multiplicity, and leading-hadron transverse momentum.
Across the three benchmarks, \omniran\ requires roughly one quarter to one
half of the training time of \omnifold.

These comparisons also show that closure is not captured by a single figure
of merit. The best method can depend on the observable and on the measure
of agreement. With $\ln\rho$, for example, \aussie\ gives the smallest VLC
divergence, whereas \omniran\ gives the smallest $W_1$. Because VLC compares
the probability in fixed bins while $W_1$ measures how far probability must
be transported along the observable, reporting both, together with their
variation across trainings, characterizes closure more completely than
either alone. Classifier two-sample tests on the full particle-level inputs are also consistent
with the per-observable comparisons. In the $Z$+jets benchmark, the \omniran\
jets are the most difficult to distinguish from Truth, with an AUC of 0.617
compared with 0.646 for \omnifold\ and 0.658 for \aussie, although all three
remain distinguishable. For $tHj$, the \omniran\ and \omnifold\ events cannot
be distinguished from Truth within the sensitivity of the test.

A correlation study
of the event weights with a direct reweighting of Generation to Truth shows
that the three methods largely share their errors for $Z$+jets, as expected
if much of the residual lies along directions to which the detector is
insensitive. For $tHj$, in contrast, the errors of \omniran\ are nearly
uncorrelated with those of \omnifold\ and \aussie, which remain strongly
correlated with each other. Adversarial reweighting can therefore provide
information complementary to classifier-based methods, and convex
combinations of their weights, with coefficients chosen by comparison with
detector-level Data, offer an interesting way to exploit it.

Training stability remains the central practical consideration for
adversarial reweighting. The fit couples two evolving networks, and an
improvement of the discriminator can change the direction of subsequent
weight updates, so the adversarial losses alone are an ambiguous measure of
unfolding quality. In \omniran, parameter averaging reduces the sensitivity to
individual updates. We quantify any residual sensitivity with variation across trainings using different seeds. We find that it is comparable to or less than the other baselines for the $Z$+jets and $tHj$ experiments but is noticeably higher than \textsc{OmniFold} for several
observables in the full-event \textsc{H1} study, which therefore provides a
useful testing ground for further improvements to the optimization.

The input representation places another limit on the unfolding. In the $Z$+jets benchmark, the networks process all constituents of the selected jet, but centering removes its absolute rapidity and azimuth; the near equality of the rapidity predictions is consistent with this limited direct sensitivity. Including global event information alongside the constituents would be a natural extension, particularly when that information controls the detector response. More fundamentally, as for any reweighting method, the performance ceiling of \omniran\ is set by the support of the simulated sample and the information preserved by the detector. Agreement at detector level cannot determine a unique particle-level distribution along directions to which the detector is insensitive, and differences between event generators can alter the effective response when relevant information is absent from the inputs. Tests with response variations and known particle-level reweightings would help separate these effects from limitations of the fit.

Applying \omniran\ to measured data involves the same procedure as any unfolding method, i.e.~uncertainties in the detector response, backgrounds, acceptance effects, and possible physics absent from the simulation. The procedures established for other reweighting-based approaches such as \omnifold\ and \ibu\ apply to \omniran{} and as such, it is ready to be used in an analysis. The studies outlined below, however, would streamline its use and provide further validation.

First, the detector response is only approximately known. Rather than repeating the unfolding for every systematic variation, response uncertainties can be represented by nuisance parameters and profiled together with the unfolded distribution, as in unbinned profiled unfolding~\cite{Chan:2023tbf} and Profile \omnifold~\cite{Zhu:2024drd,Zhu:2025uyn}. Profile RAN~\cite{ProfileRAN2026} has shown that such profiling can be incorporated into adversarial reweighting without an EM loop, by correcting the weights of paired simulated events with a nuisance-dependent response-kernel ratio. Combining this correction with the particle-set networks of \omniran\ would enable profiled full phase-space unfolding, although the correction must then be learned over high-dimensional detector- and particle-level inputs. A complete uncertainty treatment will also require statistical variations, for example through bootstrap resampling~\cite{Canelli:2025ybb}, since the four-run spread reported here measures only the training variation on a common event sample.

Second, measured data contain backgrounds. For \omnifold, backgrounds have been handled by subtracting them statistically from the data, either with neural positive reweighting~\cite{Andreassen:2021zzk,Nachman:2020fff} or with another unbinned procedure~\cite{ATLAS:2026gtb}, or by including simulated background events with negative weights~\cite{Canelli:2025ybb}. The same strategies apply to \omniran, whose discriminator requires only a weighted detector-level target, although negative weights may affect the stability of the adversarial fit. Alternatively, simulated background could be added with fixed weights to the reweighted Simulation, so that the generator corrects only the signal while the discriminator compares Data with the full signal-plus-background prediction.

Third, our benchmarks consider only paired events, for which acceptance losses and fiducial migrations are absent by construction. In a measurement, some Generation events fail the detector-level selection, and some detector-level events have no particle-level partner in the fiducial region. In \omnifold, events without a partner at one level are assigned the average weight of comparable events, estimated with an additional fit~\cite{Andreassen:2021zzk,Milton:2025mug,Huang:2025ziq}. In \omniran, the generator is a function of particle-level features alone and therefore already assigns a weight to every Generation event. For events that fail the selection, this weight is not constrained directly by the discriminator but is set by the dependence of the generator on the particle-level features, which plays the role of the additional fit in \omnifold. Detector-level events without a particle-level partner can be included with fixed weights in the same way as backgrounds. Benchmark datasets that include acceptance effects are now available~\cite{Milton:2025mug} and would allow these choices, including how efficiencies enter the normalization of Eq.~\eqref{eq:batch-normalization}, to be validated directly.

Finally, if the data contain effects beyond the Standard Model (BSM) that are absent from or poorly modeled in the Generation, the unfolded result may not preserve them faithfully. This prior dependence is common to all unfolding methods. Ref.~\cite{Komiske:2021vym} investigated it for \omnifold\ using exotic Higgs-boson decays to hadronic final states. It was found that information about the new physics remains visible in the unfolded data when the signal cross section is sufficiently large, that the unfolding can be incomplete when it is small, and that the choice of BSM models included in the Generation acts as a useful prior. Our $tHj$ benchmark, which unfolds a CP-mixed Yukawa coupling, is an encouraging sign, although its Generation spans the full range of coupling angles. Signal-injection studies in which the Generation lacks the BSM component would provide the same check for \omniran.

To isolate the effect of the unfolding objective, all three methods share a deliberately simple \pfn\ backbone. Either network can be replaced by a more expressive model of particle sets, such as transformers~\cite{Mikuni:2021pou,Qu:2022mxj} or L-GATr~\cite{Spinner:2024hjm}. Such backbones have already been shown to improve \omnifold. The pretrained \textsc{OmniLearn} and L-GATr~\cite{Breso-Pla:2026tlz} outperform the \pfn-based \omnifold\ on the $Z$+jets benchmark~\cite{Mikuni:2024qsr}. Pretraining was also shown to reduce the training variance in a recent \omnifold\ ATLAS measurement tenfold~\cite{ATLAS:2026gtb}. We expect these gains to carry over directly to \omniran\ and leave a systematic study for future work.

Each of these procedures, whether statistical replicas, systematic variations, or signal-injection tests, multiplies the number of trainings. In our benchmarks, a single \omniran\ training required roughly one quarter to one half of the \omnifold\ time, a saving that compounds over such ensembles. More importantly, this efficiency does not come at the expense of fidelity. In all our benchmarks, \omniran\ gave the closest agreement with Truth for most observables, with median per-observable improvements over \omnifold\ of 39.5\% (35.0\%) and 29.7\% (25.3\%) over \aussie\ in VLC ($W_1$).

With that said, the progress presented in this study situates \omniran\ as an analysis-ready, simple, efficient, and accurate state-of-the-art baseline for full phase space unfolding.

\section*{Data and Code Availability}
All code needed to reproduce the results presented in this study is made publicly available on GitHub at \url{https://github.com/umarsqureshi/OmniRAN}.
The $Z$+jets event samples are publicly available in
Ref.~\cite{https://doi.org/10.5281/zenodo.3548091}.
The $tHj$ experiment uses samples described in
Refs.~\cite{Butter:2022vkj,Heimel:2023mvw,Ore:2026qgp}.
The additional H1 experiment uses paired full-event simulation in the
\textsc{H1Unfold} framework~\cite{H1UnfoldCode}, as described in
Appendix~\ref{app:h1}. 

\section*{Acknowledgments}
We thank Runze Li and Gregor Krzmanc for insightful discussions. Additionally, we thank Theo Heimel and Ayodele Ore for providing the $tHj$ Yukawa samples. We also thank our colleagues from the H1 Collaboration for allowing us to use the simulated MC event samples, as well as DESY-IT and the MPI f\"ur Physik for providing computing infrastructure and supporting the data preservation project of the HERA experiments. BN and USQ are supported by the U.S. Department of Energy (DOE) under Contract No. DE-AC02-76SF00515. This research used resources of the National Energy Research Scientific Computing Center (NERSC), a DOE Office of Science User Facility supported by the Office of Science of the U.S. Department of Energy under Contract No.~DE-AC02-05CH11231, under NERSC award HEP-ERCAP0035546.  This research also used resources of the Argonne Leadership Computing Facility, which is a U.S. Department of Energy Office of Science User Facility operated under contract DE-AC02-06CH11357.  USQ is additionally supported by a Stanford Knight-Hennessy Fellowship.
JT is supported by the National Science Foundation under Cooperative Agreement
PHY-2019786 (The NSF AI Institute for Artificial Intelligence and Fundamental Interactions,
\url{http://iaifi.org/}), by the U.S. Department of Energy Office of High Energy Physics under grant
number DE-SC0012567, and by the Simons Foundation through Investigator grant 929241.

\section*{AI Usage Statement}
We acknowledge the use of ChatGPT Codex (OpenAI) and Claude Code (Anthropic) for generating and orchestrating a portion of the code used for this study, and for help editing the manuscript. We have verified and take full responsibility for the content of this publication.

\appendix
\begin{figure*}
\centering
\includegraphics[width=\linewidth]{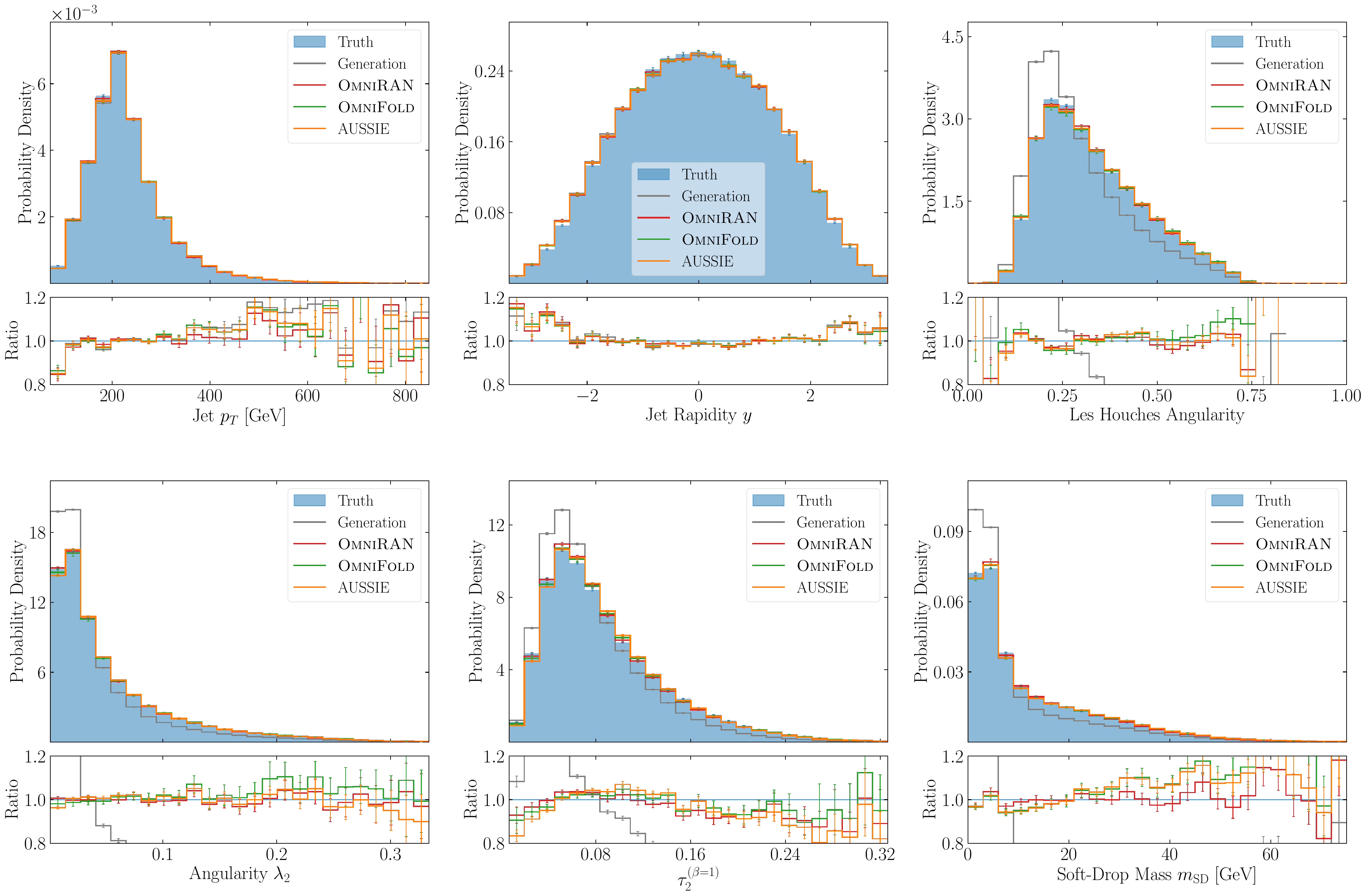}
\caption{Particle-level jet transverse momentum and rapidity, Les Houches angularity, $\lambda_2$, $\tau_2$, and soft-drop mass for \omniran, \omnifold, and \aussie. Curves and error bars follow the convention of Fig.~\ref{fig:truth_core_1}.}
\label{fig:truth_additional_1}
\par\vspace{8pt}

\centering
\includegraphics[width=\linewidth]{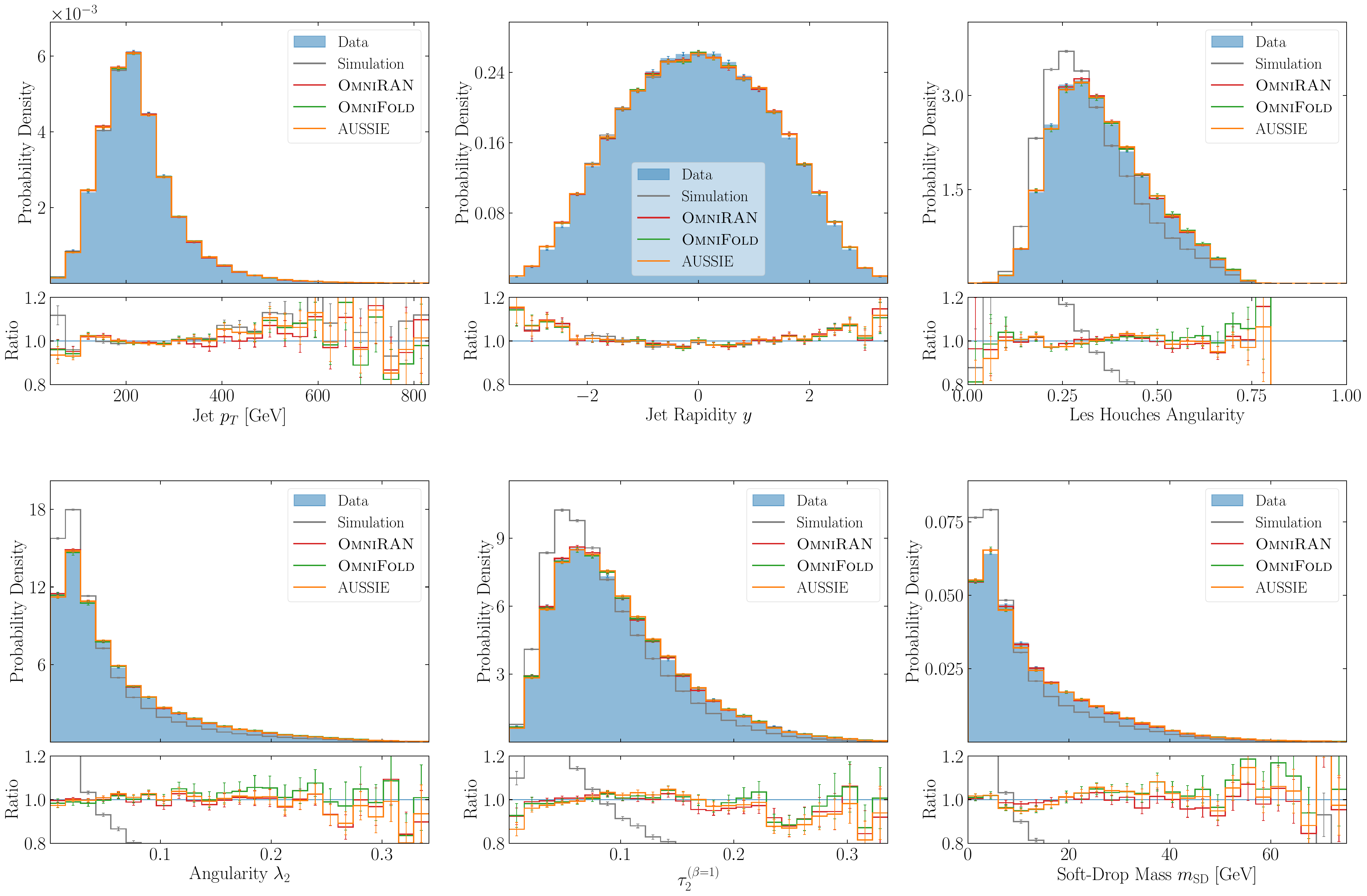}
\caption{Detector-level jet transverse momentum and rapidity, Les Houches angularity, $\lambda_2$, $\tau_2$, and soft-drop mass for \omniran, \omnifold, and \aussie. Curves and error bars follow the convention of Fig.~\ref{fig:reco_core_1}.}
\label{fig:reco_additional_1}

\end{figure*}

\section{Additional \texorpdfstring{$Z$}{Z}+Jets Distributions}
\label{app:plots}

\begin{figure*}[tp]
\centering
\includegraphics[width=\textwidth]{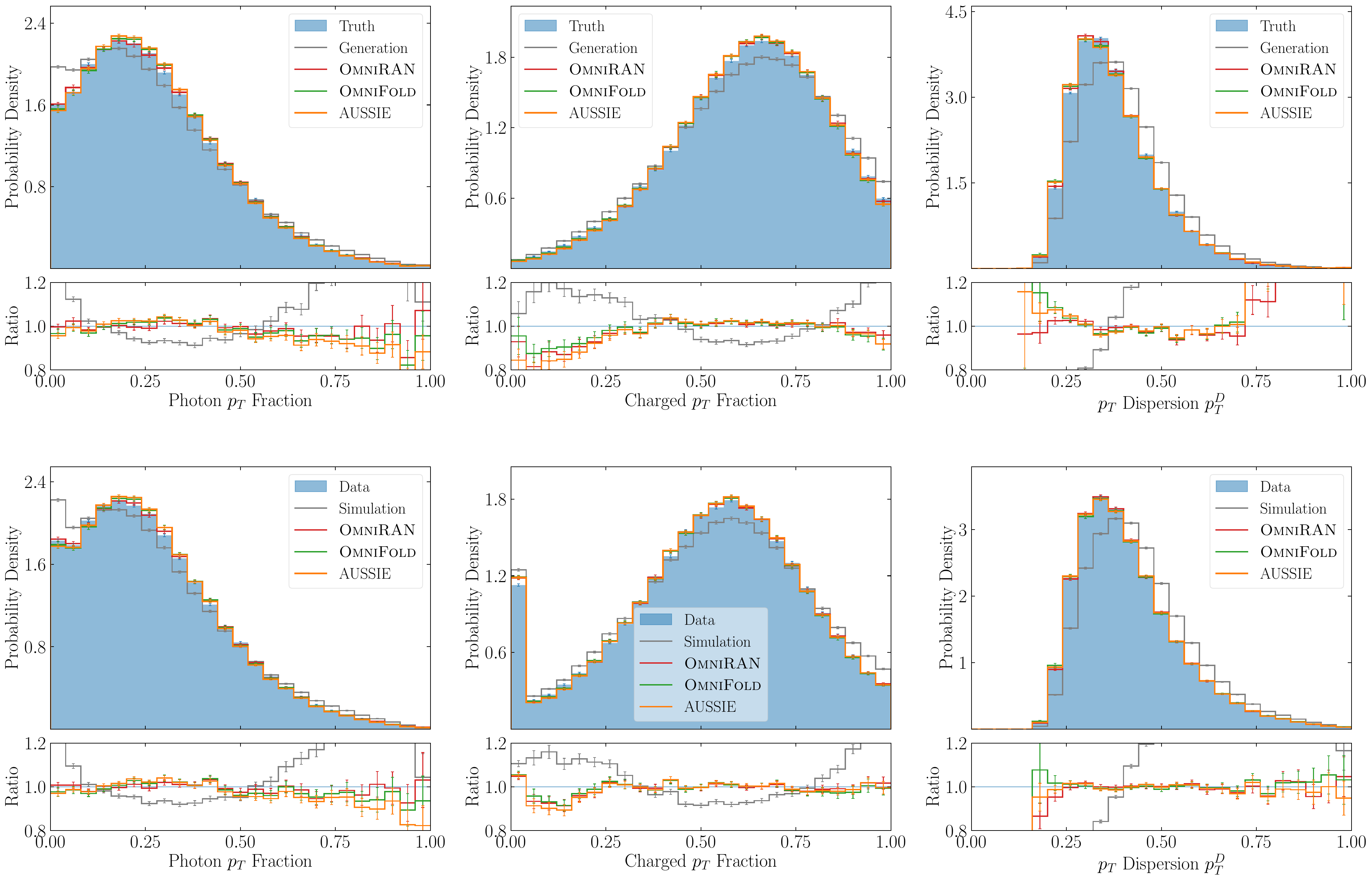}
\caption{Photon and charged transverse-momentum fractions and transverse-momentum dispersion at particle level and detector level, for \omniran, \omnifold, and \aussie. Curves and error bars follow the conventions of Figs.~\ref{fig:truth_core_1} and~\ref{fig:reco_core_1}.}
\label{fig:composition}
\end{figure*}

Figures~\ref{fig:truth_additional_1}--\ref{fig:composition} show the nine
$Z$+jets observables of Sec.~\ref{sec:jets} that are not displayed in the
main text: the jet transverse momentum and rapidity, the Les Houches
angularity, $\lambda_2$, $\tau_2$, the soft-drop mass, the photon and
charged transverse-momentum fractions, and the transverse-momentum
dispersion $\pt^D$, at both particle and detector level. As in the main
text, the predictions of \omniran, \omnifold, and \aussie\ are compared with
the unweighted \pythia\ Generation and Simulation and with the \herwig\
Truth and Data. All distributions are obtained from the same learned event
weights as the main-text results and follow the normalization and
uncertainty conventions of Sec.~\ref{sec:evaluation}.

\begin{figure*}[tp]
\centering
\includegraphics[width=\textwidth]{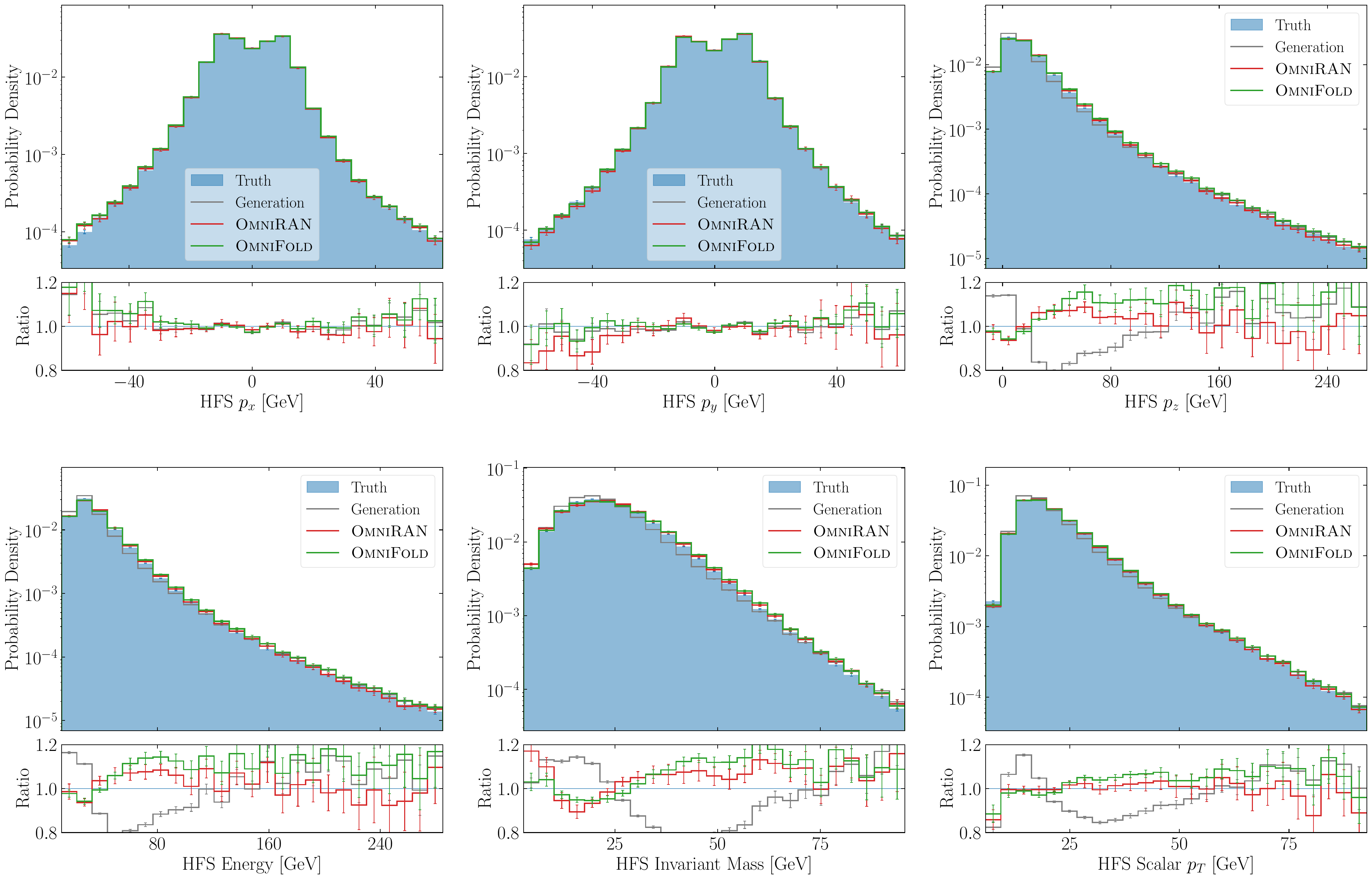}
\caption{Particle-level H1 distributions for the HFS momentum components $p_x$, $p_y$, and $p_z$, and energy, invariant mass, and scalar transverse momentum. Curves show the mean of four separately normalized predictions from \omniran\ and \omnifold. Error bars combine the sample standard deviation across training seeds and finite Monte Carlo uncertainty. Generation and Truth carry finite-sample errors. Lower panels give ratios to Truth, including its statistical uncertainty. Density axes are logarithmic.}
\label{fig:h1_truth_1}

\par\vspace{12pt}
\begingroup
\makeatletter
\renewenvironment{table*}[1][]{\def\@captype{table}}{}
\makeatother
\begin{table*}[t]
\centering
\begin{tabular*}{\linewidth}{@{\extracolsep{\fill}}lcrr@{\extracolsep{0pt}\,$\pm$\,}r@{\extracolsep{\fill}\quad}r@{\extracolsep{0pt}\,$\pm$\,}r@{}}
\toprule
\textbf{Observable} & \textbf{Scale} & \textbf{Generation} & \multicolumn{2}{c}{\textbf{\textsc{OmniFold}}} & \multicolumn{2}{c}{\textbf{\textsc{OmniRAN}}} \\
\midrule
HFS $p_x$ [GeV] & $10^{-2}$ & $0.855$ & $\boldsymbol{0.728}$ & $0.193$ & $1.132$ & $0.465$ \\
HFS $p_y$ [GeV] & $10^{-2}$ & $0.939$ & $\boldsymbol{0.787}$ & $0.118$ & $1.924$ & $1.205$ \\
HFS $p_z$ [GeV] & $10^{-1}$ & $4.323$ & $\boldsymbol{0.938}$ & $0.271$ & $\boldsymbol{0.785}$ & $0.465$ \\
HFS Energy [GeV] & $10^{-1}$ & $5.304$ & $\boldsymbol{1.062}$ & $0.301$ & $\boldsymbol{0.873}$ & $0.530$ \\
HFS Invariant Mass [GeV] & $10^{-1}$ & $4.533$ & $\boldsymbol{0.996}$ & $0.277$ & $1.377$ & $0.695$ \\
HFS Scalar $p_T$ [GeV] & $10^{-1}$ & $2.945$ & $0.340$ & $0.061$ & $\boldsymbol{0.245}$ & $0.085$ \\
$p_T$-Weighted Hadron $\eta$ & $10^{-1}$ & $2.662$ & $\boldsymbol{0.604}$ & $0.232$ & $\boldsymbol{0.523}$ & $0.264$ \\
Hadronic $\phi$ Width & $10^{-1}$ & $2.273$ & $\boldsymbol{0.301}$ & $0.181$ & $0.627$ & $0.377$ \\
Leading Hadron $p_T$ [GeV] & $10^{-2}$ & $18.608$ & $\boldsymbol{0.797}$ & $0.119$ & $1.079$ & $0.383$ \\
Hadronic $\eta$ Width & $10^{-1}$ & $0.982$ & $\boldsymbol{0.242}$ & $0.140$ & $0.454$ & $0.350$ \\
Charged Hadron Multiplicity & $10^{-1}$ & $0.831$ & $\boldsymbol{0.405}$ & $0.191$ & $0.717$ & $0.668$ \\
$p_T$ Dispersion & $10^{-1}$ & $0.828$ & $\boldsymbol{0.489}$ & $0.178$ & $\boldsymbol{0.498}$ & $0.463$ \\
\bottomrule
\end{tabular*}
\caption{H1 particle-level binned VLC divergence, $100D_{\mathrm{VLC}}$, to truth. Trained-method entries are means with sample standard deviations over four training seeds. The scale factor multiplies all numerical entries in its row. Among the trained methods, the smallest means (within one standard deviation of each other) are shown in \textbf{boldface}.}
\label{tab:h1_vlc}
\end{table*}

\endgroup
\end{figure*}

\begin{figure*}[tp]
\centering
\includegraphics[width=\textwidth]{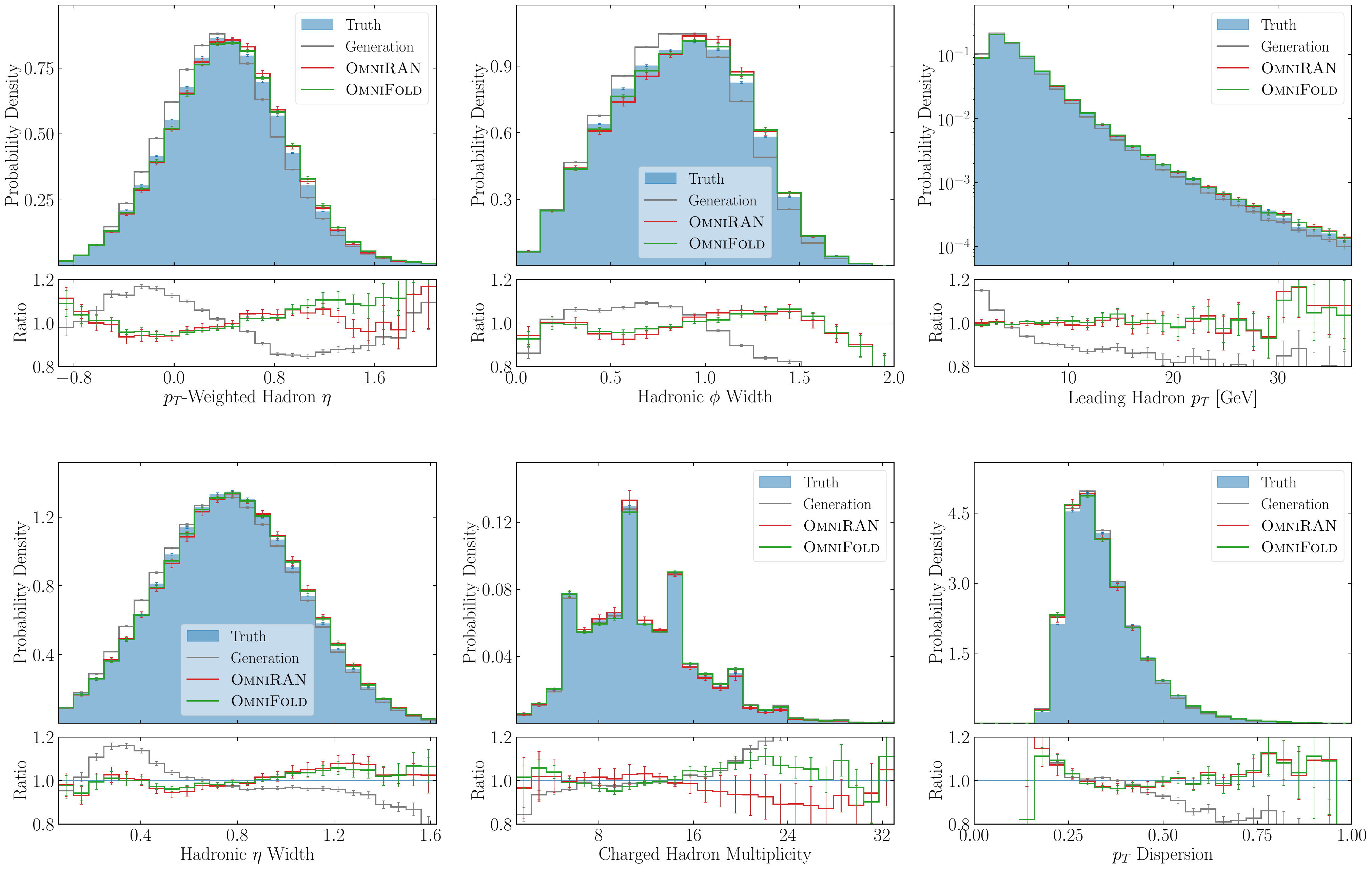}
\caption{Particle-level H1 distributions for $p_T$-weighted hadron pseudorapidity, hadronic azimuthal width, and leading-hadron $p_T$, and hadronic pseudorapidity width, charged multiplicity, and $p_T$ dispersion. Curves and error bars follow Fig.~\ref{fig:h1_truth_1}. The leading-hadron $p_T$ density axis is logarithmic. The azimuthal-width display ends at 2.0; the normalization and reported metrics retain the full range.}
\label{fig:h1_truth_2}

\par\vspace{12pt}
\begingroup
\makeatletter
\renewenvironment{table*}[1][]{\def\@captype{table}}{}
\makeatother
\begin{table*}[t]
\centering
\begin{tabular*}{\linewidth}{@{\extracolsep{\fill}}lcrr@{\extracolsep{0pt}\,$\pm$\,}r@{\extracolsep{\fill}\quad}r@{\extracolsep{0pt}\,$\pm$\,}r@{}}
\toprule
\textbf{Observable} & \textbf{Scale} & \textbf{Generation} & \multicolumn{2}{c}{\textbf{\textsc{OmniFold}}} & \multicolumn{2}{c}{\textbf{\textsc{OmniRAN}}} \\
\midrule
HFS $p_x$ [GeV] & $10^{-1}$ & $0.577$ & $\boldsymbol{0.800}$ & $0.295$ & $1.470$ & $0.566$ \\
HFS $p_y$ [GeV] & $10^{-1}$ & $0.589$ & $\boldsymbol{0.750}$ & $0.161$ & $1.783$ & $1.186$ \\
HFS $p_z$ [GeV] & $1$ & $1.976$ & $1.287$ & $0.233$ & $\boldsymbol{0.878}$ & $0.270$ \\
HFS Energy [GeV] & $1$ & $1.968$ & $1.251$ & $0.218$ & $\boldsymbol{0.834}$ & $0.316$ \\
HFS Invariant Mass [GeV] & $1$ & $1.262$ & $\boldsymbol{0.580}$ & $0.125$ & $\boldsymbol{0.532}$ & $0.227$ \\
HFS Scalar $p_T$ [GeV] & $1$ & $0.656$ & $0.275$ & $0.046$ & $\boldsymbol{0.144}$ & $0.076$ \\
$p_T$-Weighted Hadron $\eta$ & $10^{-1}$ & $0.430$ & $\boldsymbol{0.187}$ & $0.049$ & $\boldsymbol{0.151}$ & $0.047$ \\
Hadronic $\phi$ Width & $10^{-2}$ & $2.563$ & $\boldsymbol{0.929}$ & $0.362$ & $\boldsymbol{1.175}$ & $0.516$ \\
Leading Hadron $p_T$ [GeV] & $10^{-1}$ & $2.511$ & $\boldsymbol{0.275}$ & $0.207$ & $\boldsymbol{0.300}$ & $0.116$ \\
Hadronic $\eta$ Width & $10^{-2}$ & $1.451$ & $\boldsymbol{0.635}$ & $0.341$ & $\boldsymbol{0.807}$ & $0.506$ \\
Charged Hadron Multiplicity & $1$ & $0.240$ & $\boldsymbol{0.130}$ & $0.054$ & $\boldsymbol{0.138}$ & $0.100$ \\
$p_T$ Dispersion & $10^{-2}$ & $0.501$ & $\boldsymbol{0.230}$ & $0.068$ & $\boldsymbol{0.222}$ & $0.144$ \\
\bottomrule
\end{tabular*}
\caption{H1 particle-level unbinned Wasserstein-1 distance, $W_1$, to truth. Trained-method entries are means with sample standard deviations over four training seeds. The scale factor multiplies all numerical entries in its row. Among the trained methods, the smallest means (within one standard deviation of each other) are shown in \textbf{boldface}. Distances have the units of each observable.}
\label{tab:h1_w1}
\end{table*}
\endgroup
\end{figure*}

\begin{figure*}[tp]
\centering
\includegraphics[width=.87\textwidth]{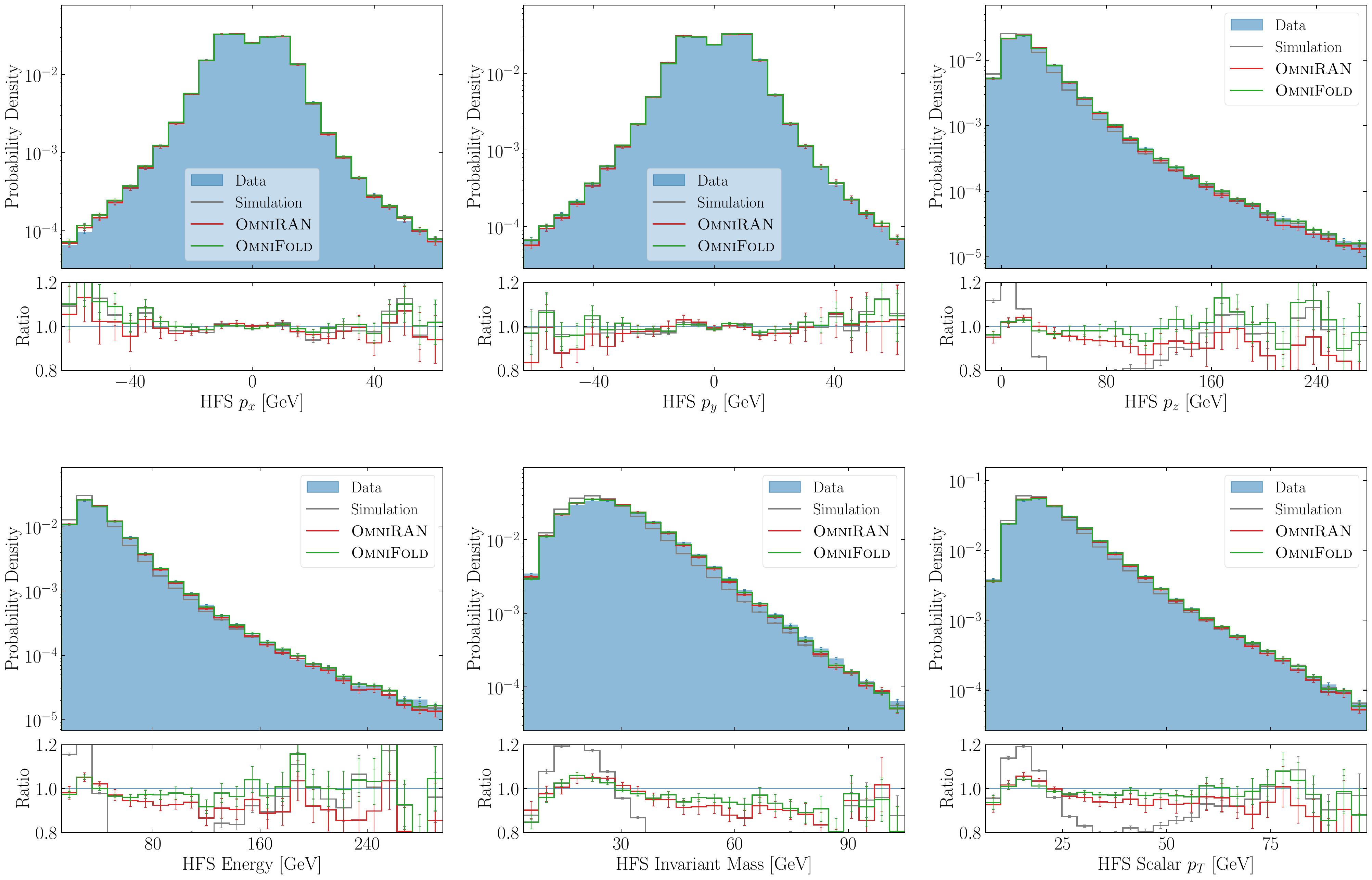}
\caption{Detector-level H1 distributions for the six HFS observables in Fig.~\ref{fig:h1_truth_1}. The particle-level event weights are propagated to the paired detector-level events. Error bars combine seed variation and finite Monte Carlo uncertainty, while Simulation and Data carry finite-sample errors. Lower panels give ratios to Data, including its statistical uncertainty. Density axes are logarithmic.}
\label{fig:h1_reco_1}
\par\vspace{8pt}

\centering
\includegraphics[width=.87\linewidth]{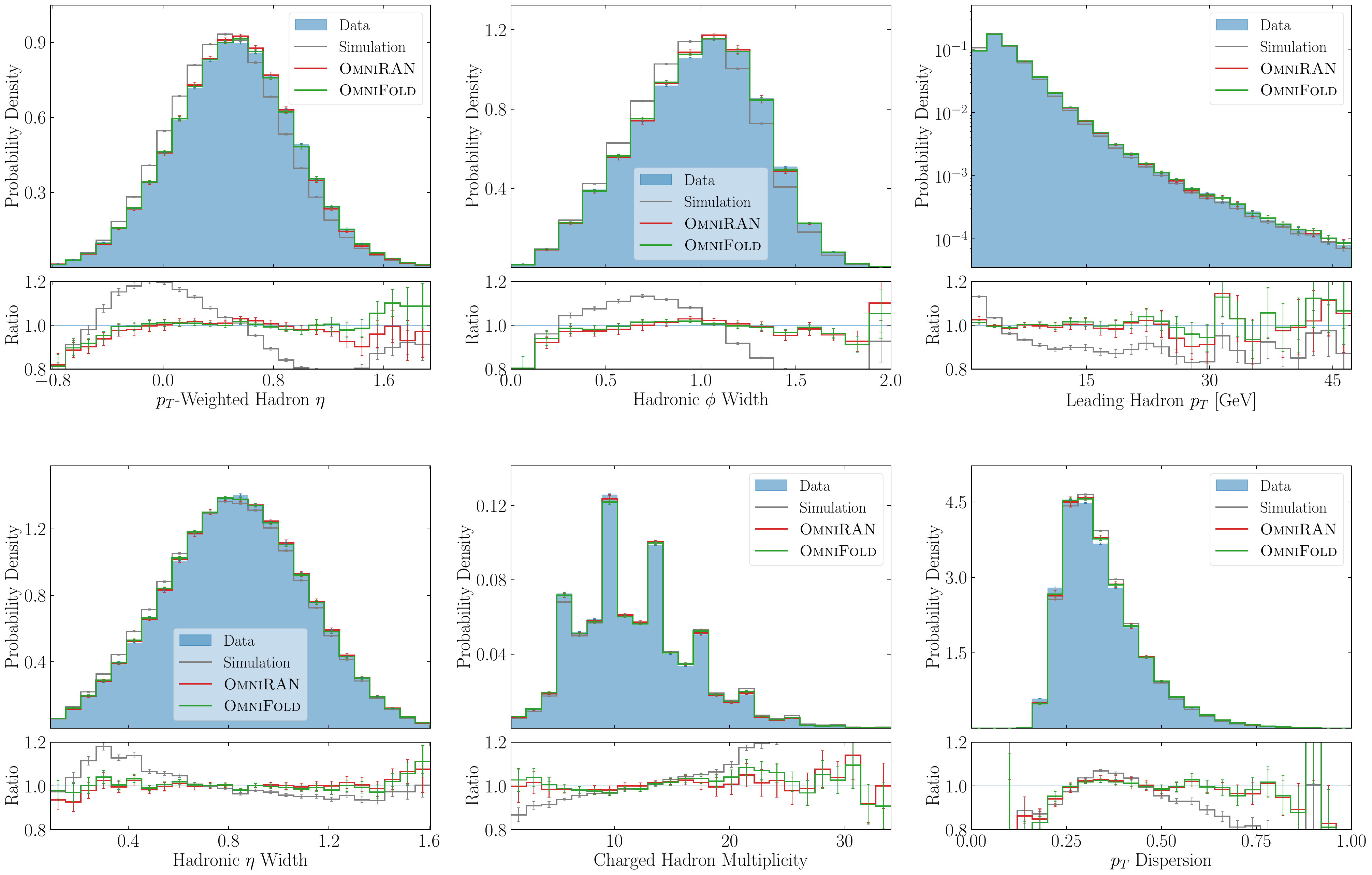}
\caption{Detector-level H1 distributions for the six observables in Fig.~\ref{fig:h1_truth_2}. Curves and error bars follow Fig.~\ref{fig:h1_reco_1}; the leading-hadron $p_T$ density axis is logarithmic and the azimuthal-width display ends at 2.0.}
\label{fig:h1_reco_2}

\end{figure*}

\section{Deep-Inelastic Scattering at H1}
\label{app:h1}

As a third benchmark, we unfold neutral-current deep-inelastic
electron--proton scattering (DIS) simulated for the H1 experiment at
HERA~\cite{H1:1996prr}. This study extends the comparison from a single
jet to the full event. The networks process the scattered electron together
with the recorded HFS. The electron and proton beam
energies are 27.6 and 920 GeV, respectively, corresponding to
$\sqrt{s}\simeq319\,\mathrm{GeV}$.

\subsection{Simulation and Event Selection}

The paired samples are produced with \textsc{Rapgap} (v3.1)~\cite{Jung:1993gf}
and \textsc{Djangoh} (v1.4)~\cite{Charchula:1994kf}, using the H1 simulation chain
described in Refs.~\cite{Long:2023mrj,H1:2023fzk}. Both
generators include the Born-level neutral-current DIS, boson--gluon-fusion,
and QCD Compton processes, but they differ in their treatment of additional
QCD radiation. In particular, \textsc{Rapgap} uses leading-logarithmic parton showers,
while \textsc{Djangoh} uses the color-dipole model implemented in
\textsc{Ariadne}~\cite{Lonnblad:1992tz}. This difference provides the mismatch
between Generation and Truth that the closure test seeks to correct. The H1
configuration uses the \textsc{CTEQ6L} set of parton distribution
functions~\cite{Pumplin:2002vw} and Lund string hadronization~\cite{Andersson:1983ia},
and both generators are interfaced with \textsc{Heracles}~\cite{Kwiatkowski:1990es}
to include QED radiative effects.

The generated final states are propagated through a detailed
\textsc{Geant3}-based full simulation of the H1 detector~\cite{Brun:1987ma} and
reconstructed with the same algorithms used for real collision data. The HFS
reconstruction combines tracking and calorimeter information with an
energy-flow algorithm that avoids double counting of energy measured in
both systems~\cite{H1:2014cbm}. Tracks and calorimeter clusters assigned to
the scattered electron are removed from the HFS and enter its separate
reconstruction~\cite{H1:2014cbm,H1:2023fzk}. We use the
resulting paired full-event records provided through
\textsc{H1Unfold}~\cite{H1UnfoldCode}. \textsc{Rapgap} supplies Generation
and its paired detector-level Simulation, while \textsc{Djangoh} supplies
Truth and the detector-level (pseudo-)Data, so that the comparison includes the
effects of the simulated detector response on two different models of the
final state.

We use the electron--proton sample corresponding to the 2006 running period
and retain events that pass both the supplied detector- and particle-level
selections. At particle level, these require $Q^2>150\,\mathrm{GeV}^2$ and
$0.2<y<0.7$. At detector level, they require $Q^2>150\,\mathrm{GeV}^2$,
$0.08<y<0.7$, missing transverse momentum below 10 GeV, and
$45<E-p_z<65\,\mathrm{GeV}$. There are 4,278,288 paired
\textsc{Rapgap} events and 3,988,694 paired \textsc{Djangoh} events in the sample. The
partitions of Sec.~\ref{sec:evaluation} give 641,743 source and 598,305
target test events, and both methods are trained four times on these
partitions.

\subsection{Network Inputs and Training}

The networks process all stored hadrons together with an additional token
for the scattered electron. Stored hadrons have $p_T>0.1\,\mathrm{GeV}$ and
$-1.5<\eta<2.75$, and no further constituent truncation or jet clustering is
applied. Each constituent is described by
$(p_T/(100\,\mathrm{GeV}),\eta,\phi,q/10,\ell)$, where $q$ is the stored
charge and the binary feature $\ell$ is one for the scattered electron and
zero for hadronic constituents, allowing the networks to distinguish the
electron from the HFS. Event-level kinematic variables and nominal Monte
Carlo weights are excluded from the network inputs. The nominal weights
instead enter the training losses, validation, and evaluation: source
weights are multiplied by the learned correction and propagated to their
detector-level partners, while the target retains its nominal weights.

The \pfn\ architecture and training procedures follow
Sec.~\ref{sec:training_details}. In particular, \omniran\ uses the
non-saturating objective, alternating \adam\ updates with generator and
discriminator learning rates of $10^{-4}$, and one generator update per five
discriminator updates, while \omnifold\ uses five iterations with a
classifier learning rate of $10^{-3}$. The batch sizes are 128 events per
domain for \omniran\ and 500 mixed events for \omnifold. Checkpoint
selection for \omniran\ uses the joint detector-level SWD over 28 event
observables, with 256 fixed projections and up to 32,768 validation events
per domain. The target particle-level features are used only for closure
evaluation, after training and checkpoint selection; the supplied
particle-level selection flag defines membership in the benchmark.

However, applying the leading-jet \aussie\ training prescription directly to this sample led to weight collapse and the validation-selected weights gave an effective test-sample size of approximately one event. We therefore omit \aussie\ from this comparison and leave further optimization of its training on this sample to future work. The end-to-end training times are compared with those of the other benchmarks in Sec.~\ref{sec:timing}.

\subsection{Observables and Results}

Figures~\ref{fig:h1_truth_1}--\ref{fig:h1_reco_2} show 12 observables
constructed from the stored HFS, excluding the scattered electron. The first
six describe the summed HFS kinematics, which are sensitive to the
distribution of energy in DIS and have been used in earlier studies of
these simulations~\cite{H1:2014cbm,Long:2023mrj}. We sum the constituent
four-vectors in the laboratory frame, with positive $z$ along the proton
beam. Because constituent masses are not supplied, we use the massless
convention $E_i=p_{T,i}\cosh\eta_i$ and $p_{z,i}=p_{T,i}\sinh\eta_i$. We
show the HFS momentum components, energy, invariant mass, and scalar
transverse momentum $\sum_i p_{T,i}$.

The remaining six observables characterize the angular structure of the HFS
and the sharing of momentum among its constituents. We describe the angular
distribution by the $p_T$-weighted mean pseudorapidity and two widths,
defined here by
\begin{align}
\bar\eta &= \frac{\sum_i p_{T,i}\eta_i}{\sum_i p_{T,i}}, \\
\sigma_\eta^2 &=
 \frac{\sum_i p_{T,i}(\eta_i-\bar\eta)^2}{\sum_i p_{T,i}}, \\
\sigma_\phi^2 &=
 \frac{\sum_i p_{T,i}[\Delta\phi(i,\mathrm{HFS})]^2}{\sum_i p_{T,i}}.
\end{align}
where $\Delta\phi(i,\mathrm{HFS})$ is the azimuthal separation from the
direction of the summed HFS transverse momentum, wrapped into $[-\pi,\pi)$.
These widths describe the full stored event without introducing a jet axis
or jet-radius normalization. We also show the leading-hadron $p_T$, the
charged-hadron multiplicity, and momentum
dispersion, $p_T^D$. Multiplicity and momentum dispersion have also been measured within
jets at H1~\cite{H1:2023fzk}; here we evaluate them over
all stored HFS constituents, using the scalar $p_T$ sum to normalize
$p_T^D$.

The figures follow the conventions of Sec.~\ref{sec:evaluation}, and
Tables~\ref{tab:h1_vlc} and~\ref{tab:h1_w1} give the corresponding
particle-level distances and their variation across trainings. Both methods
improve several HFS energy and shape distributions. For example, \omniran\
reduces the mean $W_1$ for the HFS energy from $1.97\,\mathrm{GeV}$ for
Generation to $0.834\pm0.316\,\mathrm{GeV}$, compared with
$1.25\pm0.22\,\mathrm{GeV}$ for \omnifold. \omnifold\ gives smaller mean VLC
divergences for the HFS invariant mass, charged multiplicity, and angular
widths while \omniran\ leads for all others.

\FloatBarrier
\bibliographystyle{apsrev4-2}
\bibliography{references}
\end{document}